%% file: main.tex
\documentclass[11pt,a4paper]{article}
\usepackage[T1]{fontenc}
\usepackage[utf8]{inputenc}
\usepackage{jhep-draft}
\usepackage{tikz}
\usetikzlibrary{decorations.pathmorphing}
\tikzset{
 wd scalar/.style={draw=black!86,line width=.78pt},
 wd vector/.style={wd scalar,decorate,decoration={snake,amplitude=.92pt,segment length=4.4pt}},
 wd disk/.style={draw=black!40,line width=.48pt,fill=black!1},
 wd point/.style={circle,draw=black!85,fill=white,line width=.48pt,inner sep=1.15pt},
 wd vertex/.style={circle,fill=black!90,inner sep=1.55pt},
 wd picture/.style={x=1cm,y=1cm,line cap=round,line join=round,baseline=(current bounding box.center)}
}
\newcommand{\WDlegs}[4]{\def\WDstyleone{#1}\def\WDstyletwo{#2}%
  \def\WDstylethree{#3}\def\WDstylefour{#4}}
\newcommand{\WDleg}[3]{%
  \edef\WDtype{\ifcase#1\or\WDstyleone\or\WDstyletwo\or\WDstylethree\or\WDstylefour\fi}%
  \draw[wd \WDtype] (#2:.94)--(#3);
  \node[wd point] at (#2:.94) {};
  \node[font=\scriptsize,inner sep=0pt] at (#2:1.13) {$#1$};}
\newcommand{\WDexchange}[6]{%
  \begin{tikzpicture}[wd picture]
    \draw[wd disk] (0,0) circle[radius=.94cm];
    \coordinate (L) at (-.46,0); \coordinate (R) at (.46,0);
    \WDleg{#1}{143}{L}\WDleg{#2}{217}{L}\WDleg{#3}{37}{R}\WDleg{#4}{-37}{R}
    \draw[wd #5] (L)--(R);
    \node[wd vertex] at (L) {};\node[wd vertex] at (R) {};
    \node[above=2.1pt,inner sep=.2pt,font=\small] at (0,0) {$#6$};
  \end{tikzpicture}}
\newcommand{\WDcontact}{%
  \begin{tikzpicture}[wd picture]
    \draw[wd disk] (0,0) circle[radius=.94cm]; \coordinate (C) at (0,0);
    \WDleg{1}{143}{C}\WDleg{2}{217}{C}\WDleg{3}{37}{C}\WDleg{4}{-37}{C}
    \node[wd vertex] at (C) {};
  \end{tikzpicture}}
\newcommand{\WDcell}[2]{\begin{tabular}{@{}c@{}}#1\\[-1pt]{\scriptsize #2}\end{tabular}}
\newcommand{\WDplus}{\hspace{.36em}$+$\hspace{.36em}}

\newif\ifWDlive
\IfFileExists{witten-panels.pdf}{}{\WDlivetrue}
\newcommand{\WDpanel}[3]{%
  \ifWDlive #3\else
    \ifnum\pdfstrcmp{\pdfmdfivesum{\detokenize{#3}}}{#2}=0
      \includegraphics[page=#1,width=\linewidth]{witten-panels.pdf}%
    \else #3\fi
  \fi}

\usepackage{multirow}
\usepackage{microtype,booktabs,array,tabularx,bm,mathrsfs,float}
\let\drafttableofcontents\tableofcontents
\renewcommand{\tableofcontents}{%
  \begingroup\small\renewcommand{\baselinestretch}{1}\selectfont
  \drafttableofcontents\endgroup}
\allowdisplaybreaks[1]
\renewcommand{\afterTocRuleSpace}{\clearpage}
\newcommand{\AdS}{\mathrm{AdS}}
\newcommand{\Tr}{\operatorname{Tr}}
\newcommand{\dd}{\mathrm{d}}
\newcommand{\cG}{\mathcal G}
\newcommand{\cC}{\mathcal C}
\newcommand{\cK}{\mathcal K}
\newcommand{\cE}{\mathcal E}
\newcommand{\cX}{\mathcal X}
\newcommand{\cO}{\mathcal O}

\title{All-n BCJ Relations for AdS Correlators}
\makeatletter
\let\@fpheader\@empty
\makeatother
\author[a,b,c]{Jiawei Heng}
\affiliation[a]{School of Fundamental Physics and Mathematical Sciences, Hangzhou Institute for Advanced Study, UCAS, Hangzhou 310024, China}
\affiliation[b]{University of Chinese Academy of Sciences, Beijing 100049, China}
\affiliation[c]{Institute of Theoretical Physics, Chinese Academy of Sciences, Beijing 100190, China}
\emailAdd{hengjiawei26@mails.ucas.ac.cn}
\abstract{We derive the fundamental Bern--Carrasco--Johansson (BCJ) relations for spinning boundary correlators in AdS at arbitrary tree-level multiplicity. We consider Yang--Mills (YM) theory and Yang--Mills coupled to massless biadjoint scalars (YM-BAS) in $\AdS_{d+1}$ for $d\geq3$, and the gluon sector of super Yang--Mills (SYM) theory in $\AdS_{d+1}\times S^3$ for $d\geq4$. The latter includes the leading large-$N$ gauge theories of several string and M-theory backgrounds. Using a color-dressed perturbiner, we identify the conserved currents underlying color-factor symmetry, from which the fundamental BCJ relations follow directly. For a biadjoint scalar, shifting a color factor of one group gives the divergence of the Noether current of the other. For a gauge field, the external wave selects the current of an AdS isometry or a rotation of the internal sphere. Its conservation leaves only the gradient of $e\,\partial_e\mathcal L$ at fixed fields. This gradient decouples from a transverse external wave at separated boundary points. The AdS BCJ relations take the form
of differential identities among color-ordered boundary correlators, with the Mandelstam invariants in flat spacetime replaced by appropriate Casimir operators. In particular, for
mixed correlators of gluon-sector operators at arbitrary Kaluza-Klein (KK) levels, the relevant Casimir operators combine the AdS isometries with both $SU(2)_R$ and $SU(2)_L$ rotations. We also express these relations as finite differences in Mellin space and check them against known amplitudes.}
\begin{document}
\maketitle
\input{sections/01_introduction-alter}
\input{sections/02_color_factor}
\input{sections/03_ym_scalars}
\input{sections/04_kk}
\input{sections/05_noether}
\input{sections/05_examples}
\input{sections/06_conclusions_and_outlook}

\acknowledgments
The author thanks Song He and Qu Cao for discussions, Song He for suggestions on the presentation of the manuscript, and Westlake University for its hospitality. Several OpenAI models, accessed through Codex, assisted with derivations, computational checks, code development, and manuscript preparation. The author
reviewed and verified all AI-assisted material and scientific conclusions and takes full responsibility for
the content.
\appendix
\input{appendices/A_local_identities}
\input{appendices/B_boundary}
\input{appendices/C_model}
\input{appendices/D_origins}
\bibliographystyle{unsrtnat}
\bibliography{references}
\end{document}

%% file: sections/01_introduction-alter.tex
\section{Introduction}
\label{sec:introduction}

The Bern--Carrasco--Johansson (BCJ) relations connect different color orderings of Yang--Mills (YM) tree amplitudes and reduce the number of independent amplitudes to $(n-3)!$~\cite{BCJ2008,BCJMonodromy2009,Stieberger2009,BCJRecursion2011}. They follow from color--kinematics duality, which also underlies the double copy of gauge theory to gravity~\cite{BCJDoubleCopy2010,BernDennen2010}. In the CHY representation they follow directly from the scattering equations~\cite{CHY2014Trees,CHY2014BAS}.

In anti-de Sitter (AdS) space the natural observables are boundary correlators~\cite{Maldacena1998,GKP1998,Witten1998}. Several descriptions bring out their relation to flat-space amplitudes. Operator-valued scattering equations reproduce tree correlators of biadjoint scalars (BAS)~\cite{Eberhardt2020}, and a worldsheet construction gives scattering equations on $\AdS_3\times S^3$~\cite{RoehrigSkinner2022}. Differential operators acting on contact diagrams organize more general tree correlators~\cite{HRT2022}. Gluon correlators can also be constructed from factorization in Mellin--momentum space~\cite{MeiMo2024,MeiMo2026} and, in $\AdS_4$, expanded in flat-space amplitudes~\cite{GomezEtAlExpansion2026}.

For BAS and the nonlinear sigma model (NLSM) on symmetric spacetimes, conserved currents imply BCJ relations at arbitrary multiplicity~\cite{CPS2022}. For gluons, the form of the relations depends on the representation. In boundary momentum space the four-gluon correlator in $\AdS_4$ obeys a deformed relation~\cite{ArmstrongLipsteinMei2021}, and kinematic Jacobi identities alone need not reduce the number of integrated correlators~\cite{AlbayrakKharelMeltzer2021}. In embedding space the four-gluon differential relation was checked numerically in $\AdS_5$~\cite{DiwakarEtAl2021} and then derived analytically~\cite{Li2023}. Extending this result to arbitrary multiplicity requires control over the spin indices of the interacting fields and the boundary terms that arise when derivatives act on them.

Supersymmetric correlators illustrate a related distinction. At four points, removing the superconformal prefactor leads to reduced Mellin amplitudes with algebraic BCJ and double-copy relations~\cite{ZhouDoubleCopy,Drummond2023}. The flat-space algebraic relations do not carry over unchanged to full Mellin amplitudes~\cite{AldayFive2022}. We derive relations for the full correlators, including their spacetime and internal polarizations.

Our starting point is color-factor symmetry. In flat space, momentum-dependent shifts of the color factors preserve the Jacobi identities and leave the tree amplitude invariant~\cite{BrownNaculich2016}. Expanding in the DDM basis~\cite{DDM2000} then gives the fundamental BCJ relations. The perturbiner proof~\cite{Naculich2023} reveals a difference between scalars and gluons. In BAS, shifting one color gives the divergence of the conserved current of the other~\cite{CheungMangan2021,CPS2022}. For a gluon, the shift leaves a term parallel to its momentum. Its contraction with the transverse polarization vanishes, also in the presence of fundamental matter~\cite{ChrissKarlssonNaculich2026}. The role of a conservation law in this second cancellation was left open in ref.~\cite[sec.~5]{Naculich2023}.

A perturbiner builds a classical solution from free waves~\cite{RoslySelivanov1997,Selivanov2000,MizeraSkrzypek2018}. In flat space one obtains a tree amplitude by amputating the root propagator of a Berends--Giele (BG) current and contracting with the last external state~\cite{BerendsGiele1988,Naculich2023}. The choice of external sources also allows one to compute connected correlators~\cite[sec.~4]{Lee2022}. In AdS the free waves are bulk-to-boundary propagators and the last contraction becomes a bulk integral~\cite{HRT2022,ArmstrongEtAl2022}. For $I=\{1,\ldots,n-1\}$, the BG current $\Phi_I$ is the coefficient of the product of the sources in $I$. In terms of the bulk propagator $B$ and the interaction source $S_I$ it reads
\begin{equation}
\Phi_I(X)=\int_{\AdS}\sqrt{g(Y)}\,\dd Y\,B(X,Y)\,S_I(Y).
\label{eq:intro-bg-current}
\end{equation}
Amputating the root propagator and pairing $S_I$ with the bulk-to-boundary wave of leg $n$ gives the connected tree-level correlator
\begin{equation}
\cG_n=-\int_{\AdS}\sqrt{g(X)}\,\dd X\,E(X;P_n)\,S_I(X),
\label{eq:intro-root-amputation}
\end{equation}
where we suppress tensor and color contractions and overall normalizations~\cite{GKP1998,Witten1998,Freedman1999}.

In this representation, a channel momentum squared becomes a quadratic Casimir built from the conformal generators on the corresponding boundary legs~\cite{CostaEtAl2011,DiwakarEtAl2021,CPS2022}. On a BG current this Casimir acts as the free kinetic operator, so it removes the propagator in \eqref{eq:intro-bg-current}. We use this observation to prove color-factor symmetry for YM and for YM coupled to massless biadjoint scalars (YM--BAS)~\cite{CHY2015} in $\AdS_{d+1}$ for integer $d\geq3$, with the boundary gauge potential held fixed~\cite{MarolfRoss2006}.

Replacing the color factor at the vertex adjacent to leg $n$ turns $S_I$ into a \emph{color source} $\cX_I$. For a biadjoint scalar at the root, $\cX_I$ is proportional to the divergence of the Noether current of the second color group. For a gluon, the source contains the divergence of the total stress tensor. Contracting this tensor with the Killing vector selected by the external gluon gives the Noether current of an AdS isometry. The lower-order equations of motion set both divergences to zero. The scalar source therefore vanishes pointwise, while the gluon source retains the gradient of a scalar \emph{color potential},
\begin{equation}
\cX_{I,\mathcal N}=\nabla_{\mathcal N}\Xi_I.
\label{eq:intro-gradient}
\end{equation}
In our normalization the gauge coupling $e$ enters each commutator in the field strength. The potential is
\begin{equation}
\Xi=e\frac{\partial\mathcal L}{\partial e},
\label{eq:intro-potential}
\end{equation}
with the fields, background and other couplings held fixed. Taking this derivative before inserting the perturbiner counts the powers of $e$ at the root vertex alone. Pairing the gradient in~\eqref{eq:intro-gradient} with the transverse external wave gives a boundary term that vanishes at separated insertions.

The same construction applies to the gluon sector of super Yang--Mills (SYM) theory on $\AdS_{d+1}\times S^3$. The leading large-$N$ gauge action is common to several string and M-theory backgrounds in $d=4,5,6$ (table~\ref{tab:theory-summary})~\cite{Alday2021,Kruczenski2003,ChesterF2025,ChesterM2026}. We treat the resulting family of gauge actions for integer $d\geq4$. The Kaluza--Klein (KK) expansion of a single gauge connection gives three towers of operators (table~\ref{tab:spectrum}). The vectors $\mathcal J_p$ descend from the AdS components and select currents for AdS isometries. The scalars $\cO_p$ and $\mathcal F_p$ descend from the sphere components and select the angular momentum currents of $SU(2)_R$ and $SU(2)_L$, respectively. In the supersymmetric realizations, $\cO_p$ is the half-BPS superprimary and $\mathcal J_p,\mathcal F_p$ are its super descendants~\cite{Kruczenski2003,Alday2021,Huang2025}.

Four-point results include arbitrary superprimary weights~\cite{Alday2021} and spinning components of the four-dimensional flavor-current multiplet~\cite{BFMZ}. In $\AdS_5\times S^3$, higher-point results include lowest-weight scalar and one-current correlators~\cite{AldayFive2022,CaoConstruct2024,CaoSuper2024} and five superprimaries of arbitrary weights~\cite{Huang2025}. We keep the entire connection in the recursion and select the external KK modes through their boundary sources~\cite{SkenderisTaylor2006,GlewSantagata2023}. This treats arbitrary mixtures of the three towers at independently chosen finite KK levels. The field equation fixes the channel Casimir to be
\begin{equation}
\cC_I^{(d)}=\cC_{X,I}+(d-2)\cC_{R,I}-(d-2)(d-1)\cC_{L,I},
\label{eq:intro-casimir}
\end{equation}
where $X$ denotes the AdS isometries and $R,L$ the two sphere rotations. The sphere kinetic term contributes the sum of the internal Casimirs and the background flux contributes their difference. This explains the different coefficients of $\cC_{R,I}$ and $\cC_{L,I}$. The combination in \eqref{eq:intro-casimir} annihilates each external wave and removes the root propagator of an interacting current.

To display the fundamental BCJ relations, fix an ordering $\rho=(\rho_1,\ldots,\rho_{n-3})$ of $2,\ldots,n-2$. Start with $(1,n,\rho_1,\ldots,\rho_{n-3},n-1)$ and move leg $n$ one place to the right at a time, keeping the endpoints $1,n-1$ fixed. Let $\mathbb D_i$ be the conformal generator acting on the point and polarization of leg $i$. After $j$ moves the legs to the left of $n$ and their total generator are
\begin{equation}
 U_j=\{1,\rho_1,\ldots,\rho_j\},\qquad
 \mathbb D_{U_j}=\mathbb D_1+\sum_{a=1}^j\mathbb D_{\rho_a},\qquad 0\leq j\leq n-3.
 \label{eq:intro-orderings}
\end{equation}
At separated boundary points, the fundamental BCJ relations for the color-ordered tree-level correlators of pure YM and YM--BAS ($d\geq3$) and of the KK gluon sector ($d\geq4$) are
\begingroup\small
\begin{subequations}
\label{eq:intro-bcj}
\begin{align}
 \sum_{j=0}^{n-3}\mathbb D_n\cdot\mathbb D_{U_j}\,
 G_n(1,\rho_1,\ldots,\rho_j,n,\rho_{j+1},\ldots,\rho_{n-3},n-1)&=0 &&\text{(YM)},
 \label{eq:intro-bcj-ym}\\
 \sum_{j=0}^{n-3}\mathbb D_n\cdot\mathbb D_{U_j}\,
 G_n(1,\rho_1,\ldots,\rho_j,n,\rho_{j+1},\ldots,\rho_{n-3},n-1)&=0 &&\text{(YM--BAS)},
 \label{eq:intro-bcj-ymbas}\\
 \sum_{j=0}^{n-3}\bigl(\cC_{U_j\cup\{n\}}^{(d)}-\cC_{U_j}^{(d)}\bigr)\,
 G_n(1,\rho_1,\ldots,\rho_j,n,\rho_{j+1},\ldots,\rho_{n-3},n-1)&=0 &&\text{(KK)}.
 \label{eq:intro-bcj-kk}
\end{align}
\end{subequations}
\endgroup
For $j=0$ the first block of $\rho$ is empty and $U_0=\{1\}$. For $j=n-3$ the last block is empty, so the final ordering is $(1,\rho_1,\ldots,\rho_{n-3},n,n-1)$. Each leg carries its species, polarizations and KK weight with it. In YM--BAS the moving leg may be a gluon or a scalar. In both pure AdS theories $\mathbb D_n^2G_n=0$, so $\cC_{X,U_j\cup\{n\}}-\cC_{X,U_j}$ acts as $-2\mathbb D_n\cdot\mathbb D_{U_j}$. The corresponding flat-space weight is $2k_n\cdot\sum_{a\in U_j}k_a$. In the KK theory it is the combined single-leg Casimir that vanishes for each of $\cO_p$, $\mathcal J_p$ and $\mathcal F_p$.

In Mellin space these differential relations become finite-difference equations for the full amplitudes~\cite{Mack2009,Penedones,GoncalvesPenedonesTrevisani2015,ChenKuoKyono2018,HuangTang}. For four scalar superprimaries in $\AdS_5\times S^3$ the superconformal Ward identity also allows us to recover the algebraic relation for reduced Mellin amplitudes~\cite{Drummond2023}.

Section~\ref{sec:color} gives the common color argument. Sections~\ref{sec:ym} and~\ref{sec:kk} establish the color-factor symmetry in pure AdS and on the product space. Section~\ref{sec:noether} explains the relations between color-factor symmetry and the conserved currents. Section~\ref{sec:examples} develops and tests the Mellin relations, and section~\ref{sec:conclusions} discusses extensions. The appendices give the local identities, boundary estimates, KK reduction and the string and M-theory origins of the gauge actions.

%% file: sections/02_color_factor.tex
\section{Color-factor symmetry and BCJ relations}
\label{sec:color}

A color-factor shift must preserve the algebraic relations among color factors. If the full amplitude or correlator is invariant under the shift, the coefficients of independent color tensors yield relations among its color-ordered components.

\subsection{The flat-space starting point}
\label{subsec:flat}

A tree amplitude in an adjoint theory can be organized as~\cite{BCJ2008}
\begin{equation}
\mathcal A_n=\sum_g c_g\,a_g.
\label{eq:color-graphs}
\end{equation}
The tensor $c_g$ is a product of color structure constants, whereas $a_g$ contains the propagators, polarizations, and momentum dependence. A quartic vertex also has a color tensor that can be expressed through products of structure constants. Thus the color graph can be trivalent without discarding a contact interaction or introducing a physical pole.

Select one external gluon, labelled $n$. At its attachment to a color graph, call the two other branches $B$ and $C$. The same letters will denote their sets of external labels. Their total momenta are $k_B$ and $k_C$, and their open color indices are $b$ and $c$. With every momentum taken as outgoing from this attachment, $k_n+k_B+k_C=0$. The masslessness of the marked gluon gives
\begin{equation}
k_C^2-k_B^2=2k_n\cdot k_B.
\label{eq:flat-difference}
\end{equation}
The color-factor transformation may therefore be written as~\cite{BrownNaculich2016,Naculich2023}
\begin{equation}
\delta_n f^{b a_n c}=\eta^{a_n}\delta^{bc}(k_C^2-k_B^2),
\label{eq:flat-shift}
\end{equation}
where $\eta^{a_n}$ is an arbitrary constant color reference. Only the indicated structure constant is replaced. The remaining color factors and the physical wave of leg $n$ are unchanged.

The shift in \eqref{eq:flat-difference} compares the inverse propagators of the two branches. Any common mass term cancels in the difference. In AdS the corresponding operators act on the boundary data of each branch.

Color-factor symmetry is the statement that the change of the \emph{complete} amplitude vanishes,
\begin{equation}
\delta_n\mathcal A_n=0.
\label{eq:flat-cfs}
\end{equation}
It is not an invariance of each individual diagram, and it does not redefine the gauge Lie algebra. In the perturbiner proof for Yang--Mills theory, the cubic and quartic interactions combine to make the replaced root response proportional to the root momentum. Its contraction with a physical transverse gluon is then zero~\cite{Naculich2023}. We will find the corresponding gradient in AdS.

\subsection{Isometry Ward identities and channel Casimirs}
\label{subsec:casimirs}

The bulk and boundary are described in the same embedding space $\mathbb R^{d+1,1}$~\cite{HRT2022,CPS2022}. We use dimensionless bulk coordinates $X^M$ with $X^2=-1$ and boundary coordinates $P_i^M$ with $P_i^2=0$ and $P_i\sim\lambda_iP_i$. The tangent projector is $\Pi_M{}^N=\delta_M{}^N+X_MX^N$; the physical AdS metric is $R^2\dd X\cdot\dd X$. The $SO(d+1,1)$ action induces Euclidean AdS isometries in the bulk and Euclidean conformal transformations on the boundary.

We write the full connected correlator as $\cG_n^{a_1\cdots a_n}(e_1,\ldots,e_n)$, where $e_i=(P_i,Z_i,\ldots)$ includes any internal polarizations. A spin-$s_i$ insertion is represented by a polynomial of degree $s_i$ in $Z_i$, with $Z_i^2=P_i\cdot Z_i=0$ and $Z_i\sim Z_i+\alpha_iP_i$~\cite{CostaEtAl2011}. Its degree in $P_i$ is $-\Delta_i$. The conformal generator on leg $i$ is
\begin{equation}
\mathbb D_i^{MN}
=\frac1{\sqrt2}\left(
P_i^M\frac{\partial}{\partial P_{iN}}-P_i^N\frac{\partial}{\partial P_{iM}}
+Z_i^M\frac{\partial}{\partial Z_{iN}}-Z_i^N\frac{\partial}{\partial Z_{iM}}
\right).
\label{eq:generator}
\end{equation}
Ambient indices are contracted with $\eta_{MN}$.

A symmetric traceless bulk tensor is encoded by $\Phi_s(X,W)=\Phi_{M_1\cdots M_s}(X)W^{M_1}\cdots W^{M_s}$, with $X\cdot W=W^2=0$. The bulk generator is the Lie derivative along the Killing vector $\xi^{MN}$:
\begin{equation}
\begin{split}
\xi^{MN}&=\frac1{\sqrt2}\left(X^M\frac{\partial}{\partial X_N}-X^N\frac{\partial}{\partial X_M}\right),\\
\mathbb D_X^{MN}:=\mathcal L_{\xi^{MN}}
&=\frac1{\sqrt2}\left(
X^M\frac{\partial}{\partial X_N}-X^N\frac{\partial}{\partial X_M}
+W^M\frac{\partial}{\partial W_N}-W^N\frac{\partial}{\partial W_M}
\right).
\end{split}
\label{eq:bulk-generator}
\end{equation}
For a tangent one-form, this gives
\begin{equation}
(\mathbb D_X^{MN}A)_Q
=\frac1{\sqrt2}\left[
\left(X^M\partial_X^N-X^N\partial_X^M\right)A_Q
+\delta_Q^M A^N-\delta_Q^N A^M
\right].
\label{eq:lie-one}
\end{equation}
For a general rank-two tensor the Lie derivative acts on both indices, irrespective of the symmetry of the tensor.

For a vector, the bulk-to-boundary kernel has one index at each endpoint. Its polarized form is $E_i(X,W;P_i,Z_i)=W^Q E_{QS}(X;P_i)Z_i^S$, with the components given in \eqref{eq:vector-kernel}. Covariance under the simultaneous action at $X$ and $P_i$ gives
\begin{equation}
\left(\mathbb D_X^{MN}+\mathbb D_i^{MN}\right)E_i(X,W;P_i,Z_i)=0.
\label{eq:kernel-ward}
\end{equation}
Conformal invariance of the boundary correlator gives the Ward identity
\begin{equation}
\left(\sum_{i=1}^n\mathbb D_i^{MN}\right)\cG_n=0.
\label{eq:total-ward}
\end{equation}
This conformal Ward identity is analogous to momentum conservation for flat-space scattering amplitudes~\cite{DiwakarEtAl2021,HRT2022}.

For a set of external labels $I$, define $\mathbb D_I^{MN}=\sum_{i\in I}\mathbb D_i^{MN}$ and
\begin{equation}
\cC_X=-\mathbb D_X^2,
\qquad
\cC_{X,I}=-\mathbb D_I^2.
\label{eq:ads-channel}
\end{equation}
Here $\mathbb D_i\cdot\mathbb D_j=\mathbb D_i^{MN}\mathbb D_{j,MN}$ and $\mathbb D_I^2=\mathbb D_I\cdot\mathbb D_I$; the same contraction defines $\mathbb D_X^2$. The first operator acts on the bulk point and its tensor indices; the second acts on the boundary data of the legs in $I$. The label $X$ identifies the AdS symmetry factor. On a single insertion the Casimir eigenvalue equation is
\begin{equation}
\cC_{X,i}\cG_n
=\bigl[\Delta_i(\Delta_i-d)+s_i(s_i+d-2)\bigr]\cG_n.
\label{eq:single-eigen}
\end{equation}

For the multiparticle gauge field $A_{I,Q}^a(X;\{e_i\}_{i\in I})$, the open bulk index is $Q$, the open color is $a$, and $I$ labels the boundary sources. Its construction is given in section~\ref{subsec:perturbiner}. Covariance of the propagators and vertices gives the first identity below. Commuting bulk and boundary derivatives then gives the second~\cite{HRT2022}:
\begin{equation}
\begin{split}
(\mathbb D_X^{MN}A_I^a)_Q&=-\mathbb D_I^{MN}A_{I,Q}^a,\\
(\cC_X A_I^a)_Q
&=\cC_{X,I}A_{I,Q}^a.
\end{split}
\label{eq:bulk-boundary-casimir}
\end{equation}
This is an equality of two operator actions on a covariant bulk response. It does not assign a fixed Casimir eigenvalue to an interacting channel.

In the polarization representation, the AdS covariant derivative and Laplacian are~\cite[sec.~2]{CostaGoncalvesPenedones2014}
\begin{equation}
(\nabla_X)_M
=\Pi_M{}^N\frac{\partial}{\partial X^N}
+W_M X^N\frac{\partial}{\partial W^N},
\qquad
\nabla_X^2=(\nabla_X)^M(\nabla_X)_M.
\label{eq:embedding-covariant-derivative}
\end{equation}
On a tangent one-form the component derivative is $(\nabla_X)_M A_N=\Pi_M{}^Q\Pi_N{}^S\partial_{X^Q}A_S$. Each additional tensor index carries its own projector. These operators use the unit-radius metric; the physical Laplacian is $R^{-2}\nabla_X^2$. On a symmetric traceless rank-$s$ tensor, $\cC_X\Phi_s=[\nabla_X^2+s(s+d-1)]\Phi_s$~\cite{HRT2022}. Thus a scalar has $\cC_X\Phi_0=\nabla_X^2\Phi_0$, while a tangent one-form obeys
\begin{equation}
(\cC_X A)_M=(\nabla_X^2+d)A_M.
\label{eq:vector-casimir}
\end{equation}
In Lorenz gauge this is $R^2$ times the Maxwell kinetic operator.

For an internal symmetry factor $H_r$, let $\cC_{r,I}$ be its quadratic Casimir formed from the sum of generators on $I$. The combined channel operator is
\begin{equation}
\cC_I=\cC_{X,I}+\sum_r\beta_r\cC_{r,I}.
\label{eq:general-channel}
\end{equation}
The constants $\beta_r$ are fixed by the field equation. Pure AdS Yang--Mills has $\cC_I=\cC_{X,I}$; the sphere and flux terms determine the KK combination in section~\ref{sec:kk}. Each internal factor also has its own total Ward identity.

\subsection{The marked replacement and color algebra}
\label{subsec:replacement}

We now replace the momentum-square difference in \eqref{eq:flat-shift} by the difference of the two channel operators:
\begin{equation}
\delta_n f^{b a_n c}=\eta^{a_n}\delta^{bc}(\cC_C-\cC_B).
\label{eq:replacement}
\end{equation}
The two branch sets do not contain $n$. Therefore the differential operators do not act on the marked external wave. This has the form of the root-level null color replacement in Ref.~\cite{CPS2022}. We call it a candidate transformation until its invariance is proved for a particular theory.

There are two immediate consistency checks. Interchanging $B$ and $C$ reverses the sign of the weight, as it must for an antisymmetric structure constant. The Jacobi check uses the fact that every $\cC_I$ is made from the same quadratic form. For three disjoint branch sets one has
\begin{equation}
\begin{split}
(\cC_{B\cup C}-\cC_D)+(\cC_{C\cup D}-\cC_B)
+(\cC_{D\cup B}-\cC_C)
=\cC_{B\cup C\cup D}.
\end{split}
\label{eq:marked-jacobi}
\end{equation}
These are the three weights in a Jacobi relation involving the marked leg. The total Ward identities imply the complement relation
\begin{equation}
\cC_I\cG_n=\cC_{\bar I}\cG_n,
\label{eq:complement}
\end{equation}
where $\bar I$ contains all labels not in $I$. The same identity holds for each ordered coefficient $G_n$, since the color tensors carry no spacetime or internal coordinates. The equality holds on these invariant correlators, rather than on arbitrary functions. If $B\cup C\cup D$ contains every leg except $n$, the right-hand side of \eqref{eq:marked-jacobi} acts as $\cC_n$. We therefore choose the marked species to obey
\begin{equation}
\cC_n\cG_n=0.
\label{eq:marked-shell}
\end{equation}
This ensures compatibility with the marked Jacobi relation. The other Jacobi relations are untouched. No commutator of overlapping channel Casimirs is needed.

For pure AdS Yang--Mills, $\cC_n=\cC_{X,n}$, so \eqref{eq:marked-shell} holds for a conserved-current insertion with $\Delta=d-1$ and $s=1$. The massless scalars of section~\ref{sec:ym} have $\Delta=d$ and $s=0$, and also obey this condition. For the KK modes of the gauge connection, the single-leg condition involves the combined spacetime and internal Casimir, as checked in section~\ref{subsec:combined}. It is not a condition on arbitrary scalar masses.

The checks above make the replacement compatible with color reduction. They do not establish
\begin{equation}
\delta_n\cG_n^{a_1\cdots a_n}=0.
\label{eq:cfs}
\end{equation}
This last equation is the color-factor symmetry to be proved from the complete interaction. In particular, neither the Ward identity nor the free equation of the marked wave makes each internal branch a free solution.

\subsection{From color-factor symmetry to BCJ}
\label{subsec:ddm}

The implication of \eqref{eq:cfs} is purely algebraic. Fix the two endpoints of a Del Duca--Dixon--Maltoni (DDM) chain to be $1$ and $n-1$~\cite{DDM2000}. The full tree correlator is then
\begin{equation}
\cG_n^{a_1\cdots a_n}
=\sum_{\sigma\in\operatorname{Perm}\{2,\ldots,n-2,n\}}
 c(1,\sigma,n-1)G_n(1,\sigma,n-1).
\label{eq:ddm}
\end{equation}
Here $c(1,\sigma,n-1)$ is the half-ladder product of structure constants, oriented from leg $1$ to leg $n-1$. The coefficient $G_n$ retains the external spins, species, and internal polarizations. We use the usual tree color space modulo antisymmetry and Jacobi, rather than any additional identities peculiar to a small gauge group.

Hold fixed an ordering $\rho=(\rho_1,\ldots,\rho_{n-3})$ of the labels $2,\ldots,n-2$, and insert leg $n$ in each possible position. Let
\begin{equation}
U_j=\{1,\rho_1,\ldots,\rho_j\},\qquad 0\leq j\leq n-3,
\label{eq:U}
\end{equation}
be the set before the insertion. The set after it is its complement among the unmarked labels,
\begin{equation}
V_j=\{1,\ldots,n-1\}\setminus U_j.
\label{eq:V}
\end{equation}
We denote the complete ordering at that position by
\begin{equation}
\pi_j=(1,\rho_1,\ldots,\rho_j,n,\rho_{j+1},\ldots,\rho_{n-3},n-1).
\label{eq:ordering}
\end{equation}
Removing the marked color label from any of these chains leaves the same shorter chain. The replacement is therefore
\begin{equation}
\delta_n c(\pi_j)=\eta^{a_n}c(1,\rho,n-1)(\cC_{V_j}-\cC_{U_j}).
\label{eq:shorter-chain}
\end{equation}
If the complete correlator obeys \eqref{eq:cfs}, the coefficient of each independent shorter chain vanishes. This yields
\begin{equation}
\sum_{j=0}^{n-3}(\cC_{V_j}-\cC_{U_j})G_n(\pi_j)=0.
\label{eq:branch-bcj}
\end{equation}
Using \eqref{eq:complement} on each ordered correlator gives the equivalent fundamental relation
\begin{equation}
\sum_{j=0}^{n-3}(\cC_{U_j\cup\{n\}}-\cC_{U_j})G_n(\pi_j)=0.
\label{eq:fundamental-bcj}
\end{equation}
The branch form \eqref{eq:branch-bcj} is more convenient inside a rooted bulk calculation because its operators exclude the root. The second form displays the insertion of leg $n$ into a fixed ordering. In the flat-space limit it gives the usual fundamental BCJ relation.

At four points the unspecialized expression is
\begin{equation}
(\cC_{23}-\cC_1)G_4(1,4,2,3)
+(\cC_3-\cC_{12})G_4(1,2,4,3)=0.
\label{eq:four-general}
\end{equation}
If the single-leg eigenvalues in this formula vanish, it reduces to
\begin{equation}
\cC_{23}G_4(1,4,2,3)-\cC_{12}G_4(1,2,4,3)=0.
\label{eq:four-bcj}
\end{equation}
We now establish \eqref{eq:cfs} from the classical field equations, beginning with Yang--Mills theory in AdS.

%% file: sections/03_ym_scalars.tex
\section{YM and YM--BAS in \texorpdfstring{$\AdS_{d+1}$}{AdS(d+1)}}
\label{sec:ym}

Throughout this section we work in Euclidean $\AdS_{d+1}$, where $d\geq3$ is the dimension of the conformal boundary. We begin with pure Yang--Mills theory to identify the external wave, the interaction source, and the channel Casimir. We fix the boundary gauge potential as the source for the conserved current of dimension $d-1$~\cite{MarolfRoss2006}. We then include massless biadjoint scalars in standard quantization, with their quartic and cubic interactions. The same recursion computes the full YM--BAS theory, while the cancellation for a scalar root requires an argument of its own.

\subsection{Pure Yang--Mills theory and its external states}
\label{subsec:ym-start}

Write the gauge connection on the hyperboloid $X^2=-1$ as $R A_M(X)\,\dd X^M$, where $A_M=A_M^aT^a$ and $X^M A^a_M=0$. Bulk tensor indices $M,N,Q,\ldots$ are tangent at $X$ and are raised with the ambient metric $\eta^{MN}$. In physical units we write $\nabla_M=R^{-1}(\nabla_X)_M$ and $\nabla^2=R^{-2}\nabla_X^2$, with the tangent projection on every bulk index as in section~\ref{subsec:casimirs}. A tangent polarization $W$ encodes the vector as $A^a(X,W)=W^M A^a_M(X)$. Lowercase $a,b,c$ label gauge color. We choose an orthonormal color basis with invariant metric $\delta^{ab}$ and $[T^a,T^b]=f^{abc}T^c$. Repeated adjoint indices are summed, so $[U,V]^a=f^{abc}U^bV^c$. The coupling $e$ is included in the field strength,
\begin{equation}
F^a_{MN}=2\nabla_{[M}A^a_{N]}+e f^{abc}A^b_M A^c_N.
\label{eq:field-strength}
\end{equation}
We suppress an overall constant multiplying each action and its tree-level generating functional. Restoring it at fixed sources and couplings rescales all tree correlators by the same factor, which cancels from the homogeneous BCJ relations. Relative interaction coefficients are kept. The Euclidean action is
\begin{equation}
S_{\mathrm{YM}}=\frac{1}{4}\int_{\AdS}\sqrt g\,\dd X\,F^a_{MN}F^{a,MN}.
\label{eq:ym-action}
\end{equation}
Here $\sqrt g\,\dd X$ is the invariant volume on $\AdS_{d+1}$. For any adjoint tensor $U^a$, the gauge-covariant derivative acts as $(D_M U)^a=\nabla_M U^a+e f^{abc}A^b_M U^c$.

We use Lorenz gauge, $\nabla^M A^a_M=0$. The free equation is governed by
\begin{equation}
(\cK_1 A^a)_N=\left(\nabla^2+\frac d{R^2}\right)A^a_N=R^{-2}(\nabla_X^2+d)A^a_N.
\label{eq:ym-k1}
\end{equation}
The term $d/R^2$ comes from the curvature of AdS when the covariant derivatives in $\nabla^M F^a_{MN}$ are interchanged. We collect the derivative and interaction terms in the tensor
\begin{equation}
H^a_{MN}=2\nabla_M A^a_N-\nabla_N A^a_M+e f^{abc}A^b_M A^c_N.
\label{eq:ym-h}
\end{equation}
Both the symmetric and antisymmetric parts of $H^a_{MN}$ enter the source, so we need the action on both indices described in \eqref{eq:bulk-generator}. Writing $\cE^a_N=(D^M F_{MN})^a$, the Yang--Mills equation $\cE^a_N=0$ in Lorenz gauge takes the form
\begin{equation}
(\cK_1 A^a)_N=-e f^{abc}A^{b,M}H^c_{MN}.
\label{eq:ym-eom}
\end{equation}
The quadratic term in $H^c_{MN}$ supplies the four-gluon interaction. Keeping it will be essential below.

A current insertion of dimension $d-1$ has boundary data $(P_i,Z_i,a_i)$, with $P_i^2=P_i\cdot Z_i=0$ and $Z_i\sim Z_i+\alpha P_i$. The vector bulk-to-boundary propagator has one index $M$ at $X$ and one index $N$ at $P$. Contracting these indices with $W^M$ and $Z^N$ gives the polarized kernel. For a unit boundary point source the two forms are~\cite{Freedman1999,HRT2022}
\begin{equation}
\begin{aligned}
E_{MN}(X;P)&=\frac{\Gamma(d)}{2\pi^{d/2}\Gamma(d/2)}\frac{1}{R(-2P\cdot X)^{d-1}}
\left(\eta_{MN}-\frac{P_M X_N}{P\cdot X}\right),\\
E(X,W;P,Z)&=\frac{\Gamma(d)}{2\pi^{d/2}\Gamma(d/2)}\frac{1}{R(-2P\cdot X)^{d-1}}
\left(W\cdot Z-\frac{(W\cdot P)(X\cdot Z)}{P\cdot X}\right).
\end{aligned}
\label{eq:vector-kernel}
\end{equation}
Bulk tangency gives $X^M E_{MN}=0$, and $E_{MN}P^N=0$ ensures invariance under $Z\to Z+\alpha P$. The physical one-form $R E_{MN}(X;P)Z^N\dd X^M$ has unit tangential delta-function source. For leg $i$, write $E_{i,M}(X;P_i,Z_i)=E_{MN}(X;P_i)Z_i^N$ and $E_i(X,W;P_i,Z_i)=W^M E_{i,M}(X;P_i,Z_i)$. The one-form obeys $(\cK_1 E_i)_M=0$ and $\nabla^M E_{i,M}=0$.

The source for the boundary current $\mathcal{J}_N^a(P)$ is a one-form. On a fixed section of the projective null cone, we write its index raised as $j^{aN}(P)$, so that the source couples through $\int \dd\mu_\partial(P)\,j^{aN}(P)\mathcal{J}_N^a(P)$. Its embedding representative satisfies $P_N j^{aN}=0$ and is defined up to $j^{aN}\sim j^{aN}+P^N\chi^a$. The linear bulk solution is
\begin{subequations}\label{eq:boundary-source-and-wave}
\begin{equation}
A_M^{a,(1)}(X)=\int \dd\mu_\partial(P)\,E_{MN}(X;P)j^{aN}(P).
\label{eq:linear-vector-source}
\end{equation}
For insertions at $P_i$ with colors $a_i$ and polarizations $Z_i$, specialize to the point source
\begin{equation}
j^{aN}(P)=\sum_i j_i\,\delta^{aa_i}Z_i^N\,\delta_\partial(P,P_i),
\label{eq:vector-point-source}
\end{equation}
where $\delta_\partial$ is normalized with respect to $\dd\mu_\partial$. The $j_i$ are independent scalar strengths. Substitution into \eqref{eq:linear-vector-source} gives
\begin{equation}
A_M^{a,(1)}(X)=\sum_i j_i\,\psi_{i,M}^a(X;P_i,Z_i),
\qquad \psi_{i,M}^a(X;P_i,Z_i)=\delta^{aa_i}E_{MN}(X;P_i)Z_i^N .
\label{eq:color-wave}
\end{equation}
\end{subequations}

\subsection{The AdS color-dressed perturbiner}
\label{subsec:perturbiner}

To first order, a single point source produces the free wave in \eqref{eq:color-wave}. Two sources also produce a field generated by their interaction. At the next order, that field can interact with a third free wave, and a contact vertex can join three waves at once. Solving the classical equations in this way is the perturbiner method. Retaining the open and external color indices makes it color-dressed~\cite{MizeraSkrzypek2018,Naculich2023}. In AdS the free inputs are the boundary waves, and the inverse of the free equation is a bulk Green function~\cite{HRT2022,ArmstrongEtAl2022}.

Let $I$ be a nonempty subset of the selected external labels. In the part of the classical solution that is multilinear in these sources, write
\begin{equation}
A_M^a(X)=\sum_{\varnothing\ne I}A_{I,M}^a(X;\{e_i\}_{i\in I})\prod_{i\in I}j_i.
\label{eq:perturbiner-expansion}
\end{equation}
The coefficient $A_{I,M}^a(X;\{e_i\}_{i\in I})$ is the multiparticle current for the set $I$. Its external data are $e_i=(P_i,Z_i)$ for vector insertions; these arguments and the fixed external colors are suppressed below. Its open indices are the color $a$ and the tangent index $M$ at $X$. For a singleton we write $A_{\{i\},M}^a=\psi_{i,M}^a$, with the colored wave defined in \eqref{eq:color-wave}. Terms with repeated labels do not contribute to one derivative with respect to each selected source and need not be displayed.

We expand $H$ in the same way. Its coefficient follows directly from \eqref{eq:ym-h}:
\begin{equation}
H_{I,MN}^a=2\nabla_M A_{I,N}^a-\nabla_N A_{I,M}^a
+e f^{abc}\sum_{J\sqcup K=I}^{\mathrm{ord}}A_{J,M}^bA_{K,N}^c.
\label{eq:h-recursion}
\end{equation}
The sum is over ordered, nonempty, disjoint partitions $J\sqcup K=I$. Thus $J|K$ and $K|J$ are separate terms. They are partitions of a label set, not subdivisions of a color ordering.

The interaction source for the open end of the current is
\begin{equation}
S_{I,N}^a=-e f^{abc}\sum_{J\sqcup K=I}^{\mathrm{ord}}A_J^{b,M}H_{K,MN}^c.
\label{eq:source-recursion}
\end{equation}
The recursive equation takes the simple form
\begin{equation}
(\cK_1 A_I^a)_N=S_{I,N}^a.
\label{eq:current-eom}
\end{equation}
For $|I|\ge2$ the solution regular in the interior has no independent boundary source. Its vector bulk-to-bulk propagator $B_{1,MN'}(X,Y)$ is a bitensor with a tangent index at each point~\cite{DHokerPropagators1999}, so $X^M B_{1,MN'}=0$ and $B_{1,MN'}Y^{N'}=0$. In polarization variables it is $W^M B_{1,MN'}(X,Y)W'^{N'}$, with $W\cdot X=W'\cdot Y=0$. The inverse of $\cK_1$ acts on the source at $Y$ by
\begin{equation}
A_{I,M}^a(X)=\int_{\AdS}\sqrt{g(Y)}\,\dd Y\,
B_{1,MN'}(X,Y) S_I^{a,N'}(Y).
\label{eq:green-recursion}
\end{equation}
Here $S_I^{a,N'}=\eta^{N'Q'}S_{I,Q'}^a$, and the Green function acts diagonally in gauge color. The inverse is chosen so that the resulting current satisfies the gauge constraint. The identity $(D^N\cE_N)^a=\nabla^N\cE_N^a+e f^{abc}A^{b,N}\cE_N^c=0$ makes each source compatible with that constraint once the lower-order equations hold.

A two-particle example makes the meaning of the recursion concrete. Define the derivative part of the free tensor by $h_{i,MN}=2\nabla_M E_{i,N}-\nabla_N E_{i,M}$. Then
\begin{equation}
S_{12,N}^a=-e f^{aa_1a_2}
\left(E_1^M h_{2,MN}-E_2^M h_{1,MN}\right).
\label{eq:two-source}
\end{equation}
The contribution to the field is $A_{12,N}^a j_1 j_2$, with $A_{12,N}^a=(\cK_1^{-1}S_{12}^a)_N$. At the next order, \eqref{eq:source-recursion} contains both a free wave joined to a two-particle current and the commutator part of $H_{12,MN}^a$. The latter is the four-field contact vertex. No additional rule is required to restore contact diagrams.

To extract a correlator, select one external leg, say $n$, as the \emph{root}. This is simply the last external wave attached in the calculation; it is not a different type of particle. Set $I=\{1,\ldots,n-1\}$. The source $S_{I,M}^{a}$ contains the interactions of the other legs. At tree level the connected generating functional $W[j]=\log Z[j]$ is minus the renormalized Euclidean on-shell action~\cite{GKP1998,Witten1998,HRT2022}. Functional differentiation with respect to the vector source gives the current correlator with all boundary indices open:
\begin{subequations}\label{eq:vector-response-group}
\begin{equation}
\cG^{a_1\cdots a_n}_{n,N_1\cdots N_n}(P_1,\ldots,P_n)
=\left.\frac{\delta^n W[j]}
 {\delta j^{a_1 N_1}(P_1)\cdots\delta j^{a_n N_n}(P_n)}\right|_{j=0}.
\label{eq:vector-tensor-response}
\end{equation}
On the point sources \eqref{eq:vector-point-source}, the chain rule contracts precisely one index per insertion:
\begin{equation}
\left.\frac{\partial^n W}{\partial j_1\cdots\partial j_n}\right|_{j_i=0}
=Z_1^{N_1}\cdots Z_n^{N_n}\,
 \cG^{a_1\cdots a_n}_{n,N_1\cdots N_n}(P_1,\ldots,P_n)
\equiv \cG_n^{a_1\cdots a_n}(e_1,\ldots,e_n).
\label{eq:vector-polarized-response}
\end{equation}
Attaching leg $n$ to $S_{I,M}^{a_n}$ gives the term multilinear in the strengths,
\begin{equation}
W_{n|I}=-\left(\prod_{i=1}^n j_i\right)
\int_{\AdS}\sqrt g\,\dd X\,Z_n^N E^M{}_{N}(X;P_n) S_{I,M}^{a_n}(X).
\label{eq:root-functional}
\end{equation}
\end{subequations}
Reading off its coefficient gives
\begin{equation}
\cG_n^{a_1\cdots a_n}(e_1,\ldots,e_n)
=-\int_{\AdS}\sqrt g\,\dd X\,Z_n^N E^M{}_{N}(X;P_n) S_{I,M}^{a_n}(X),\qquad n\ge3.
\label{eq:root-pairing}
\end{equation}
This is the color-dressed form of the source-gluing rule~\cite{HRT2022}.\footnote{The color-ordered prescription in boundary momentum space averages over cyclic choices of root to remove boundary terms that would spoil cyclicity~\cite[eq.~(20)]{ArmstrongEtAl2022}. Here the root selects one of the commuting boundary-source derivatives of $W[j]$, so any root gives the same renormalized color-dressed correlator at separated points.} Each source strength occurs once in \eqref{eq:root-functional}, so the derivative carries no extra factorial. The two-point function is read from the quadratic action.

The integral in \eqref{eq:root-pairing} denotes the renormalized pairing of appendix~\ref{app:boundary}. When subtraction is required, we take the finite part after removing the terms fixed by the boundary expansion.

\begin{figure}[H]
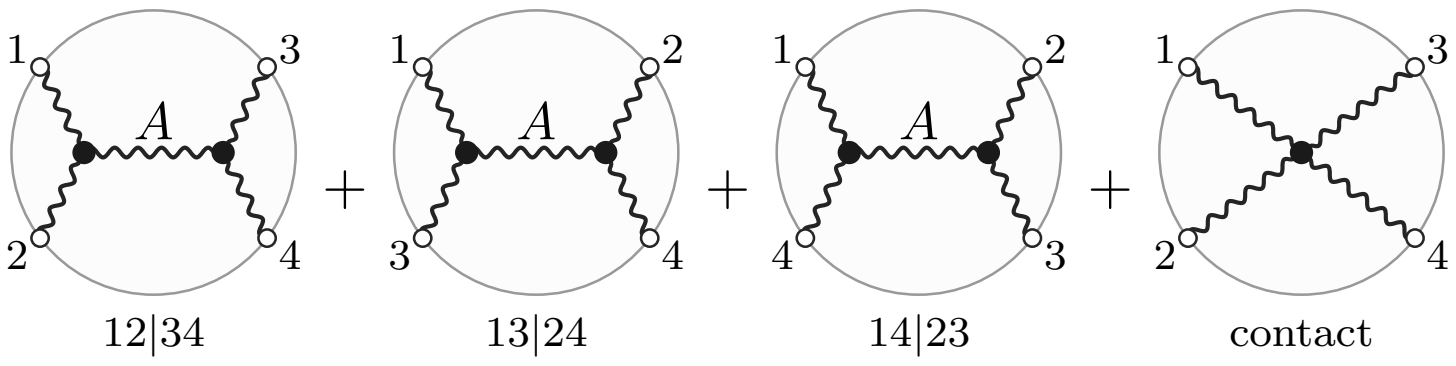

 \centering
 \WDpanel{1}{5D77D6ADF276D78BC3521C1A5FF1CBE4}{%
\WDlegs{vector}{vector}{vector}{vector}
 \WDcell{\WDexchange{1}{2}{3}{4}{vector}{A}}{$12|34$}\WDplus
 \WDcell{\WDexchange{1}{3}{2}{4}{vector}{A}}{$13|24$}\WDplus
 \WDcell{\WDexchange{1}{4}{2}{3}{vector}{A}}{$14|23$}\WDplus
 \WDcell{\WDcontact}{contact}%
 }
 \caption{Color-dressed four-current correlator in \eqref{eq:wd-ym-four}.
 Numbered points lie on the AdS boundary and filled dots denote integrated bulk
 vertices. A wavy line carries an AdS vector and a straight solid line carries
 an AdS scalar throughout. At fixed cyclic order $(1,2,3,4)$ the middle exchange
 drops out, leaving the two planar channels and the color-ordered contact vertex.}
 \label{fig:wd-ym-four}
\end{figure}

\paragraph{\texorpdfstring{{\boldmath$\langle \mathcal{J}\,\mathcal{J}\,\mathcal{J}\rangle$}}{<J J J>}.}
Let $\mathcal{J}^a$ denote the boundary current dual to $A_M^a$. Equations~\eqref{eq:root-pairing} and \eqref{eq:two-source} give
\begin{equation}
\cG_3^{a_1a_2a_3}
=e f^{a_3a_1a_2}\int_{\AdS}\sqrt g\,\dd X\,
 E_3^M\big(E_1^N h_{2,NM}-E_2^N h_{1,NM}\big).
\label{eq:ym-root-three}
\end{equation}
\paragraph{\texorpdfstring{{\boldmath$\langle \mathcal{J}\,\mathcal{J}\,\mathcal{J}\,\mathcal{J}\rangle$}}{<J J J J>}.}
The ordered partitions in \eqref{eq:source-recursion} give the color-dressed result
\begin{equation}
\cG_4^{a_1\cdots a_4}
=e f^{a_4bc}\int_{\AdS}\sqrt g\,\dd X\,E_4^M
\sum_{\mathrm{cyc}(123)}
\big(A_i^{b,N}H_{jk,NM}^c+A_{jk}^{b,N}H_{i,NM}^c\big),
\label{eq:ym-root-four}
\end{equation}
where $(i,j,k)$ runs over $(1,2,3)$ and its cyclic rotations. 
To read off the Witten diagrams directly from \eqref{eq:ym-root-four}, insert
$A^a_{ij}=B_1*S^a_{ij}$ for each of the three possible pairs. For example, the $12|34$
exchange is the pairing of two copies of \eqref{eq:two-source} after integrating by
parts at the root vertex.
\begin{equation}
 \mathcal W^A_{12|34}
 =-\!\int_{\AdS}\!\sqrt{g(X)}\,\dd X\!\int_{\AdS}\!\sqrt{g(Y)}\,\dd Y\,
 S_{12}^{b,M}(X)\,B_{1,MN'}(X,Y)\,S_{34}^{b,N'}(Y).
 \label{eq:wd-ym-exchange}
\end{equation}
Write $\mathcal W^T_{ij|kl}$ for this signed exchange with internal field $T$,
including the color factors at both vertices. We write $\mathcal W_{\rm ct}$ for
the signed integral of the local four-field vertex, including all of its color
contractions. The term in $H^a_{ij,MN}$ bilinear in external waves supplies this
contact interaction. The full four-point correlator is therefore
\begin{equation}
 \cG_4^{a_1\cdots a_4}(\mathcal{J},\mathcal{J},\mathcal{J},\mathcal{J})=
 \mathcal W^A_{12|34}+\mathcal W^A_{13|24}+\mathcal W^A_{14|23}
 +\mathcal W_{\rm ct}^{A^4}.
 \label{eq:wd-ym-four}
\end{equation}
External data and gauge colors are implicit in this and the following four-point formulas.
Figure~\ref{fig:wd-ym-four} shows the four terms before taking any color ordering.

\paragraph{\texorpdfstring{{\boldmath$\langle \mathcal{J}\,\mathcal{J}\,\mathcal{J}\,\mathcal{J}\,\mathcal{J}\rangle$}}{<J J J J J>}.}
Set $I=\{1,2,3,4\}$ and let $I_i=I\setminus\{i\}$. The same fixed-root formula gives
\begin{equation}
\begin{aligned}
\cG_5^{a_1\cdots a_5}
={}& e f^{a_5bc}\int_{\AdS}\sqrt g\,\dd X\,E_5^M
\bigg[
 \sum_{i\in I}\big(A_i^{b,N}H_{I_i,NM}^c+A_{I_i}^{b,N}H_{i,NM}^c\big)\\
&\hspace{24mm}+
 \sum_{ij|kl}\big(A_{ij}^{b,N}H_{kl,NM}^c+A_{kl}^{b,N}H_{ij,NM}^c\big)
\bigg],
\end{aligned}
\label{eq:ym-root-five}
\end{equation}
where $ij|kl$ runs over $12|34$, $13|24$, and $14|23$. Here $A_i$ and $H_i$ denote the singleton coefficients, with their color and tensor indices displayed in the sums. The first sum joins one leg to a three-particle current and the second joins two pairs.

To identify the individual Witten diagrams, choose legs $1$ and $n$ as the endpoints in the DDM decomposition \eqref{eq:ddm}. The coefficient of the half-ladder with ordering $(1,\ldots,n)$ is the partial correlator $G_n(1,\ldots,n)$. For tangent one-forms $u,v,w,t$, write $f(u)_{MN}=\nabla_Mu_N-\nabla_Nu_M$. The cubic and quartic vertices of \eqref{eq:ym-action} in this ordering are
\begin{subequations}\label{eq:ym-ordered-vertices}
\begin{align}
\mathcal V_3(u,v,w)
 &=e\int_{\AdS}\sqrt g\,\dd X\,
 \big[f(u)_{MN}v^Mw^N+f(v)_{MN}w^Mu^N+f(w)_{MN}u^Mv^N\big],\label{eq:ym-ordered-cubic}\\
\mathcal V_4(u,v,w,t)
 &=e^2\int_{\AdS}\sqrt g\,\dd X\,
 \big[2(u\!\cdot\!w)(v\!\cdot\!t)-(u\!\cdot\!v)(w\!\cdot\!t)-(u\!\cdot\!t)(v\!\cdot\!w)\big].\label{eq:ym-ordered-quartic}
\end{align}
\end{subequations}
Each external argument is $E_{i,M}=E_{MN}(X;P_i)Z_i^N$. Stripping the color factor from \eqref{eq:two-source} gives the tangent current $J_{ij,M}$. Attaching a vector internal line to this vertex gives
\begin{subequations}\label{eq:ym-ordered-branch}
\begin{align}
J_{ij,M}&=-e\big(E_i^N h_{j,NM}-E_j^N h_{i,NM}\big),\label{eq:ym-ordered-pair-source}\\
U_{ij,M}(X)&=-\int_{\AdS}\sqrt{g(Y)}\,\dd Y\,
 B_{1,M}{}^{N'}(X,Y)J_{ij,N'}(Y).\label{eq:ym-ordered-pair-current}
\end{align}
\end{subequations}
The quadratic Euclidean action has kinetic operator $-\cK_1$ on transverse fields, so its inverse is $-B_1$ and the ordered two-particle field in \eqref{eq:green-recursion} is $-U_{ij}$. For homogeneous internal data or separated external insertions, integrating by parts on the third leg gives $\mathcal V_3(E_i,E_j,w)=\int_{\AdS}\sqrt g\,\dd X\,w^M J_{ij,M}$.

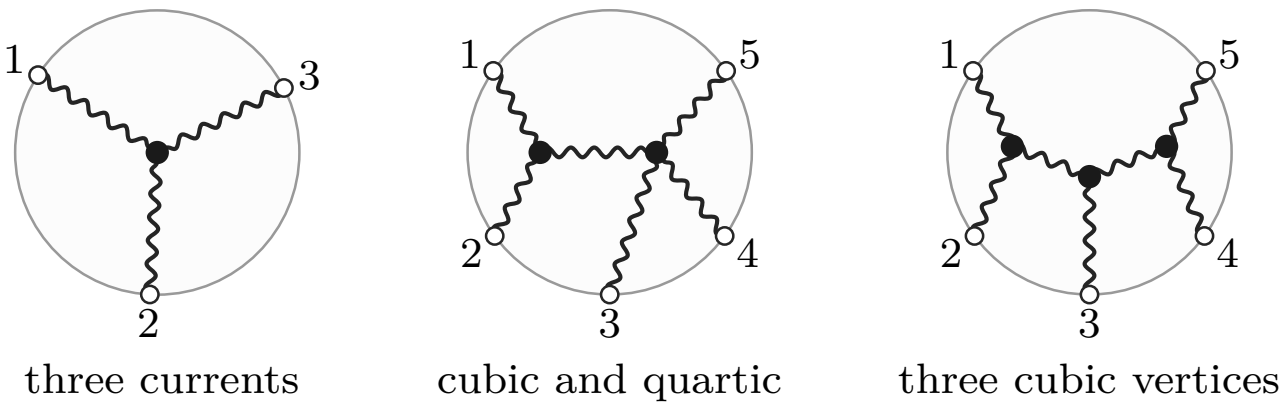
\begin{figure}[H]
 \centering
 \WDpanel{2}{FC3334F2FC672FA638ACA365CA0C8941}{%
\begin{tabular}{@{}c@{\qquad}c@{\qquad}c@{}}
 \begin{tikzpicture}[wd picture]
 \draw[wd disk] (0,0) circle[radius=.94cm];
 \foreach \n/\ang in {1/147,2/267,3/27}{
  \draw[wd vector] (\ang:.94)--(0,0);
  \node[wd point] at (\ang:.94) {};
  \node[font=\scriptsize,inner sep=0pt] at (\ang:1.13){$\n$};}
 \node[wd vertex] at (0,0) {};
 \end{tikzpicture}
 &
 \begin{tikzpicture}[wd picture]
 \draw[wd disk] (0,0) circle[radius=.94cm];
 \coordinate(l) at (-.46,0); \coordinate(r) at (.31,0);
 \foreach \n/\ang/\dest in {1/145/l,2/216/l,3/270/r,4/324/r,5/35/r}{
  \draw[wd vector] (\ang:.94)--(\dest);
  \node[wd point] at (\ang:.94) {};
  \node[font=\scriptsize,inner sep=0pt] at (\ang:1.13){$\n$};}
 \draw[wd vector](l)--(r);
 \foreach \v in {l,r}{\node[wd vertex] at (\v) {};}
 \end{tikzpicture}
 &
 \begin{tikzpicture}[wd picture]
 \draw[wd disk] (0,0) circle[radius=.94cm];
 \coordinate(l) at (-.51,.04); \coordinate(c) at (0,-.16); \coordinate(r) at (.51,.04);
 \foreach \n/\ang/\dest in {1/145/l,2/216/l,3/270/c,4/324/r,5/35/r}{
  \draw[wd vector] (\ang:.94)--(\dest);
  \node[wd point] at (\ang:.94) {};
  \node[font=\scriptsize,inner sep=0pt] at (\ang:1.13){$\n$};}
 \draw[wd vector](l)--(c);\draw[wd vector](c)--(r);
 \foreach \v in {l,c,r}{\node[wd vertex] at (\v) {};}
 \end{tikzpicture}\\[2pt]
 {\scriptsize three currents}&{\scriptsize cubic and quartic}&{\scriptsize three cubic vertices}
 \end{tabular}%
 }
 \caption{Color-ordered YM correlators in \eqref{eq:ym-witten-three} and
 \eqref{eq:ym-witten-five}. The three-point function has a single cubic vertex.
 At five points each of the two displayed trees has five cyclic placements,
 giving ten planar diagrams.}
 \label{fig:wd-ym-three-five}
\end{figure}

Inserting the ordered currents into \eqref{eq:root-pairing} now gives
\begin{subequations}\label{eq:ym-witten-low}
\begin{align}
G_3(1,2,3)={}&-\mathcal V_3(E_1,E_2,E_3),\label{eq:ym-witten-three}\\
G_4(1,2,3,4)={}&\mathcal V_3(U_{12},E_3,E_4)+\mathcal V_3(U_{23},E_4,E_1)-\mathcal V_4(E_1,E_2,E_3,E_4),\label{eq:ym-witten-four}\\
G_5(1,2,3,4,5)={}&\sum_{\mathrm{cyc}(12345)}
 \big[\mathcal V_4(U_{12},E_3,E_4,E_5)-\mathcal V_3(U_{12},E_3,U_{45})\big].\label{eq:ym-witten-five}
\end{align}
\end{subequations}
At four points the exchanges are in the $12$ and $23$ channels. At five points the cubic splittings at leg $5$ are $1|234$, $12|34$, $123|4$ and the quartic splittings are $1|2|34$, $1|23|4$, $12|3|4$. Expanding the three-particle currents and using the symmetry of the bulk propagator gives the two planar topologies in figure~\ref{fig:wd-ym-three-five}.

\subsection{The Yang--Mills color-factor symmetry}
\label{subsec:ym-proof}

Apply the color replacement \eqref{eq:replacement} directly to the color-dressed correlator \eqref{eq:root-pairing}, with $I=\{1,\ldots,n-1\}$. In each term of \eqref{eq:source-recursion} the marked factor is $f^{a_nbc}$, so its replacement is $\eta^{a_n}\delta^{bc}(\cC_{X,J}-\cC_{X,K})$. Both channel operators act on the branches, giving
\begin{equation}
\delta_n\cG_n^{a_1\cdots a_n}(e_1,\ldots,e_n)
=eR^2\eta^{a_n}\int_{\AdS}\sqrt g\,\dd X\,
 Z_n^Q E^N{}_{Q}(X;P_n)\,\cX_{I,N}(X),
\label{eq:replaced-pairing}
\end{equation}
where the color source at the root is
\begin{equation}
\cX_{I,N}=\sum_{J\sqcup K=I}^{\mathrm{ord}}\left[
 (\cK_1A_J^a)^M H^a_{K,MN}-A_J^{a,M}(\cK_2 H_K^a)_{MN}\right].
\label{eq:replaced-source}
\end{equation}
Indeed, covariance of the external waves, the vertices and the bulk propagator gives the Ward identity for each current,
\begin{equation}
(\mathbb D_X^{MN} A_I^a)_Q+\sum_{i\in I}\mathbb D_i^{MN} A_{I,Q}^a=0.
\label{eq:current-ward}
\end{equation}
The bulk generator rotates the open index $Q$. By \eqref{eq:bulk-boundary-casimir} and \eqref{eq:vector-casimir}, its quadratic Casimir gives
\begin{equation}
\cC_{X,I}A_{I,Q}^a=R^2(\cK_1A_I^a)_Q=R^2 S_{I,Q}^a.
\label{eq:current-casimir}
\end{equation}
On $H_{I,MN}^a$ the generator rotates both indices, giving the rank-two operator $R^2\cK_2$ of \eqref{eq:app-k2-ads}.

The two kinetic operators in \eqref{eq:replaced-source} act on opposite branches, as in Green's identity. For vector fields a derivative can also carry the free index $N$. The Bianchi identity and the lower-order equations separate the divergence of the stress tensor from this longitudinal term. On the classical solution only the gradient survives, as derived in appendix~\ref{app:ym-identity},
\begin{subequations}\label{eq:ym-current-gradient}
\begin{align}
\cX_{I,N}
 &=\nabla_N\big(\nabla_M\mathcal Z^M-2\mathcal L_{\mathrm{YM}}\big)_I
 =\nabla_N\Xi_{0,I},\label{eq:ym-noether-step}\\
\Xi_0&=e\,\partial_e\mathcal L_{\mathrm{YM}}
 =\frac e2f^{abc}F^a_{MN}A^{b,M}A^{c,N},\label{eq:ym-potential}
\end{align}
\end{subequations}
Here $\mathcal Z^M=A^a_Q F^{a,MQ}$, and $\Xi_{0,I}$ is the coefficient of $\prod_{i\in I}j_i$ in the Yang--Mills color potential $\Xi_0$. At this order every term proportional to a field equation vanishes by the recursion for proper subsets of $I$. For separated insertions and integer $d\geq3$, the transverse root wave pairs to zero with this gradient under the boundary conditions of appendix~\ref{app:boundary}. Hence
\begin{equation}
\delta_n\cG_n^{a_1\cdots a_n}(e_1,\ldots,e_n)=0.
\label{eq:ym-color-invariance}
\end{equation}
For any fixed ordering $\rho$ of $2,\ldots,n-2$, the DDM decomposition of section~\ref{subsec:ddm} gives the BCJ relation moving leg $n$,
\begin{equation}
\sum_{j=0}^{n-3}
\mathbb D_n\cdot\mathbb D_{U_j}\,
G_n(\pi_j)=0.
\label{eq:ym-bcj-explicit}
\end{equation}
Here $\mathbb D_{U_j}=\mathbb D_1+\sum_{k=1}^{j}\mathbb D_{\rho_k}$ and $\pi_j=(1,\rho_1,\ldots,\rho_j,n,\rho_{j+1},\ldots,\rho_{n-3},n-1)$, so the external wave of leg $n$ moves with its boundary data. The single-leg equation $\mathbb D_n^2G_n=0$ makes this equivalent to the weight $-(\mathbb D_{U_j\cup\{n\}}^2-\mathbb D_{U_j}^2)$ in \eqref{eq:fundamental-bcj}, up to a common factor of $-2$.

\subsection{Yang--Mills theory coupled to biadjoint scalars}
\label{subsec:yms}

The massless biadjoint scalar $\phi^{a\tilde a}$ carries a gauge-color index $a$ and an adjoint index $\tilde a=1,\ldots,q$ of a second Lie algebra. Repeated indices of each color algebra are contracted with its invariant metric. In orthonormal bases these are $\delta^{ab}$ and $\delta^{\tilde a\tilde b}$, and the structure constants are $f^{abc}$ and $\widetilde f^{\tilde a\tilde b\tilde c}$. The gauge-covariant derivative is $(D_M\phi)^{a\tilde a}=\nabla_M\phi^{a\tilde a}+e f^{abc}A^b_M\phi^{c\tilde a}$. The Euclidean YM--BAS Lagrangian is~\cite[sec.~4.2]{CHY2015}
\begin{equation}
\begin{split}
\mathcal L_{\mathrm{YM\text{--}BAS}}={}&\frac14F^a_{MN}F^{a,MN}
+\frac12(D_M\phi)^{a\tilde a}(D^M\phi)^{a\tilde a}\\
&+\frac{e^2}{4} f^{abc}f^{ab'c'}\,\phi^{b\tilde a}\phi^{c\tilde b}\phi^{b'\tilde a}\phi^{c'\tilde b}\\
&+\frac{e\lambda}{3}f^{abc}\widetilde f^{\tilde a\tilde b\tilde c}\,\phi^{a\tilde a}\phi^{b\tilde b}\phi^{c\tilde c}.
\end{split}
\label{eq:yms-action}
\end{equation}
The quartic coefficient is fixed by Yang--Mills dimensional reduction, and $\lambda$ sets the relative cubic coupling. At $\lambda=0$ this action reduces to the dimensionally reduced Yang--Mills--scalar theory, so that case is included below. The second Lie algebra acts on flavor, whereas the color ordering in the BCJ relation refers to the gauge algebra.

For the local calculation, write $\mathcal L_{\mathrm{YM\text{--}BAS}}=\mathcal L_0+V_3$, where
\begin{equation}
V_3=\frac{e\lambda}{3}f^{abc}\widetilde f^{\tilde a\tilde b\tilde c}\,\phi^{a\tilde a}\phi^{b\tilde b}\phi^{c\tilde c}.
\label{eq:cubic-potential}
\end{equation}
Its variation, $\delta V_3=P^{a\tilde a}\delta\phi^{a\tilde a}$, defines
\begin{equation}
P^{a\tilde a}=e\lambda f^{abc}\widetilde f^{\tilde a\tilde b\tilde c}\,\phi^{b\tilde b}\phi^{c\tilde c}.
\label{eq:cubic-gradient}
\end{equation}
Varying the action and imposing $\nabla^M A_M^a=0$ gives the scalar equation with its free kinetic operator on the left,
\begin{equation}
\begin{split}
\nabla^2\phi^{a\tilde a}={}&-2e f^{abc}A^{b,M}\nabla_M\phi^{c\tilde a}+P^{a\tilde a}\\
&-e^2 f^{abc}f^{cb'c'}\Big(A^{b,M}A^{b'}_M\phi^{c'\tilde a}
 +\phi^{b\tilde b}\phi^{b'\tilde b}\phi^{c'\tilde a}\Big).
\end{split}
\label{eq:yms-scalar-eom}
\end{equation}
The scalar kinetic term also sources the vector equation,
\begin{equation}
(\cK_1 A^a)_N=-e f^{abc}A^{b,M}H^c_{MN}
 +e f^{abc}\phi^{b\tilde b}(D_N\phi)^{c\tilde b}.
\label{eq:yms-vector-eom}
\end{equation}

Let $\mathcal V$ and $\mathcal S$ be the sets of vector and scalar insertions. The boundary data $e_i$ are $(P_i,Z_i)$ for $i\in\mathcal V$ and $(P_i,\xi_i)$ for $i\in\mathcal S$. The independent sources for the current and the scalar operator are
\begin{subequations}\label{eq:yms-boundary-sources}
\begin{align}
j^{aN}(P)&=\sum_{i\in\mathcal V} j_i\,\delta^{aa_i}Z_i^N\,\delta_\partial(P,P_i),
\label{eq:yms-vector-point-source}\\
j_\phi^{a\tilde a}(P)&=\sum_{i\in\mathcal S} j_i\,\delta^{aa_i}\xi_i^{\tilde a}\,\delta_\partial(P,P_i).
\label{eq:yms-scalar-point-source}
\end{align}
\end{subequations}
Only a vector source carries the boundary spacetime index $N$. A scalar insertion with flavor polarization $\xi_i^{\tilde a}$ produces the free wave
\begin{equation}
\psi_i^{a\tilde a}(X;P_i)=\delta^{aa_i}\xi_i^{\tilde a}E_d(X;P_i)=\delta^{aa_i}\xi_i^{\tilde a}\frac{\Gamma(d)}{\pi^{d/2}\Gamma(d/2)}\frac{1}{(-2P_i\cdot X)^d}.
\label{eq:scalar-wave}
\end{equation}
For $d\geq3$, $m_\phi^2=0$ lies above the alternative-quantization window~\cite{KlebanovWitten1999}. The scalar has dimension $\Delta_\phi=d$, and its single-leg AdS Casimir vanishes, as for the massless vector. Expanding both fields in the point-source strengths $j_i$ gives
\begin{subequations}\label{eq:yms-perturbiner}
\begin{align}
A_M^a(X)
 &=\sum_{\varnothing\ne I}A_{I,M}^a(X;\{e_i\}_{i\in I})\prod_{i\in I}j_i,\label{eq:yms-vector-expansion}\\
\phi^{a\tilde a}(X)
 &=\sum_{\varnothing\ne I}\phi_I^{a\tilde a}(X;\{e_i\}_{i\in I})\prod_{i\in I}j_i.\label{eq:yms-scalar-expansion}
\end{align}
\end{subequations}
For a vector leg the initial data are $(A_{\{i\},M}^a,\phi_{\{i\}}^{a\tilde a})=(\psi_{i,M}^a,0)$, with $\psi_{i,M}^a$ in \eqref{eq:color-wave}. For a scalar leg they are $(0,\psi_i^{a\tilde a})$, with $\psi_i^{a\tilde a}$ in \eqref{eq:scalar-wave}. An interacting branch can carry either field.

To organize the recursion, combine the fields into $\mathcal A^a_{\widehat M}=(A^a_M,\phi^{a\tilde a})$, where $\widehat M$ denotes either an AdS tangent index or an auxiliary flavor direction. In the latter directions $\nabla^{\tilde a}=0$ and $(D^{\tilde a}U)^a=e f^{abc}\phi^{b\tilde a}U^c$. The combined field strength has components $\mathcal F^a_{MN}=F^a_{MN}$, $\mathcal F^a_M{}^{\tilde b}=-\mathcal F^{a,\tilde b}{}_{M}=(D_M\phi)^{a\tilde b}$, and $\mathcal F^{a,\tilde b\tilde c}=e f^{abc}\phi^{b\tilde b}\phi^{c\tilde c}$. The terms from $\mathcal L_0$ are collected in $H^{(0),a}_{\widehat M\widehat N}=\nabla_{\widehat M}\mathcal A^a_{\widehat N}+\mathcal F^a_{\widehat M\widehat N}$. The cubic potential affects only the purely internal component. The mixed components are
\begin{equation}
H^a_M{}^{\tilde b}=2\nabla_M\phi^{a\tilde b}+e f^{abc}A_M^b\phi^{c\tilde b},
\qquad H^{a,\tilde b}{}_{M}=-(D_M\phi)^{a\tilde b}.
\label{eq:yms-mixed-h}
\end{equation}
The purely scalar component is
\begin{equation}
H^{a,\tilde b\tilde c}=e f^{abc}\phi^{b\tilde b}\phi^{c\tilde c}+\lambda\widetilde f^{\tilde b\tilde c\tilde d}\phi^{a\tilde d}.
\label{eq:shifted-h}
\end{equation}
On the right-hand side of \eqref{eq:yms-scalar-eom}, $-e f^{abc}\phi^{b\tilde b} H^{c,\tilde b\tilde a}$ supplies both the scalar quartic interaction and $+P^{a\tilde a}$. Taking the coefficient of $\prod_{i\in I}j_i$ in the coupled equations gives
\begin{subequations}\label{eq:yms-multiparticle-sources}
\begin{align}
(\cK_1 A_I^a)_M=S_{I,M}^a
 &=-e f^{abc}\sum_{J\sqcup K=I}^{\mathrm{ord}}
 \big(A_J^{b,N}H_{K,NM}^c+\phi_J^{b\tilde b} H_K^{c,\tilde b}{}_{M}\big),\label{eq:yms-vector-source}\\
\nabla^2\phi_I^{a\tilde a}=S_I^{a\tilde a}
 &=-e f^{abc}\sum_{J\sqcup K=I}^{\mathrm{ord}}
 \big(A_J^{b,M}H^c_{K,M}{}^{\tilde a}+\phi_J^{b\tilde b} H_K^{c,\tilde b\tilde a}\big).\label{eq:yms-scalar-source}
\end{align}
\end{subequations}
Here $H_{K,NM}^c$ is given by \eqref{eq:h-recursion}. The coefficients $H_K^{c,\tilde b}{}_{M}$, $H^c_{K,M}{}^{\tilde a}$ and $H_K^{c,\tilde b\tilde a}$ follow by expanding \eqref{eq:yms-mixed-h} and \eqref{eq:shifted-h} in the same source amplitudes. In particular, the scalar contribution to $S_{I,M}^a$ has the sign of $+e f^{abc}\phi^{b\tilde b}(D_M\phi)^{c\tilde b}$, while the cubic potential contributes $+P_I^{a\tilde a}$ to $S_I^{a\tilde a}$.

At each order $|I|\ge2$ the two sources are integrated against the corresponding bulk-to-bulk kernels:
\begin{subequations}\label{eq:yms-multiparticle-solutions}
\begin{align}
A_{I,M}^a(X)
 &=\int_{\AdS}\sqrt{g(Y)}\,\dd Y\, B_{1,MN'}(X,Y) S_I^{a,N'}(Y),\label{eq:yms-vector-current}\\
\phi_I^{a\tilde a}(X)
 &=\int_{\AdS}\sqrt{g(Y)}\,\dd Y\, B_0(X,Y) S_I^{a\tilde a}(Y).\label{eq:yms-scalar-current}
\end{align}
\end{subequations}
The scalar kernel $B_0$ inverts $\nabla^2$ on fields with homogeneous source data. Both kernels act diagonally in gauge color, and $B_0$ also acts diagonally in flavor. The Casimir rotates each open AdS index of $H_{K,\widehat M\widehat N}^a$ and acts trivially on a flavor index.

Choose $I=\{1,\ldots,n-1\}$. Differentiation with respect to $j^{a_n N}(P_n)$ leaves a boundary index $N$ for a vector root. Differentiation with respect to $j_\phi^{a_n\tilde a}(P_n)$ leaves the flavor index $\tilde a$ for a scalar root. Contracting with the appropriate polarization yields
\begin{subequations}\label{eq:yms-root-pairings}
\begin{align}
\cG_n^{a_1\cdots a_n}(e_1,\ldots,e_{n-1},(P_n,Z_n))
 &=-\int_{\AdS}\sqrt g\,\dd X\,Z_n^N E^M{}_N(X;P_n) S_{I,M}^{a_n}(X),
\label{eq:yms-vector-root-pairing}\\
\cG_n^{a_1\cdots a_n}(e_1,\ldots,e_{n-1},(P_n,\xi_n))
 &=-\int_{\AdS}\sqrt g\,\dd X\,\xi_n^{\tilde a} E_d(X;P_n) S_I^{a_n\tilde a}(X).
\label{eq:yms-scalar-root-pairing}
\end{align}
\end{subequations}

\begin{figure}[H]
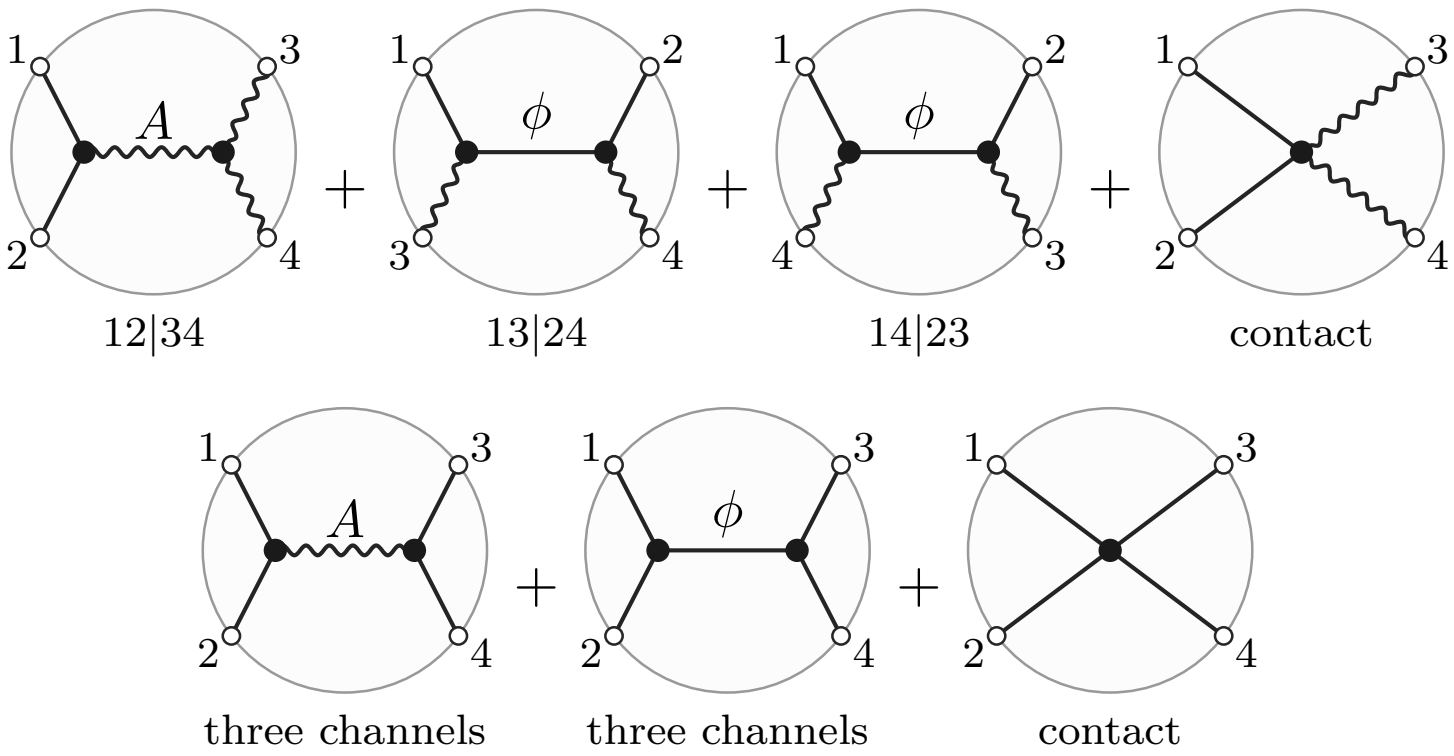

 \centering
 \WDpanel{3}{A85CBAB31A8CCA2196FF8F705511F0A0}{%
\WDlegs{scalar}{scalar}{vector}{vector}
 \WDcell{\WDexchange{1}{2}{3}{4}{vector}{A}}{$12|34$}\WDplus
 \WDcell{\WDexchange{1}{3}{2}{4}{scalar}{\phi}}{$13|24$}\WDplus
 \WDcell{\WDexchange{1}{4}{2}{3}{scalar}{\phi}}{$14|23$}\WDplus
 \WDcell{\WDcontact}{contact}\par\medskip
 \WDlegs{scalar}{scalar}{scalar}{scalar}
 \WDcell{\WDexchange{1}{2}{3}{4}{vector}{A}}{three channels}\WDplus
 \WDcell{\WDexchange{1}{2}{3}{4}{scalar}{\phi}}{three channels}\WDplus
 \WDcell{\WDcontact}{contact}%
 }
 \caption{YM--BAS four-point functions.
 The top row shows the mixed correlator \eqref{eq:wd-yms-mixed}, with scalars on legs 1 and 2.
 The bottom row shows the four-scalar correlator \eqref{eq:wd-yms-scalars}. Each exchange
 displayed on the bottom row represents its three labeled pairings in $\mathcal P_4$,
 and the contact vertex occurs once.}
 \label{fig:wd-yms-four}
\end{figure}

\paragraph{\texorpdfstring{{\boldmath$\langle \cO\,\cO\,\mathcal{J}\,\mathcal{J}\rangle$}}{<O O J J>}.}
The operator dual to $\phi^{a_i\tilde a_i}$ is $\mathcal O_\phi^{a_i\tilde a_i}$. On scalar leg $i$ we write $\mathcal O$ for the insertion $\xi_i^{\tilde a_i}\mathcal O_\phi^{a_i\tilde a_i}(P_i)$, leaving its gauge color $a_i$ open. Write $E_i=E_d(X;P_i)$ for a scalar wave and let $E_{j,M}=E_{MN}(X;P_j)Z_j^N$ be a vector wave.
For two scalar inputs $i,j$, and for a scalar $i$ paired with a vector $j$,
respectively, \eqref{eq:yms-multiparticle-sources} gives
\begin{align}
 S^{b}_{ij,M}\big|_{\phi_i\phi_j}
 &=e f^{ba_i a_j}(\xi_i\cdot\xi_j)
       (E_i\nabla_M E_j-E_j\nabla_M E_i), \label{eq:wd-yms-pair-vector}\\
 S_{ij}^{b\tilde a}\big|_{\phi_i A_j}
 &=2e f^{ba_i a_j}\xi_i^{\tilde a}\,E_j^M\nabla_M E_i .
 \label{eq:wd-yms-pair-scalar}
\end{align}
For the ordering of external species $(\mathcal O_\phi,\mathcal O_\phi,\mathcal{J},\mathcal{J})$,
the $12|34$ pairing joins an $A\phi\phi$ vertex to $AAA$ through $B_{1,MN'}$.
The two crossed pairings join two $A\phi\phi$ vertices through $B_0$. Together
with the local term from $(D_M\phi)^{a\tilde a}(D^M\phi)^{a\tilde a}/2$, this gives
\begin{equation}
 \cG_4^{a_1\cdots a_4}(\mathcal O_\phi,\mathcal O_\phi,\mathcal{J},\mathcal{J})=
 \mathcal W^A_{12|34}+\mathcal W^\phi_{13|24}
 +\mathcal W^\phi_{14|23}+\mathcal W_{\rm ct}^{A^2\phi^2}.
 \label{eq:wd-yms-mixed}
\end{equation}
\paragraph{\texorpdfstring{{\boldmath$\langle \cO\,\cO\,\cO\,\cO\rangle$}}{<O O O O>}.}
The cubic BAS interaction gives a second pair source,
\begin{equation}
 S_{ij}^{b\tilde a}\big|_{\phi_i\phi_j}
 =2e\lambda f^{ba_i a_j}\widetilde f^{\tilde a\tilde b\tilde c}
    \xi_i^{\tilde b}\xi_j^{\tilde c}E_iE_j .
 \label{eq:wd-yms-pair-bas}
\end{equation}
Each pairing therefore admits both
an $A$ exchange and a $\phi$ exchange. For generic external colors,
\begin{equation}
 \cG_4^{a_1\cdots a_4}(\mathcal O_\phi,\mathcal O_\phi,\mathcal O_\phi,\mathcal O_\phi)
 =\sum_{c\in\mathcal P_4}\big(\mathcal W^A_c+\mathcal W^\phi_c\big)
  +\mathcal W_{\rm ct}^{\phi^4},\qquad
 \mathcal P_4=\{12|34,13|24,14|23\}.
 \label{eq:wd-yms-scalars}
\end{equation}
The scalar exchange is proportional to $\lambda^2$. The contact vertex comes from
the quartic scalar interaction in \eqref{eq:yms-action}. Figure~\ref{fig:wd-yms-four} shows both expansions.

Apply the color replacement \eqref{eq:replacement} at leg $n$ of the correlators \eqref{eq:yms-root-pairings}. The replacement acts on the gauge structure constant at the root vertex. For the two choices of root we obtain
\begin{equation}
\begin{aligned}
\delta_n\cG_n^{a_1\cdots a_n}(e_1,\ldots,e_n)
&=eR^2\eta^{a_n}\int_{\AdS}\sqrt g\,\dd X\,
\begin{cases}
Z_n^N E^M{}_N(X;P_n)\,\cX_{I,M}(X),&n\in\mathcal V,\\[2pt]
\xi_n^{\tilde a} E_d(X;P_n)\,\cX_I^{\tilde a}(X),&n\in\mathcal S.
\end{cases}
\end{aligned}
\label{eq:yms-replaced-correlator}
\end{equation}
The YM--BAS color source $\cX_{I,\widehat N}$ is given by \eqref{eq:replaced-source} with $\mathcal A^a_{\widehat M}=(A_M^a,\phi^{a\tilde a})$ and the full $H^a_{\widehat M\widehat N}$, including \eqref{eq:shifted-h}. On the classical solution its two components are
\begin{subequations}
\begin{align}
\cX_{I,M}&=\nabla_M(\Xi_0+V_3)_I,\label{eq:cubic-vector-root}\\
\cX_I^{\tilde a}&=0.\label{eq:yms-scalar-root}
\end{align}
\end{subequations}
The YM--BAS color potential is $\Xi_0+V_3=e\,\partial_e\mathcal L_{\mathrm{YM\text{--}BAS}}$ at fixed fields and $\lambda$, with $V_3$ in \eqref{eq:cubic-potential} and
\begin{equation}
\Xi_0=\frac e2f^{abc}\mathcal F^a_{\widehat M\widehat N}\mathcal A^{b,\widehat M}\mathcal A^{c,\widehat N}.
\label{eq:yms-potential}
\end{equation}
Appendix~\ref{app:scalar-identities} derives both components from the coupled field equations. In the scalar component the terms quadratic in $\lambda$ cancel by the flavor Jacobi identity,
\begin{equation}
\widetilde f^{\tilde b\tilde a\tilde c}\widetilde f^{\tilde b\tilde d\tilde e}
f^{abc}\phi^{a\tilde c}\phi^{b\tilde d}\phi^{c\tilde e}=0.
\label{eq:flavor-jacobi-cancel}
\end{equation}
The scalar integrand thus vanishes pointwise. For a vector root the transverse wave pairs to zero with the gradient for separated insertions and $d\geq3$, as shown in appendix~\ref{app:boundary}. For either root,
\begin{equation}
\delta_n\cG_n^{a_1\cdots a_n}(e_1,\ldots,e_n)=0.
\label{eq:yms-color-invariance}
\end{equation}
The DDM decomposition then gives the BCJ relation moving leg $n$ for arbitrary mixtures of vectors and scalars,
\begin{equation}
\sum_{j=0}^{n-3}
\mathbb D_n\cdot\mathbb D_{U_j}\,
G_n(\pi_j)=0.
\label{eq:yms-bcj-explicit}
\end{equation}
Here $U_j$ and $\pi_j$ are defined by \eqref{eq:U} and \eqref{eq:ordering}, and the moved root may be either species. For a scalar, $\mathbb D_i^{MN}$ contains only the $P_i$ derivatives in \eqref{eq:generator}; its flavor polarization stays attached to that leg. Every external state obeys $\cC_{X,i}G_n=-\mathbb D_i^2G_n=0$, and the channel operator remains $\cC_{X,I}=-\mathbb D_I^2$. The relation includes the $\lambda=0$ case without a separate proof.

%% file: sections/04_kk.tex
\section{The gluon sector of SYM in \texorpdfstring{$\AdS_{d+1}\times S^3$}{AdS times S3}}
\label{sec:kk}

The brane constructions in table~\ref{tab:theory-summary} give distinct boundary theories, but each contains a localized SYM sector in $\AdS_{d+1}\times S^3$. At leading order in the large-$N$ and low-energy expansions, the connected four-point functions of scalar superprimaries exhibit a common color--kinematics structure for arbitrary KK weights~\cite{Alday2021}. We show that color-factor symmetry constrains higher-point functions with spinning external operators at arbitrary KK levels.

For these observables, only the SYM gluon propagates on internal lines at this order. In AdS language its polarizations give both vector and scalar KK exchanges, and its quartic gauge interaction supplies the contact diagrams. Exchange of ambient supergravity fields is suppressed at large $N$~\cite{Alday2021}. We therefore keep the full higher-dimensional gauge connection in the perturbiner and project its external legs onto the $\cO_p$, $\mathcal{J}_p$ and $\mathcal{F}_p$ modes. Their different AdS masses and sphere charges will fix the combination of Casimirs that enters the BCJ relation.

\subsection{The SYM gluon action in background flux}
\label{subsec:flux-model}

Let $A$ be the SYM connection one-form on $\mathcal M_{d+4}=\AdS_{d+1}(R)\times S^3(r)$, with curvature $F=\dd A+eA\wedge A$. At leading derivative order its Euclidean action is
\begin{equation}
 S[A]=\int_{\mathcal M_{d+4}}\left[\frac12\Tr(F\wedge\star F)
 +\zeta\,\mathrm{vol}_{\AdS_{d+1}}\wedge\omega_3(A)\right].
 \label{eq:flux-form-action}
\end{equation}
Here $\star$ is the Hodge dual for the product metric. The Chern--Simons three-form is
\begin{equation}
 \omega_3(A)=\Tr\!\left(A\wedge\dd A+\frac{2e}{3}A\wedge A\wedge A\right).
 \label{eq:cs-form}
\end{equation}
Its exterior derivative is $\dd\omega_3(A)=\Tr(F\wedge F)$. Integrating the microscopic coupling $C_d\wedge\Tr(F\wedge F)$ by parts therefore gives a bulk term proportional to $\dd C_d\wedge\omega_3(A)$, with pullbacks to the gauge locus understood. Since the electric flux is proportional to $\mathrm{vol}_{\AdS_{d+1}}$, only the sphere components of $\omega_3(A)$ enter \eqref{eq:flux-form-action}.

In components, write the connection as $A_{\mathcal M}=(A_M,A_\alpha)$. Here $\mathcal M=(M,\alpha)$ combines an AdS embedding-space index with an intrinsic sphere index. The constraint $X^M A_M=0$ leaves $d+4$ independent components per color among the $d+5$ component labels. Every AdS slot of a product tensor is tangent to $X^2=-1$. The tangent projector is $\Pi^{\mathcal M}{}_{\mathcal N}=\operatorname{diag}(\delta^M{}_N+X^M X_N,\delta^\alpha{}_\beta)$, with trace $d+4$. We use physical AdS components as in section~\ref{subsec:ym-start}, so the coordinate components along the unit hyperboloid are $R A_M$. AdS indices are contracted with $\eta^{MN}$ and sphere indices with the physical sphere metric. The product Levi--Civita derivative gives the field strength
\begin{equation}
 F_{\mathcal M\mathcal N}=2\nabla_{[\mathcal M}A_{\mathcal N]}+e[A_{\mathcal M},A_{\mathcal N}].
 \label{eq:kk-field-strength}
\end{equation}
We expand about vanishing non-Abelian field strength. Let $\Omega_{\alpha\beta\gamma}$ be the oriented sphere volume tensor, extended by zero in each AdS slot, so $\nabla_{\mathcal M}\Omega_{\mathcal N\mathcal P\mathcal Q}=0$. With $G=g\,g_{S^3}$, the integration measure is $\sqrt G\,\dd X\,\dd^3y$. The Yang--Mills and Chern--Simons terms are
\begin{equation}
 \mathcal L=\frac14\Tr(F_{\mathcal M\mathcal N}F^{\mathcal M\mathcal N})
 +\underbrace{\zeta\Omega^{\alpha\beta\gamma}\Tr\!\left(A_\alpha\nabla_\beta A_\gamma
 +\frac e3 A_\alpha[A_\beta,A_\gamma]\right)}_{\mathcal L_c}.
 \label{eq:flux-action}
\end{equation}
The same flux coefficient $\zeta$, with dimensions of inverse length, fixes the quadratic and cubic Chern--Simons terms~\cite{Kruczenski2003,Douglas1995,GreenHarveyMoore1997}. The contraction with $\Omega^{\alpha\beta\gamma}$ preserves the connected sphere isometries and changes sign under reversal of the sphere orientation. An infinitesimal gauge transformation changes the action only by a boundary term.

For the family considered here the radius and flux parameters obey
\begin{equation}
\frac Rr=\frac{d-2}{2}.
\label{eq:background-parameters}
\end{equation}
The flux coefficient in the same normalization is
\begin{equation}
\zeta R=\frac d2.
\label{eq:background-flux}
\end{equation}
For the string theory and M-theory backgrounds in table~\ref{tab:theory-summary}, the induced geometry fixes $R/r$, and the flux coupling relative to the Yang--Mills kinetic term fixes $\zeta R$~\cite{ChesterM2026,
KarchKatz2002,Kruczenski2003,
AharonyF1998,AharonyTachikawa2008,ChesterF2025,
Seiberg1996,BrandhuberOz1999,Chang2018,
HoravaWitten1996,HoravaWittenBoundary1996,
GanorHanany1996,Berkooz1998,Alday2021}. The field-theory discussion itself only uses \eqref{eq:flux-action}--\eqref{eq:background-flux}.

\begin{table}[H]
\centering
\small
\setlength{\tabcolsep}{4pt}
\renewcommand{\arraystretch}{1.18}
\begin{tabularx}{\textwidth}{
  @{}c
  >{\raggedright\arraybackslash}X
  >{\raggedright\arraybackslash}X
  >{\raggedright\arraybackslash}X
  cc@{}
}
\toprule
$d$ & Boundary CFT & Bulk origin & Gauge group
    & $r/R$ & $\zeta R$ \\
\midrule
\multirow[t]{2}{*}{4}
& $\mathcal N=2$ flavored SYM 
& D3/D7 (probe)
& $U(N_f)$
& \multirow[t]{2}{*}{$1$}
& \multirow[t]{2}{*}{$2$} \\[3pt]
& $\mathcal N=2$ SCFT
& D3 near F-theory 7-brane singularities
& $SO(8)$, $SU(2)$, $SU(3)$, $E_6$, $E_7$, $E_8$
& & \\[4pt]

5
& $\mathcal N=1$ Seiberg theories
& D4--D8/O8
& $E_{N_f+1}$
& $2/3$ & $5/2$ \\[4pt]

6
& $\mathcal N=(1,0)$ E-string theory
& M5/M9
& $E_8$
& $1/2$ & $3$ \\
\bottomrule
\end{tabularx}
\caption{String- and M-theory realizations of the leading-order gluon sector. The gauge group is the bulk gauge group, equivalently the indicated boundary flavor factor. Details are given in appendix~\ref{app:origins}.}
\label{tab:theory-summary}
\end{table}

With $D_{\mathcal M}U=\nabla_{\mathcal M}U+e[A_{\mathcal M},U]$, varying \eqref{eq:flux-action} with respect to $A_{\mathcal N}$ gives
\begin{equation}
\cE_{\mathcal N}=D^{\mathcal M}F_{\mathcal M\mathcal N}-\zeta\Omega_{\mathcal N}{}^{\mathcal P\mathcal Q}F_{\mathcal P\mathcal Q}=0.
\label{eq:flux-eom}
\end{equation}
We impose Lorenz gauge on the full connection,
\begin{subequations}
\begin{equation}
\nabla^{\mathcal M}A^a_{\mathcal M}
=\nabla^M A^a_M+\nabla^\alpha A^a_\alpha=0.
\label{eq:kk-lorenz-gauge}
\end{equation}
In this gauge the linear part of \eqref{eq:flux-eom} is
\begin{equation}
(\cK_1A)_{\mathcal N}=\nabla^2A_{\mathcal N}-R_{\mathcal N}{}^{\mathcal P}A_{\mathcal P}
-2\zeta\Omega_{\mathcal N}{}^{\alpha\mathcal P}\nabla_\alpha A_{\mathcal P}.
\label{eq:flux-k1}
\end{equation}
\end{subequations}
Here $R_{\mathcal N}{}^{\mathcal P}$ denotes the Ricci tensor; the unindexed $R$ remains the AdS radius. We will usually use its explicit constant-curvature value. The nonlinear equation takes the form $(\cK_1 A)_{\mathcal N}+e[A^{\mathcal M},H_{\mathcal M\mathcal N}]=0$, with
\begin{equation}
H_{\mathcal M\mathcal N}=\nabla_{\mathcal M}A_{\mathcal N}+F_{\mathcal M\mathcal N}+\zeta\Omega_{\mathcal M\mathcal N\mathcal P}A^{\mathcal P}.
\label{eq:flux-h}
\end{equation}
Thus the new background enters the recursion through the linear operator and through one extra term in $H$. The color structure is unchanged.

\subsection{Supergluon multiplet components and their external waves}
\label{subsec:kk-spectrum}

The bulk symmetries have a direct boundary interpretation. The AdS isometry group $SO(d+1,1)$ acts as the Euclidean conformal group, while the sphere rotations $SU(2)_R\times SU(2)_L$ become internal symmetries. In the supersymmetric realizations, $SU(2)_R$ is an R-symmetry factor and $SU(2)_L$ is a flavor symmetry. The localized bulk gauge group gives a further boundary flavor group, whose adjoint index is our color index $a$~\cite{Alday2021}.

Expanding $A_M$ in scalar harmonics of degree $\ell=p-2$ gives the AdS vectors dual to $\mathcal J_p$. Only the constant harmonic gives a conserved current, $\mathcal J_2$. The exact one-forms in $A_\alpha$ supply the longitudinal partners of the massive vectors. Its two transverse families give the AdS scalars $s_p$ and $r_p$ dual to $\cO_p$ and $\mathcal F_p$, respectively~\cite{Kruczenski2003}. Appendix~\ref{app:harmonics} derives the vector masses in \eqref{eq:j-mass} and the scalar masses from the curl eigenvalues in \eqref{eq:omega-mass}.

In the supersymmetric realizations, $p$ labels the multiplet of the half-BPS scalar superprimary $\cO_p$, often called a supergluon~\cite{Alday2021}. Its superdescendants $\mathcal J_p$ and, for $p\geq4$, $\mathcal F_p$ are themselves conformal primaries~\cite{Alday2021,Huang2025}. Table~\ref{tab:spectrum} gives their dimensions and spins, with $\epsilon=(d-2)/2$.

\begin{table}[H]
\centering
\renewcommand{\arraystretch}{1.25}
\begin{tabular}{cccccc}
\toprule
Operator & Range & $\Delta$ & AdS spin & $j_R$ & $j_L$\\
\midrule
$\cO_p$ & $p\ge2$ & $\epsilon p$ & $0$ & $p/2$ & $(p-2)/2$\\
$\mathcal{J}_p$ & $p\ge2$ & $\epsilon p+1$ & $1$ & $(p-2)/2$ & $(p-2)/2$\\
$\mathcal{F}_p$ & $p\ge4$ & $\epsilon p+2$ & $0$ & $(p-4)/2$ & $(p-2)/2$\\
\bottomrule
\end{tabular}
\caption{KK modes of the gauge connection and the dual supergluon multiplet components. Every operator carries an adjoint color index of the localized gauge group. Only $\mathcal{J}_2$ is a conserved vector current. The scalar boundary branches are chosen to have the displayed dimensions.}
\label{tab:spectrum}
\end{table}

We encode each internal representation by two independent commuting spinors $v$ and $\bar v$. The bar is a label, not complex conjugation. A spin-$j_R$ index is contracted with $2j_R$ copies of $v$, and similarly for $j_L$ and $\bar v$. Thus $\cO_p$, $\mathcal{J}_p$, and $\mathcal{F}_p$ are homogeneous of degrees $(p,p-2)$, $(p-2,p-2)$, and $(p-4,p-2)$, respectively. An insertion is specified by its species, its integer $p$, its boundary point, and these polarizations. A vector insertion also carries the spacetime polarization $Z$ introduced in section~\ref{subsec:casimirs}.

Let $Y_p^{\mathcal{J}}(y;v,\bar v)$ be the relevant scalar harmonic and let $Y^{\cO}_{p,\alpha}$ and $Y^{\mathcal{F}}_{p,\alpha}$ be the two transverse one-form harmonics, with their degeneracy indices already contracted into the polarizations. We choose the orientation in which
\begin{equation}
\Omega_\alpha{}^{\beta\gamma}\nabla_\beta Y^{\cO}_{p,\gamma}
=-\frac p rY^{\cO}_{p,\alpha}.
\label{eq:o-harmonic}
\end{equation}
The second family satisfies
\begin{equation}
\Omega_\alpha{}^{\beta\gamma}\nabla_\beta Y^{\mathcal{F}}_{p,\gamma}
=\frac{p-2}{r}Y^{\mathcal{F}}_{p,\alpha}.
\label{eq:f-harmonic}
\end{equation}
Both have zero sphere divergence. Their construction and normalization are given in appendix~\ref{app:model}.

Each boundary insertion sources a bulk one-form in $\AdS_{d+1}\times S^3$. With $\mathcal M=(M,\alpha)$, its two entries
are the AdS and sphere components, respectively. The three free waves are
\begin{align}
 E^{\cO_p}_{\mathcal M}(X,y;P,v,\bar v)
 &=\bigl(0,\;E_{\epsilon p}(X;P)\,Y^{\cO}_{p,\alpha}(y;v,\bar v)\bigr),
 \label{eq:o-wave}\\
 E^{\mathcal{J}_p}_{\mathcal M}(X,y;P,Z,v,\bar v)
 &=\bigl(E^{(1)}_{\epsilon p+1,MN}(X;P)Z^N\,Y^{\mathcal{J}}_p(y;v,\bar v),\;0\bigr),
 \label{eq:j-wave}\\
 E^{\mathcal{F}_p}_{\mathcal M}(X,y;P,v,\bar v)
 &=\bigl(0,\;E_{\epsilon p+2}(X;P)\,Y^{\mathcal{F}}_{p,\alpha}(y;v,\bar v)\bigr).
 \label{eq:f-wave}
\end{align}
For $\Delta>d/2$ the scalar propagator with a unit boundary source is~\cite{Freedman1999}
\begin{equation}
 E_\Delta(X;P)=\frac{\Gamma(\Delta)}{\pi^{d/2}\Gamma(\Delta-d/2)}\,
 \frac{1}{(-2P\cdot X)^\Delta}.
 \label{eq:kk-normalized-scalar}
\end{equation}
The $d=4$ mode $\cO_2$ saturates the Breitenlohner--Freedman (BF) bound~\cite{BreitenlohnerFreedman1982,KlebanovWitten1999}. With the source defined as the coefficient of $z^{d/2}\log(z/R)$, the normalized kernel at the double root is~\cite{Freedman1999,BianchiFreedmanSkenderis2002}
\begin{equation}
 E_{d/2}(X;P)=-\lim_{\nu\to0^+}\frac{E_{d/2+\nu}(X;P)}{2\nu}
 =-\frac{\Gamma(d/2)}{2\pi^{d/2}}\,\frac{1}{(-2P\cdot X)^{d/2}}.
 \label{eq:kk-normalized-bf}
\end{equation}
The embedding-space tensor structure of the spin-one propagator is fixed by covariance~\cite[sec.~3.2]{CostaGoncalvesPenedones2014}. Normalizing it to a unit boundary one-form source gives~\cite{MuckViswanathan1998}
\begin{equation}
 E^{(1)}_{\Delta,MN}(X;P)=
 \frac{\Gamma(\Delta+1)}{(\Delta-1)\pi^{d/2}\Gamma(\Delta-d/2)}\,
 \frac{1}{R(-2P\cdot X)^\Delta}
 \left(\eta_{MN}-\frac{P_M X_N}{P\cdot X}\right).
 \label{eq:kk-normalized-vector}
\end{equation}
The tensor in parentheses contributes a factor $(\Delta-1)/\Delta$ to the boundary delta function, which accounts for the extra $\Delta/(\Delta-1)$ relative to the scalar coefficient. At $\Delta=d-1$ this reproduces \eqref{eq:vector-kernel}. The kernel is tangent at both endpoints, $X^M E^{(1)}_{\Delta,MN}=0$ and $E^{(1)}_{\Delta,MN}P^N=0$. It obeys the transverse Proca equation with $m^2R^2=(\Delta-1)(\Delta-d+1)$. For $\mathcal{J}_p$ the boundary point source carries an index $N$ through its polarization $Z_i^N$, as in \eqref{eq:vector-point-source}. The sources for $\cO_p$ and $\mathcal{F}_p$ are spacetime scalars. In all three cases $j_i$ is the strength of the point source with the indicated sphere polarizations, and its linear bulk field is $j_i\psi_{i,\mathcal M}^a$ with $\psi_{i,\mathcal M}^a=\delta^{aa_i}E_{i,\mathcal M}$.

\subsection{The combined Casimir from the field equation}
\label{subsec:combined}

The special combination in \eqref{eq:intro-casimir} can now be derived without assuming a BCJ relation. Consider first the sphere component of \eqref{eq:flux-k1}. Its internal part is
\begin{equation}
(\cK_{S^3}A)_\alpha=\nabla_{S^3}^2A_\alpha-\frac2{r^2}A_\alpha
-2\zeta\Omega_\alpha{}^{\beta\gamma}\nabla_\beta A_\gamma.
\label{eq:sphere-operator}
\end{equation}
The second term is the curvature contribution of the one-form index. The last term is first order and is fixed by the flux. Neither can be omitted by treating the components of $A_\alpha$ as independent scalars.

Normalize $\cC_R$ and $\cC_L$ so that their eigenvalues on spin $j_R,j_L$ are $j_R(j_R+1)$ and $j_L(j_L+1)$. On sphere one-forms the second-order identity is
\begin{equation}
-\nabla_{S^3}^2+\frac2{r^2}=\frac2{r^2}(\cC_R+\cC_L).
\label{eq:sphere-quadratic}
\end{equation}
The first-order identity, with the orientation of \eqref{eq:o-harmonic}, is
\begin{equation}
\Omega_\alpha{}^{\beta\gamma}\nabla_\beta A_\gamma
=-\frac1r\bigl((\cC_R-\cC_L)A\bigr)_\alpha.
\label{eq:sphere-first-order}
\end{equation}
These formulas include the action on the sphere index, not just the orbital action on the harmonic profile. In particular the first-order expression vanishes on exact one-forms. Appendix~\ref{app:model} derives the identities on the complete one-form space.

Substitution into \eqref{eq:sphere-operator} gives
\begin{equation}
R^2\cK_{S^3}=-\frac{2R^2}{r^2}(\cC_R+\cC_L)
+\frac{2\zeta R^2}{r}(\cC_R-\cC_L).
\label{eq:internal-casimir}
\end{equation}
The kinetic term contributes the sum of the two Casimirs, while the flux contributes their difference. Reversing the flux at fixed sphere orientation interchanges the two coefficients and hence the roles of the two chiralities. With \eqref{eq:background-parameters} and \eqref{eq:background-flux}, the coefficients become $d-2$ and $-(d-2)(d-1)$. The AdS tensor action supplies the remaining term, giving the operator identity
\begin{equation}
R^2\cK_1=\cC_X+(d-2)\cC_R-(d-2)(d-1)\cC_L.
\label{eq:kinetic-combined}
\end{equation}
The Casimirs on the right act on the full bulk tensor, including its indices, and realize \eqref{eq:intro-casimir} on the connection. On $A_M$ the sphere dependence is scalar, $\cC_R=\cC_L$, and the flux term vanishes; the same formula therefore covers both types of component. Its rank-two realization applies to $H_{\mathcal M\mathcal N}$ as well.

The boundary Casimirs $\cC_{R,I}$ and $\cC_{L,I}$ act on $v_i$ and $\bar v_i$ for $i\in I$. For example, a single $SU(2)_R$ generator may be represented by $R^+=v^1\partial_{v^2}$, $R^-=v^2\partial_{v^1}$, and $R^3=(v^1\partial_{v^1}-v^2\partial_{v^2})/2$. The channel Casimir is formed from the sum of these generators, just as in \eqref{eq:ads-channel}. The combined boundary-channel operator is therefore
\begin{equation}
\cC_I^{(d)}=\cC_{X,I}+(d-2)\cC_{R,I}-(d-2)(d-1)\cC_{L,I}.
\label{eq:kk-channel-casimir}
\end{equation}
The three factors act independently on the boundary data: $\mathbb D_i^{MN}$ acts on $(P_i,Z_i)$, while $\mathbf R_i$ and $\mathbf L_i$ act on $v_i$ and $\bar v_i$. Invariance under the conformal group and the two sphere rotation factors~\cite{DiwakarEtAl2021,Alday2021} gives the Ward identities
\begin{subequations}\label{eq:kk-total-wards}
\begin{align}
\left(\sum_{i=1}^n\mathbb D_i^{MN}\right)\cG_n&=0,\label{eq:kk-ward-conformal}\\
\left(\sum_{i=1}^n\mathbf R_i\right)\cG_n&=0,\label{eq:kk-ward-r}\\
\left(\sum_{i=1}^n\mathbf L_i\right)\cG_n&=0.\label{eq:kk-ward-l}
\end{align}
\end{subequations}
Applying \eqref{eq:complement} to each of the three Ward identities gives
\begin{equation}
\cC_{r,I}\cG_n=\cC_{r,\bar I}\cG_n,\qquad r=X,R,L.
\label{eq:kk-factor-complements}
\end{equation}
Consequently the full mixed Casimir obeys
\begin{equation}
\cC_I^{(d)}\cG_n=\cC_{\bar I}^{(d)}\cG_n.
\label{eq:kk-complement}
\end{equation}
Both relations hold for each color ordering.

All three physical external families obey $\cC_i^{(d)}E_i=0$. This follows either from \eqref{eq:kinetic-combined} or by substituting table~\ref{tab:spectrum}. For example, $\cO_2$ has AdS Casimir $-2(d-2)$ and internal spins $(1,0)$, which cancel in \eqref{eq:intro-casimir}. The vector $\mathcal{J}_2$ has no internal spin and has the zero AdS Casimir of a conserved current. The proof below uses \eqref{eq:kinetic-combined} also on interacting currents, for which the Casimir need not vanish.

\subsection{Supergluon multiplet correlators from the higher-dimensional connection}
\label{subsec:kk-pairing}

We apply the Berends--Giele recursion~\cite{HRT2022} to the full higher-dimensional connection. The boundary sources select the external KK modes~\cite{SkenderisTaylor2006,HernandezCuencaHorowitz2020}. The nonlinear equation then determines which modes propagate on the internal lines.

For an $n$-point correlator we select polarized point sources of strengths $j_i$, colors $a_i$, and labels $e_i=(\tau_i,p_i;P_i,Z_i,v_i,\bar v_i)$, with $Z_i$ present only for $\tau_i=\mathcal{J}$. Their linear waves \eqref{eq:o-wave}--\eqref{eq:f-wave} obey the free field equation and the gauge condition on the full product,
\begin{equation}
\psi^a_{i,\mathcal M}(X,y)=\delta^{aa_i} E_{i,\mathcal M}(X,y;e_i),
\qquad
(\cK_1\psi_i^a)_{\mathcal M}=0,
\qquad
\nabla^{\mathcal M}\psi^a_{i,\mathcal M}=0.
\label{eq:kk-free-input}
\end{equation}

Solving the nonlinear field equation order by order in these sources gives the following multilinear terms in the classical connection,
\begin{equation}
A^{a}_{\mathcal M}(X,y)
=\sum_{\varnothing\ne I\subseteq\{1,\ldots,n\}}
 A^a_{I,\mathcal M}(X,y;e_I)\prod_{i\in I} j_i,
\qquad
 A^a_{\{i\},\mathcal M}=\psi^a_{i,\mathcal M}.
\label{eq:kk-field-expansion}
\end{equation}
Here $e_I$ collects the external data in $I$. The coefficient $A^a_{I,\mathcal M}$ is a bulk one-form with an open gauge index. Expanding \eqref{eq:flux-h} and the field equation in the same monomials gives
\begin{subequations}\label{eq:kk-perturbiner-recursion}
\begin{align}
H^a_{I,\mathcal M\mathcal N}
&=2\nabla_{\mathcal M}A^a_{I,\mathcal N}
 -\nabla_{\mathcal N}A^a_{I,\mathcal M}
 +\zeta\Omega_{\mathcal M\mathcal N\mathcal P} A_I^{a,\mathcal P}
 +e f^{abc}\sum_{J\sqcup K=I}^{\rm ord} A^b_{J,\mathcal M}A^c_{K,\mathcal N},
\label{eq:kk-H-recursion}\\
(\cK_1 A_I^a)_{\mathcal N}
&=S^a_{I,\mathcal N}
 =-e f^{abc}\sum_{J\sqcup K=I}^{\rm ord} A_J^{b,\mathcal M}H^c_{K,\mathcal M\mathcal N}.
\label{eq:kk-source-recursion}
\end{align}
\end{subequations}
Both sums run over ordered partitions into two nonempty sets. For $|I|\ge2$, the source on the right depends only on lower-order currents. The inverse of \eqref{eq:flux-k1}, regular in the interior and with zero independent KK sources at this order, gives
\begin{equation}
A^a_{I,\mathcal M}(X,y)
=\int_{\mathcal M_{d+4}}\!\sqrt{G(Y,y')}\,\dd Y\,\dd^3 y'\,
 B_{1,\mathcal M\mathcal N'}(X,y;Y,y')\,S_I^{a,\mathcal N'}(Y,y').
\label{eq:kk-bulk-inversion}
\end{equation}
The Green function is projected in each slot at its own endpoint, so $X^M B_{1,M\mathcal N'}=0$ and $B_{1,\mathcal M N'} Y^{N'}=0$. It uses the KK boundary conditions of appendix~\ref{app:boundary}. Harmonic products in \eqref{eq:kk-source-recursion} generate the allowed intermediate levels and field components. For example, two $\cO_2$ legs have only sphere components, yet they produce the AdS vector source
\begin{equation}
S^a_{12,M}=e f^{a a_1 a_2}
\big(E_1^\alpha\nabla_M E_{2,\alpha}-E_2^\alpha\nabla_M E_{1,\alpha}\big).
\label{eq:kk-two-scalar-vector}
\end{equation}
For a nonzero singlet overlap of the two polarizations, its constant-harmonic projection couples to $\mathcal{J}_2$. This contribution follows from $H_{i,\alpha M}=-\nabla_M A_{i,\alpha}$ for these inputs.

Fix leg $n$ as the root and let $I=\{1,\ldots,n-1\}$. Joining its wave $E_n^{\mathcal M}$ to the interaction source $S_{I,\mathcal M}^{a_n}$ in \eqref{eq:kk-source-recursion} counts each connected tree once, since removing the vertex adjacent to leg $n$ recovers its constituent branches. Integrating that vertex over the product space gives the tree-level correlator of the specified boundary operators for $n\ge3$,
\begin{equation}
\cG_n^{a_1\cdots a_n}(e_1,\ldots,e_n)
=-\int_{\mathcal M_{d+4}}\sqrt G\,\dd X\,\dd^3y\,
 E_n^{\mathcal M}(X,y;e_n)\,S_{I,\mathcal M}^{a_n}(X,y).
\label{eq:kk-pairing}
\end{equation}
The integral uses the renormalized pairing of appendix~\ref{app:boundary}.\footnote{In the extremal $d=4$ channel $\mathcal{F}_{m+n-2}\cO_m\cO_n$, we define the product of the vanishing cubic coupling and the Witten integral by analytic continuation~\cite{DHokerExtremal1999,DHokerNearExtremal2000}. Taking the same finite limit in every color ordering preserves the BCJ relation.}
Inserting the root wave for $\cO_{p_n}$, $\mathcal{J}_{p_n}$, or $\mathcal{F}_{p_n}$ into \eqref{eq:kk-pairing} and performing the sphere integral selects the corresponding harmonic projection,
\begin{subequations}\label{eq:o-projection}
\begin{align}
S_I^{\cO_p,a}(X;v_n,\bar v_n)
&=\int_{S^3}\sqrt{g_{S^3}}\,\dd^3y\,
Y_p^{\cO,\alpha}(y;v_n,\bar v_n)S_{I,\alpha}^a(X,y),\label{eq:kk-project-o}\\
S_{I,M}^{\mathcal{J}_p,a}(X;v_n,\bar v_n)
&=\int_{S^3}\sqrt{g_{S^3}}\,\dd^3y\,
Y_p^{\mathcal{J}}(y;v_n,\bar v_n)S_{I,M}^a(X,y),\label{eq:kk-project-j}\\
S_I^{\mathcal{F}_p,a}(X;v_n,\bar v_n)
&=\int_{S^3}\sqrt{g_{S^3}}\,\dd^3y\,
Y_p^{\mathcal{F},\alpha}(y;v_n,\bar v_n)S_{I,\alpha}^a(X,y).\label{eq:kk-project-f}
\end{align}
\end{subequations}
The remaining AdS integrals give the three correlators
\begin{subequations}\label{eq:kk-root-correlators}
\begin{align}
\cG_n^{a_1\cdots a_n}(e_I,\cO_{p_n})
&=-\int_{\AdS}\sqrt g\,\dd X\,
E_{\epsilon p_n}(X;P_n)
S_I^{\cO_{p_n},a_n}(X;v_n,\bar v_n),\label{eq:kk-root-o}\\
\cG_n^{a_1\cdots a_n}(e_I,\mathcal{J}_{p_n})
&=-\int_{\AdS}\sqrt g\,\dd X\,
Z_n^N {E^{(1)}_{\epsilon p_n+1}}^M{}_{N}(X;P_n)
S_{I,M}^{\mathcal{J}_{p_n},a_n}(X;v_n,\bar v_n),\label{eq:kk-root-j}\\
\cG_n^{a_1\cdots a_n}(e_I,\mathcal{F}_{p_n})
&=-\int_{\AdS}\sqrt g\,\dd X\,
E_{\epsilon p_n+2}(X;P_n)
S_I^{\mathcal{F}_{p_n},a_n}(X;v_n,\bar v_n).\label{eq:kk-root-f}
\end{align}
\end{subequations}
The two-point function follows from the quadratic renormalized action.

\subsubsection{Examples of supergluon multiplet correlators}
\label{subsubsec:kk-correlator-examples}
An exchanged particle must couple to both pairs of external legs. On $S^3$ this means that its $(j_R,j_L)$ representation must occur in both tensor products. We illustrate this rule in $\AdS_5\times S^3$, where $r=R$ and $\zeta=2/R$. We write $\mathcal W^T_{ij|kl}$ for the exchange of the full KK mode $T$ in channel $ij|kl$, summed over magnetic indices.

\begin{figure}[H]
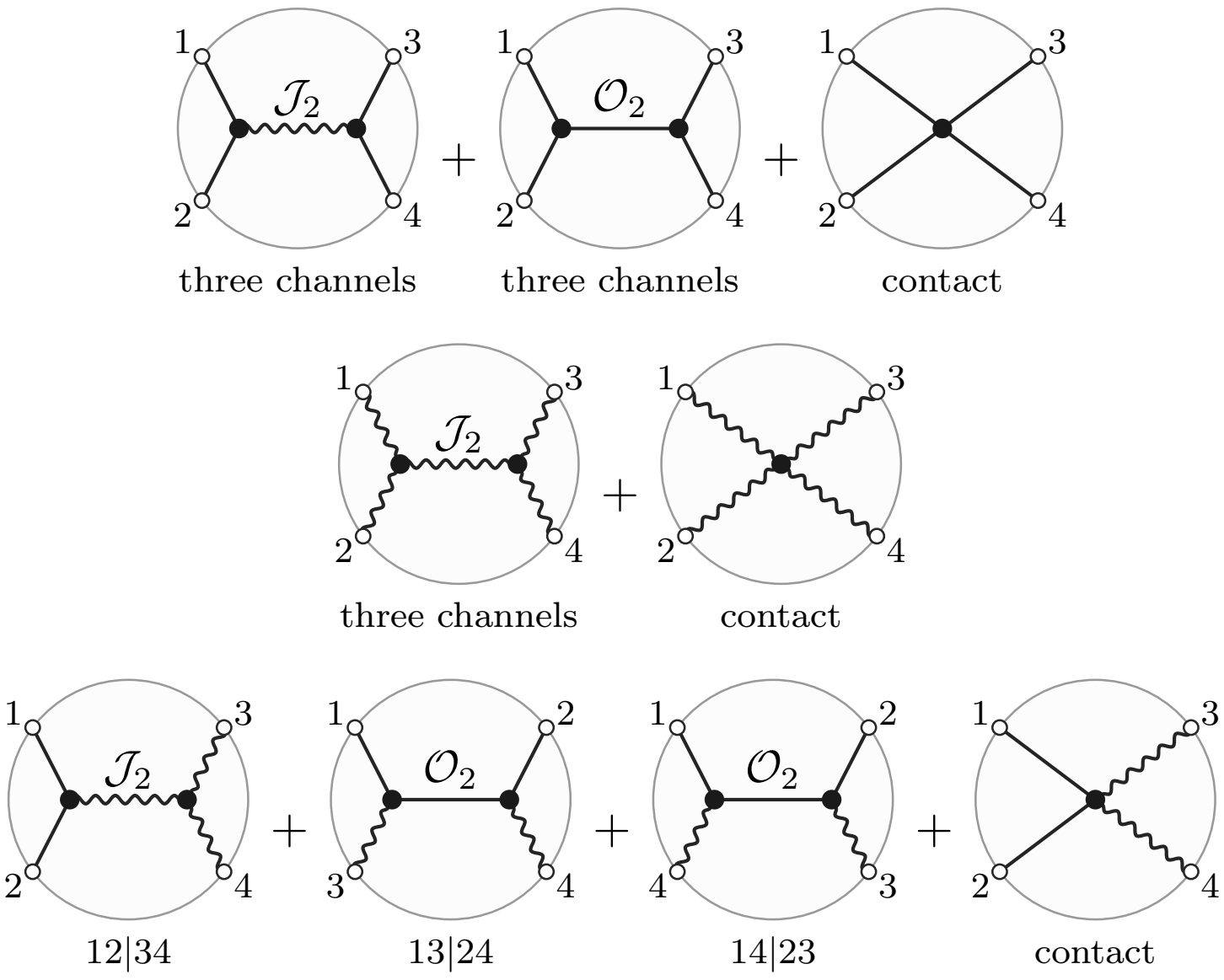

 \centering
 \WDpanel{4}{855531A772AA22163B3C20C17693A9BB}{%
\WDlegs{scalar}{scalar}{scalar}{scalar}
 \WDcell{\WDexchange{1}{2}{3}{4}{vector}{\mathcal{J}_2}}{three channels}\WDplus
 \WDcell{\WDexchange{1}{2}{3}{4}{scalar}{\cO_2}}{three channels}\WDplus
 \WDcell{\WDcontact}{contact}\par\medskip
 \WDlegs{vector}{vector}{vector}{vector}
 \WDcell{\WDexchange{1}{2}{3}{4}{vector}{\mathcal{J}_2}}{three channels}\WDplus
 \WDcell{\WDcontact}{contact}\par\medskip
 \WDlegs{scalar}{scalar}{vector}{vector}
 \WDcell{\WDexchange{1}{2}{3}{4}{vector}{\mathcal{J}_2}}{$12|34$}\WDplus
 \WDcell{\WDexchange{1}{3}{2}{4}{scalar}{\cO_2}}{$13|24$}\WDplus
 \WDcell{\WDexchange{1}{4}{2}{3}{scalar}{\cO_2}}{$14|23$}\WDplus
 \WDcell{\WDcontact}{contact}%
 }
 \caption{Lowest KK modes in $\AdS_5\times S^3$. From top to bottom the external
 operators are $\cO_2^4$, $\mathcal{J}_2^4$, and $\cO_2\cO_2\mathcal{J}_2\mathcal{J}_2$, as ordered in
 \eqref{eq:wd-kk-oooo}--\eqref{eq:wd-kk-oojj}. The three pairings are summed wherever indicated.
 The three rows contain seven, four and four labeled tree diagrams, respectively.}
 \label{fig:wd-kk-low}
\end{figure}

\paragraph{\texorpdfstring{{\boldmath$\langle \cO_2\,\cO_2\,\cO_2\,\cO_2\rangle$}}{<O2 O2 O2 O2>}.}
The two $\cO_2$ legs at either vertex transform in the product
\[
 (1,0)\otimes(1,0)=\underbrace{(0,0)}_{\mathcal J_2}\oplus\underbrace{(1,0)}_{\cO_2}\oplus(2,0).
\]
There is no $(2,0)$ mode in table~\ref{tab:spectrum}. Both remaining modes can propagate in each of the three channels in figure~\ref{fig:wd-kk-low}, giving
\begin{equation}
 \cG_4(\cO_2,\cO_2,\cO_2,\cO_2)
 =\sum_{c\in\mathcal P_4}\big(\mathcal W^{\mathcal{J}_2}_c+\mathcal W^{\cO_2}_c\big)
   +\mathcal W_{\rm ct}^{\cO_2^4}.
 \label{eq:wd-kk-oooo}
\end{equation}

\paragraph{\texorpdfstring{{\boldmath$\langle \mathcal{J}_2\,\mathcal{J}_2\,\mathcal{J}_2\,\mathcal{J}_2\rangle$}}{<J2 J2 J2 J2>}.}
Each external harmonic is constant. The product $(0,0)\otimes(0,0)=(0,0)$ selects $\mathcal J_2$ alone, so
\begin{equation}
 \cG_4(\mathcal{J}_2,\mathcal{J}_2,\mathcal{J}_2,\mathcal{J}_2)
 =\sum_{c\in\mathcal P_4}\mathcal W^{\mathcal{J}_2}_c+\mathcal W_{\rm ct}^{\mathcal{J}_2^4}.
 \label{eq:wd-kk-jjjj}
\end{equation}

\paragraph{\texorpdfstring{{\boldmath$\langle \cO_2\,\cO_2\,\mathcal{J}_2\,\mathcal{J}_2\rangle$}}{<O2 O2 J2 J2>}.}
In $12|34$ the two products above share only the singlet. In both crossed channels each pair transforms as $(1,0)\otimes(0,0)=(1,0)$ and exchanges $\cO_2$. Including the quartic vertex gives
\begin{equation}
 \cG_4(\cO_2,\cO_2,\mathcal{J}_2,\mathcal{J}_2)
 =\mathcal W^{\mathcal{J}_2}_{12|34}+\mathcal W^{\cO_2}_{13|24}
   +\mathcal W^{\cO_2}_{14|23}+\mathcal W_{\rm ct}^{\cO_2^2 \mathcal{J}_2^2}.
 \label{eq:wd-kk-oojj}
\end{equation}

\begin{figure}[H]
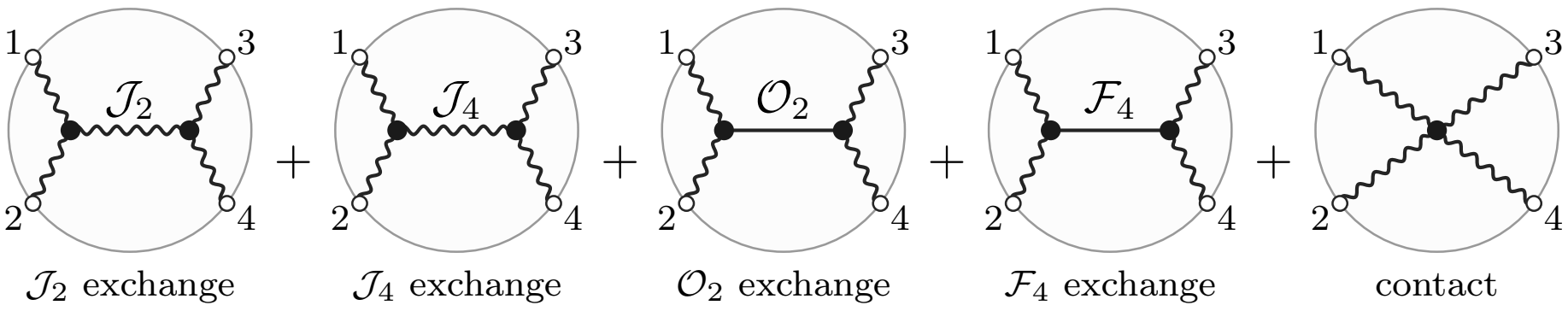

 \centering
 \WDpanel{6}{46D2099AC31B3020C73DA8B5A5DD9C9A}{%
\WDlegs{vector}{vector}{vector}{vector}
 \WDcell{\WDexchange{1}{2}{3}{4}{vector}{\mathcal{J}_2}}{$\mathcal{J}_2$ exchange}\WDplus
 \WDcell{\WDexchange{1}{2}{3}{4}{vector}{\mathcal{J}_4}}{$\mathcal{J}_4$ exchange}\WDplus
 \WDcell{\WDexchange{1}{2}{3}{4}{scalar}{\cO_2}}{$\cO_2$ exchange}\WDplus
 \WDcell{\WDexchange{1}{2}{3}{4}{scalar}{\mathcal{F}_4}}{$\mathcal{F}_4$ exchange}\WDplus
 \WDcell{\WDcontact}{contact}%
 }
 \caption{Witten diagrams for $\langle \mathcal{J}_3 \mathcal{J}_3 \mathcal{J}_3 \mathcal{J}_3\rangle$ in
 $\AdS_5\times S^3$. The four exchanges shown for $12|34$ also occur in
 $13|24$ and $14|23$. Equation~\eqref{eq:wd-kk-j3-four} sums the twelve
 labeled exchanges and the single contact diagram.}
 \label{fig:wd-kk-j3}
\end{figure}

\paragraph{\texorpdfstring{{\boldmath$\langle \mathcal{J}_3\,\mathcal{J}_3\,\mathcal{J}_3\,\mathcal{J}_3\rangle$}}{<J3 J3 J3 J3>}.}
Raising the weight from $2$ to $3$ replaces the constant harmonic by $Y_i=t_i\cdot n$, with $n$ the unit normal to $S^3$ and $t_i$ a null polarization satisfying $t_i\cdot t_j=(v_i\cdot v_j)(\bar v_i\cdot\bar v_j)$~\cite{Alday2021}. The two components of the source in \eqref{eq:kk-source-recursion} pick out the two parts of $(\tfrac12,\tfrac12)\otimes(\tfrac12,\tfrac12)$,
\begin{align}
 S_{ij,M}:\quad Y_iY_j &\quad\longleftrightarrow\quad
 \big[\underbrace{(0,0)}_{\mathcal J_2}\oplus\underbrace{(1,1)}_{\mathcal J_4}\big]_{\rm sym},
 \label{eq:wd-j3-ads-source}\\
 S_{ij,\alpha}:\quad Y_i\nabla_\alpha Y_j-Y_j\nabla_\alpha Y_i &\quad\longleftrightarrow\quad
 \big[\underbrace{(1,0)}_{\cO_2}\oplus\underbrace{(0,1)}_{\mathcal F_4}\big]_{\rm antisym} .
 \label{eq:wd-j3-sphere-source}
\end{align}
The first line gives the trace and traceless parts of the quadratic product. The sphere factor in the second line is a Killing one-form. Its two chiralities allow the four AdS vectors to exchange both families of scalars. Each channel in figure~\ref{fig:wd-kk-j3} thus contains four exchanges,
\begin{equation}
 \cG_4(\mathcal{J}_3,\mathcal{J}_3,\mathcal{J}_3,\mathcal{J}_3)
 =\sum_{c\in\mathcal P_4}\!
 \left(\mathcal W^{\mathcal{J}_2}_{c}+\mathcal W^{\mathcal{J}_4}_{c}
       +\mathcal W^{\cO_2}_{c}+\mathcal W^{\mathcal{F}_4}_{c}\right)
       +\mathcal W_{\rm ct}^{\mathcal{J}_3^4}.
 \label{eq:wd-kk-j3-four}
\end{equation}
The sphere factor of the contact vertex follows from the fourth moment of the
unit normal,
\begin{equation}
 \int_{S^3}\sqrt{g_{S^3}}\,\dd^3y\,Y_1Y_2Y_3Y_4
 =\frac{\operatorname{Vol}(S^3_r)}{24}
   \sum_{ij|kl\,\in\,\mathcal P_4}(t_i\cdot t_j)(t_k\cdot t_l).
 \label{eq:wd-kk-j3-contact}
\end{equation}

\paragraph{\texorpdfstring{{\boldmath$\langle \cO_3\,\cO_3\,\mathcal{F}_4\rangle$}}{<O3 O3 F4>}.}
A common representation does not guarantee a nonzero cubic coupling. For instance,
\[
 (\tfrac32,\tfrac12)\otimes(\tfrac32,\tfrac12)
 =\bigoplus_{j=0}^3\big[(j,0)\oplus(j,1)\big]
 \quad\supset\quad\underbrace{(0,1)}_{\mathcal F_4} .
\]
The dimensions obey $\delta\equiv 2\Delta_{\cO_3}-\Delta_{\mathcal F_4}=d-4$. The sum of the three curl eigenvalues and the flux term gives $(-3-3+2)/r+2\zeta=-\delta/R$. Thus the cubic coupling vanishes precisely when the three dimensions become extremal.

At three points the Mellin constraints $\sum_{j\ne i}\gamma_{ij}=\Delta_i$ fix all three variables. In the notation of section~\ref{sec:examples-minimal}, the color-ordered correlator is
\begin{equation}
 G_{123}=\mathcal M_{123}\prod_{i<j}\frac{\Gamma(\gamma_{ij})}{P_{ij}^{\gamma_{ij}}},\qquad
 \gamma_{12}=\frac{\delta}{2},\qquad
 \gamma_{13}=\gamma_{23}=\frac{\Delta_{\mathcal F_4}}{2} .
 \label{eq:kk-extremal-pair}
\end{equation}
The contact Mellin amplitude $\mathcal M_{123}$ is proportional to the cubic coupling, with a prefactor regular and generically nonzero at $d=4$~\cite{Penedones}. Since $\gamma_{12}=\delta/2$, the zero of the coupling cancels a pole of the measure,
\begin{equation}
 -\frac{\delta}{R}\,\Gamma(\gamma_{12})
 =-\frac{2}{R}\,\Gamma(1+\gamma_{12})
 \xrightarrow{\delta\to0}-\frac{2}{R} .
 \label{eq:kk-extremal-witten-integral}
\end{equation}
Taking the limit as in \eqref{eq:kk-pairing} therefore gives a finite, nonzero three-point function proportional to $(P_{13}P_{23})^{-3}$~\cite{DHokerExtremal1999}.

\paragraph{\texorpdfstring{{\boldmath$\langle \cO_4\,\cO_4\,\mathcal{F}_4\,\mathcal{J}_4\rangle$}}{<O4 O4 F4 J4>}.}
The external spins are $(2,1)$, $(2,1)$, $(0,1)$ and $(1,1)$, respectively. Let $\mathcal R_{ij}$ be the set of irreducible representations in the product for legs $i,j$. Coupling the two spins independently gives
\[
\begin{aligned}
 12|34:\quad \mathcal R_{12}\cap\mathcal R_{34}
 &=\{\underbrace{(1,0)}_{\cO_2},\ \underbrace{(1,1)}_{\mathcal J_4},\ \underbrace{(1,2)}_{\mathcal F_6}\},\\
 13|24:\quad \mathcal R_{13}\cap\mathcal R_{24}
 &=\{(2,0),\ \underbrace{(2,1)}_{\cO_4},\ \underbrace{(2,2)}_{\mathcal J_6}\},\\
 14|23:\quad \mathcal R_{14}\cap\mathcal R_{23}
 &=\{(2,0),\ \underbrace{(2,1)}_{\cO_4},\ \underbrace{(2,2)}_{\mathcal J_6}\}.
\end{aligned}
\]
In $12|34$ the $\cO_4\cO_4\mathcal F_6$ vertex carries the same factor $2\zeta-4/r=-\delta/R$, now with $\delta=2\Delta_{\cO_4}-\Delta_{\mathcal F_6}=d-4$. At four points $\gamma_{12}$ remains an independent Mellin variable. The extremal limit therefore does not force $\Gamma(\gamma_{12})$ onto a pole. The exchange integral is finite at $d=4$ by the power counting in appendix~\ref{app:boundary}~\cite[app.~A]{DHokerNearExtremal2000}, so the $\mathcal F_6$ exchange vanishes.

\begin{figure}[H]
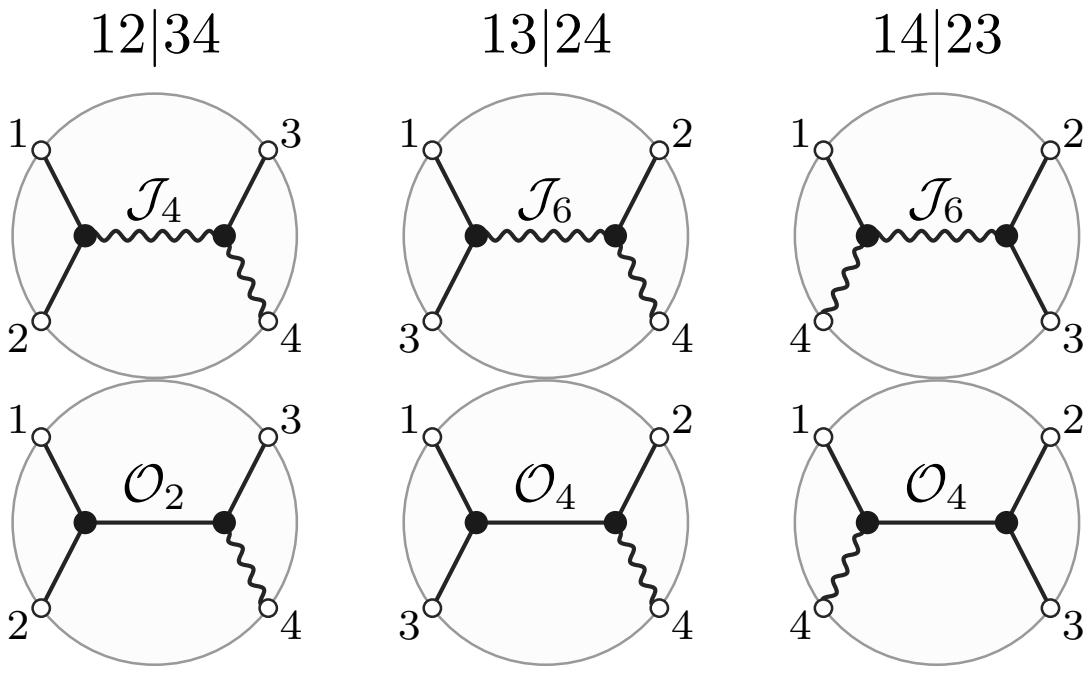

 \centering
 \WDpanel{5}{DF65FEF9BCFEDF8556D6D562EB5F8B44}{%
\WDlegs{scalar}{scalar}{scalar}{vector}
 \setlength{\tabcolsep}{9pt}
 \begin{tabular}{@{}ccc@{}}
 $12|34$ & $13|24$ & $14|23$\\[3pt]
 \WDexchange{1}{2}{3}{4}{vector}{\mathcal{J}_4}&
 \WDexchange{1}{3}{2}{4}{vector}{\mathcal{J}_6}&
 \WDexchange{1}{4}{2}{3}{vector}{\mathcal{J}_6}\\[4pt]
 \WDexchange{1}{2}{3}{4}{scalar}{\cO_2}&
 \WDexchange{1}{3}{2}{4}{scalar}{\cO_4}&
 \WDexchange{1}{4}{2}{3}{scalar}{\cO_4}
 \end{tabular}%
 }
 \caption{The full tree sum for $\langle\cO_4\cO_4 \mathcal{F}_4 \mathcal{J}_4\rangle$ in
 \eqref{eq:wd-kk-high}. Legs 1 and 2 carry $\cO_4$, leg 3 carries $\mathcal{F}_4$, and
 leg 4 carries $\mathcal{J}_4$. Each column contains the vector exchange (top) and the
 scalar exchange (bottom) with nonzero cubic couplings at both ends.}
 \label{fig:wd-kk-high}
\end{figure}

In both crossed channels, $(2,0)$ is absent from the spectrum. The quartic vertex cannot contract a single AdS index with three sphere indices. This leaves the six exchanges in figure~\ref{fig:wd-kk-high},
\begin{equation}
 \cG_4(\cO_4,\cO_4,\mathcal{F}_4,\mathcal{J}_4)
   ={}\mathcal W^{\mathcal{J}_4}_{12|34}+\mathcal W^{\cO_2}_{12|34}+\big[\mathcal W^{\mathcal{J}_6}_{13|24}+\mathcal W^{\cO_4}_{13|24}
                  +(1\leftrightarrow2)\big].
 \label{eq:wd-kk-high}
\end{equation}

All these exchanges come from the same source \eqref{eq:kk-source-recursion}. In section~\ref{subsec:kk-proof} we apply the color replacement to that source before projecting onto sphere harmonics. A single calculation then covers all KK levels and multiplicities.

\subsection{Color-factor symmetry and the BCJ relation for supergluon multiplet correlators}
\label{subsec:kk-proof}

Apply the color replacement \eqref{eq:replacement} to the color-dressed KK correlator \eqref{eq:kk-pairing}, with $I=\{1,\ldots,n-1\}$. At the root vertex of \eqref{eq:kk-source-recursion} the branches $J$ and $K$ carry $A_J^b$ and $H_K^c$, respectively. Replacing $f^{a_nbc}$ by $\eta^{a_n}\delta^{bc}(\cC_J^{(d)}-\cC_K^{(d)})$ gives
\begin{equation}
\delta_n\cG_n^{a_1\cdots a_n}(e_1,\ldots,e_n)
=eR^2\eta^{a_n}\int_{\mathcal M_{d+4}}\sqrt G\,\dd X\,\dd^3y\,
 E_n^{\mathcal N}(X,y;e_n)\,\cX_{I,\mathcal N}(X,y).
\label{eq:kk-replaced-correlator}
\end{equation}
Acting with the two channel Casimirs on their respective currents gives the color source
\begin{equation}
\cX_{I,\mathcal N}=\sum_{J\sqcup K=I}^{\rm ord}\Tr\!\left[
 (\cK_1 A_J)^{\mathcal M}H_{K,\mathcal M\mathcal N}
 -A_J^{\mathcal M}(\cK_2 H_K)_{\mathcal M\mathcal N}\right].
\label{eq:kk-replaced-source}
\end{equation}
Indeed, covariance of the recursion under the product isometries and \eqref{eq:kinetic-combined} give
\begin{equation}
\cC_I^{(d)} A^a_{I,\mathcal N}=R^2(\cK_1 A_I^a)_{\mathcal N}=R^2 S^a_{I,\mathcal N},
\label{eq:kk-current-casimir}
\end{equation}
while on $H_I$ the same Casimir acts on both indices as $R^2\cK_2$, given in \eqref{eq:flux-k2}.

On the classical solution the flux identity \eqref{eq:final-local-identity} reduces to
\begin{subequations}
\begin{align}
\cX_{I,\mathcal N}&=\nabla_{\mathcal N}\Xi_I,\label{eq:kk-gradient}\\
\Xi&=\frac e2\Tr\!\left(F_{\mathcal M\mathcal N}[A^{\mathcal M},A^{\mathcal N}]\right)
 +\frac{e\zeta}{3}\Omega^{\mathcal M\mathcal N\mathcal P}
 \Tr\!\left(A_{\mathcal M}[A_{\mathcal N},A_{\mathcal P}]\right).\label{eq:kk-potential}
\end{align}
\end{subequations}
The color potential of the gauge connection is $\Xi=e\,\partial_e\mathcal L$ at fixed fields and flux. For each of the three root waves, transversality \eqref{eq:kk-free-input} and the boundary conditions of appendix~\ref{app:boundary} make the pairing of this gradient vanish. Thus, for separated insertions, fixed finite KK charges, and integer $d\geq4$,
\begin{equation}
\delta_n\cG_n^{a_1\cdots a_n}(e_1,\ldots,e_n)=0,
\qquad \tau_n\in\{\cO,\mathcal{J},\mathcal{F}\}.
\label{eq:kk-color-invariance}
\end{equation}
The fundamental BCJ relation moving the root leg $n$ is
\begin{equation}
\sum_{j=0}^{n-3}
\left(\cC_{U_j\cup\{n\}}^{(d)}-\cC_{U_j}^{(d)}\right)
G_n(\pi_j)=0.
\label{eq:kk-bcj}
\end{equation}
Here $U_j$ and $\pi_j$ are defined in \eqref{eq:U} and \eqref{eq:ordering}. The combined Casimir in \eqref{eq:kk-channel-casimir} annihilates each external leg even when its AdS Casimir is nonzero. The complement relation \eqref{eq:kk-complement} converts the branch weights into those in \eqref{eq:kk-bcj}, acting on the full spacetime and internal polarization dependence.

Finally, fields with $A_\alpha=0$ and no sphere dependence form the pure YM sector. Their external states are the $\mathcal{J}_2$ modes, the internal Casimirs vanish, and \eqref{eq:kk-bcj} reduces to \eqref{eq:ym-bcj-explicit}.

%% file: sections/05_noether.tex
\section{Color-factor symmetry and conserved currents}
\label{sec:noether}

The biadjoint scalar theory provides a useful starting point for understanding the BCJ relations of the preceding sections. Its two color groups enter the interaction symmetrically. The BCJ relation assigns them different roles. We replace a structure constant of the first group and recover a conservation law of the second.

Much of this picture survives in gauge theories. The first color group is common to all the theories considered here. The role of the second group can be played by a spacetime isometry group, in which case the corresponding Noether currents are built from the stress tensor. In this section we explain this correspondence and how it extends to the different components of the KK multiplet.

\subsection{The two color groups of the biadjoint scalar}
\label{subsec:common-color}

Consider a biadjoint scalar $\phi^{a\tilde a}$ transforming under $G\times\widetilde G$. We can rotate either color index independently,
\begin{subequations}\label{eq:bas-two-rotations}
\begin{align}
 \delta_\omega\phi^{a\tilde a}
 &=f^{abc}\omega^b\phi^{c\tilde a},\label{eq:bas-first-rotation}\\
 \delta_\xi\phi^{a\tilde a}
 &=\widetilde f^{\tilde a\tilde b\tilde c}\xi^{\tilde b}\phi^{a\tilde c}.
 \label{eq:bas-second-rotation}
\end{align}
\end{subequations}
The two rotations give rise to a pair of Noether currents,
\begin{subequations}\label{eq:bas-two-currents}
\begin{align}
 J^{Ma}&=f^{abc}\phi^{b\tilde b}\nabla^M\phi^{c\tilde b},\label{eq:bas-first-current}\\
 \widetilde j_{\rm BAS}^{M\tilde a}
 &=\widetilde f^{\tilde a\tilde b\tilde c}\phi^{b\tilde b}\nabla^M\phi^{b\tilde c}.
 \label{eq:noether-bas}
\end{align}
\end{subequations}
The two currents have exactly the same form, with the roles of the color groups interchanged.

We now choose $G$ for the color ordering. At the cubic vertex where the external leg $n$ meets two branches $B$ and $C$, the color replacement~\eqref{eq:replacement} acts on the first structure constant,
\begin{equation}
 f^{b a_n c}\widetilde f^{\tilde b\tilde a_n\tilde c}
 \quad\longrightarrow\quad
 \eta^{a_n}\delta^{bc}(\cC_C-\cC_B)
 \widetilde f^{\tilde b\tilde a_n\tilde c}.
 \label{eq:two-colors-vertex}
\end{equation}
Notice that the color indices on the right-hand side are contracted precisely as in the second current~\eqref{eq:noether-bas}. The first colors are summed over, while the second colors are coupled to the external particle through $\widetilde f$.

The remaining ingredient is the difference of Casimirs. Let $U$ and $V$ denote the scalar perturbiner coefficients on the two branches. Since each Casimir acts as $R^2\nabla^2$ on its own branch, the elementary identity
\begin{equation}
 U\cdot\nabla^2V-(\nabla^2U)\cdot V
 =\nabla_M\big(U\cdot\nabla^MV-(\nabla^MU)\cdot V\big)
 \label{eq:noether-product}
\end{equation}
turns the difference into a divergence. Here the dot contracts the first colors. Summing over all splittings of the perturbiner gives the divergence of $\widetilde j_{\rm BAS}^{M\tilde a}$ with the normalization in~\eqref{eq:app-bas-sum}. The shifted source therefore vanishes by conservation of the second color current~\cite{CPS2022,CheungMangan2021}.

The external polarization $\xi$ specifies which component of this current enters the calculation. Writing $k_{\widetilde G}$ for the generator selected by $\xi$, we have
\begin{subequations}\label{eq:bas-polarized}
\begin{align}
 \delta_\xi\phi&=[\xi,\phi]_{\widetilde G},\label{eq:bas-polarized-action}\\
 \widetilde j_{\rm BAS}^M[k_{\widetilde G}]
 &=\xi^{\tilde a}\widetilde j_{\rm BAS}^{M\tilde a}
 =\nabla^M\phi\cdot[\xi,\phi]_{\widetilde G}.
 \label{eq:bas-polarized-current}
\end{align}
\end{subequations}
Here the dot contracts all remaining field indices. Geometrically, $k_{\widetilde G}=\xi^{\tilde a}K_{\tilde a}$ is a Killing vector of the group manifold equipped with its bi-invariant metric. The generators $K_{\tilde a}$ act on the fields in the adjoint representation.

BAS also possesses the isometries of AdS. These have already entered the calculation through the channel Casimirs in~\eqref{eq:two-colors-vertex}. The conserved current selected by the external scalar, however, belongs to $\widetilde G$. The distinction between these two roles of a symmetry will be useful when we turn to gauge fields.

\subsection{From color currents to isometry currents}
\label{subsec:second-color}

The coupled YM--BAS theory allows us to follow this correspondence within a single theory. Gauging the first color group $G$ introduces a gluon while preserving the global symmetry $\widetilde G$. We can therefore attach either a biadjoint scalar or a gluon to the same pair of scalar branches.

\paragraph{The scalar root.}
For an external scalar, the second color rotation in~\eqref{eq:bas-polarized-action} remains a symmetry. Since the scalars now interact with the gauge field, the ordinary derivative in~\eqref{eq:bas-polarized-current} becomes a gauge-covariant derivative,
\begin{equation}
 \widetilde j^M[k_{\widetilde G}]
 =D^M\phi\cdot[\xi,\phi]_{\widetilde G}.
 \label{eq:noether-yms-current}
\end{equation}
The gluon carries no second color and is invariant under this rotation. The change from $\nabla$ to $D$ in the shifted source follows from~\eqref{eq:app-current-covariantization}--\eqref{eq:scalar-cubic-offshell}. By~\eqref{eq:flavor-ward} and~\eqref{eq:noether-flavor-source},
\begin{equation}
 \xi^{\tilde a}\cX_I^{\tilde a}
 =2\lambda\big[\nabla_M\widetilde j^M[k_{\widetilde G}]\big]_I=0.
 \label{eq:noether-yms-cancellation}
\end{equation}
The mechanism is the same as in BAS.

\paragraph{The gluon root.}
Now keep the two scalar branches fixed and replace the external scalar by a gluon. The first color factor at the vertex is unchanged. To identify the counterpart of the second color rotation, write the gluon wave as $E_n^M=(E_d/R)k_X^M$ using~\eqref{eq:vector-kernel}. We put the root index first and remove $ef^{a_nbc}$ and the scalar profile of each external wave. The two cubic vertices in~\eqref{eq:wd-yms-pair-bas} and~\eqref{eq:wd-yms-pair-vector} then give
\begin{subequations}\label{eq:noether-vertex-comparison}
\begin{align}
 \phi^3:\quad&
 \lambda\big([\xi,U]^{\tilde a}V^{\tilde a}-U^{\tilde a}[\xi,V]^{\tilde a}\big),
 \label{eq:noether-scalar-vertex}\\
 A\phi\phi:\quad&
 U^{\tilde a}\mathscr L_{k_X}V^{\tilde a}
 -(\mathscr L_{k_X}U^{\tilde a})V^{\tilde a}.
 \label{eq:noether-gluon-vertex}
\end{align}
\end{subequations}
The correspondence is particularly simple. The scalar generates a rotation of the second color at a fixed bulk point. The gluon generates an infinitesimal displacement of that point along an AdS Killing vector. The two vertices compare the action of the corresponding generator on the two branches.

We can follow the same correspondence at the level of the Noether currents. For a scalar field, an internal rotation and an isometry act as
\begin{subequations}\label{eq:noether-two-actions}
\begin{align}
 \delta_\xi\phi&=[\xi,\phi]_{\widetilde G},\label{eq:noether-internal-action}\\
 \delta_k\phi&=\mathscr L_k\phi=k^N\nabla_N\phi.\label{eq:noether-isometry-action}
\end{align}
\end{subequations}
An internal rotation leaves the Lagrangian unchanged at each point. An isometry moves the point at which the Lagrangian is evaluated. Consequently,
\begin{subequations}\label{eq:noether-two-variations}
\begin{align}
 \delta_\xi\mathcal L&=0,\label{eq:noether-internal-variation}\\
 \delta_k\mathcal L&=\nabla_M(k^M\mathcal L).\label{eq:noether-isometry-variation}
\end{align}
\end{subequations}
For a scalar theory with a canonical kinetic term, the corresponding currents are
\begin{subequations}\label{eq:noether-two-currents}
\begin{align}
 \widetilde j^M[k_{\widetilde G}]&=\nabla^M\phi\cdot[\xi,\phi]_{\widetilde G},\label{eq:noether-internal-scalar-current}\\
 j^M[k]&=\nabla^M\phi\cdot\mathscr L_k\phi-k^M\mathcal L
 =\Theta^M{}_N k^N.\label{eq:noether-isometry-scalar-current}
\end{align}
\end{subequations}
The additional term in~\eqref{eq:noether-isometry-scalar-current} follows directly from~\eqref{eq:noether-isometry-variation}. We thus recognize the familiar isometry current constructed from the stress tensor~\cite{BlaschkeEtAl2016} as the counterpart of the second color current in BAS.

In YM--BAS the gauge field also transforms under the isometry. Both fields contribute to the current in~\eqref{eq:app-isometry-noether}, whose stress tensor obeys~\eqref{eq:noether-ads-ward}.

\paragraph{Pure Yang--Mills theory.}
The same interpretation applies when we remove the biadjoint scalars. The first group is still the gauge group $G$, while the AdS isometry acts on the remaining gauge field through
\begin{equation}
 (\mathscr L_k A)_M=k^N\nabla_N A_M+A_N\nabla_M k^N.
 \label{eq:noether-one-form-action}
\end{equation}
The second term accounts for the rotation of the vector index. Combining this isometry with the compensating gauge transformation in~\eqref{eq:app-lie-connection}--\eqref{eq:app-compensated-variation} gives the conserved current
\begin{equation}
 j_{\rm YM}^M[k]
 =\big(F^{MP}\cdot F_{NP}-\Pi^M{}_N\mathcal L_{\rm YM}\big)k^N.
 \label{eq:noether-ym-isometry}
\end{equation}
In this case the AdS isometry group plays both roles encountered in the BAS calculation. Its quadratic Casimir supplies the differential operator in the color replacement, and its Killing vectors generate the transformations whose Noether currents enter the shifted source.

\paragraph{The KK multiplet.}
For the gauge theory on $\AdS_{d+1}\times S^3$, the same gauge field carries components along two different spaces. The corresponding isometry group, up to a covering, is
\begin{equation}
 SO(d+1,1)\times SU(2)_R\times SU(2)_L .
 \label{eq:noether-kk-isometries}
\end{equation}
All three families of external particles share the channel Casimir~\eqref{eq:kk-channel-casimir}. Each factor in~\eqref{eq:noether-kk-isometries} gives a family of conserved currents. The external particle determines which of these currents enters the color replacement.

The operators $\mathcal J_p$ descend from the AdS components of the gauge field. Their polarizations select an AdS Killing vector $k_X$, just as in pure YM. The dependence on the sphere is carried by the scalar harmonic multiplying this vector in~\eqref{eq:j-wave}. The current $j^{\mathcal M}[k_X]=\mathcal T^{\mathcal M}{}_N k_X^N$ uses the stress tensor with the flux contribution in~\eqref{eq:improved-noether-flux}.

The operators $\cO_p$ and $\mathcal F_p$ descend from the sphere components of the same gauge field~\cite{Kruczenski2003}. The six Killing vectors of $S^3\simeq SU(2)$ generate right and left translations~\cite{LindblomTaylorZhang2017}. The $\cO_p$ wave in~\eqref{eq:o-wave} selects a right translation generated by $k_R$ in $SU(2)_R$, while the $\mathcal F_p$ wave in~\eqref{eq:f-wave} selects a left translation generated by $k_L$ in $SU(2)_L$. In the conventions of appendix~\ref{app:harmonics}, their dual one-forms are
\begin{subequations}\label{eq:noether-sphere-generators}
\begin{align}
 k_{R,\alpha}&=v^a v^b e^R_{\alpha,ab},\label{eq:noether-sphere-right}\\
 k_{L,\alpha}&=\bar v^{\dot a}\bar v^{\dot b} e^L_{\alpha,\dot a\dot b}.
 \label{eq:noether-sphere-left}
\end{align}
\end{subequations}
Here $e^R$ is left-invariant and $e^L$ is right-invariant. The associated currents measure the angular momentum carried by the bulk fields on $S^3$,
\begin{subequations}\label{eq:noether-sphere-currents}
\begin{align}
 j^{\mathcal M}[k_R]&=\Theta_{\rm YM}^{\mathcal M}{}_{\alpha}\,k_R^\alpha,
 \label{eq:noether-sphere-current-r}\\
 j^{\mathcal M}[k_L]&=\Theta_{\rm YM}^{\mathcal M}{}_{\alpha}\,k_L^\alpha.
 \label{eq:noether-sphere-current-l}
\end{align}
\end{subequations}
Here $\Theta_{\rm YM}$ is the Yang--Mills stress tensor on the full product space. The flux contribution to its divergence vanishes in the sphere directions by~\eqref{eq:app-sphere-flux}, so both currents obey~\eqref{eq:noether-kk-current} and are conserved on shell.

From the boundary perspective these are internal symmetries. From the bulk perspective they are ordinary rotations of the sphere. The three families of external particles thus select different isometry currents of a single higher-dimensional gauge theory.

The external waves in all these examples can be written as
\begin{equation}
 E=w k .
 \label{eq:noether-wave-comparison}
\end{equation}
Here $w$ is a scalar profile and $k$ specifies the symmetry generator. For the KK scalars, $w$ can carry both sphere spins even when $k$ belongs to just one of the two $SU(2)$ factors. Table~\ref{tab:second-color} collects the corresponding groups, Killing vectors and conserved currents.

\begin{table}[H]
\centering\small
\setlength{\tabcolsep}{3pt}
\renewcommand{\arraystretch}{1.23}
\begin{tabular*}{\linewidth}{@{\extracolsep{\fill}}lllll@{}}
\toprule
Theory and root & Second group & Killing vector & Profile $w$ & Current\\
\midrule
BAS, scalar & $\widetilde G$ & $k_{\widetilde G}$ & $E_d$ & $\widetilde j_{\rm BAS}[k_{\widetilde G}]$\\
\addlinespace[3pt]
YM--BAS, scalar & $\widetilde G$ & $k_{\widetilde G}$ & $E_d$ & $\widetilde j[k_{\widetilde G}]$\\
YM--BAS, gluon & $SO(d+1,1)$ & $k_X$ & $E_d/R$ & $j_{\rm tot}[k_X]$\\
YM, gluon & $SO(d+1,1)$ & $k_X$ & $E_d/R$ & $j_{\rm YM}[k_X]$\\
\addlinespace[3pt]
KK, $\mathcal J_p$ & $SO(d+1,1)$ & $k_X$ & $\frac{2(p-1)}{pR}E_{\epsilon p+2}Y_p^{\mathcal J}$ & $j[k_X]$\\
KK, $\cO_p$ & $SU(2)_R$ & $k_R$ & $N_p^{\cO}E_{\epsilon p}h^{p-2}$ & $j[k_R]$\\
KK, $\mathcal F_p$ & $SU(2)_L$ & $k_L$ & $N_p^{\mathcal F}E_{\epsilon p+2}h^{p-4}$ & $j[k_L]$\\
\bottomrule
\end{tabular*}
\caption{The symmetry and conserved current selected by each external particle. The first group is $G$ throughout. We use $E_\Delta=E_\Delta(X;P)$ and $Y_p^{\mathcal J}=N_p^{\mathcal J}h^{p-2}$, with $h=v_a n^{a\dot a}(y)\bar v_{\dot a}$. The sphere harmonics are given in~\eqref{eq:coherent-o} and~\eqref{eq:coherent-f}.}
\label{tab:second-color}
\end{table}

\paragraph{Current conservation and the BCJ relation.}
We can now compare the effect of the color replacement for a biadjoint scalar in YM--BAS and for every gauge-field root in table~\ref{tab:second-color}. After stripping off the scalar profiles, the local identities~\eqref{eq:noether-flavor-source}, \eqref{eq:noether-ads-source} and~\eqref{eq:full-green-noether} give
\begin{subequations}\label{eq:noether-both-roots}
\begin{align}
 \xi^{\tilde a}\cX_I^{\tilde a}
 &=2\lambda\big[\nabla_M\widetilde j^M[k_{\widetilde G}]\big]_I ,
 \label{eq:noether-flavor}\\
 k^{\mathcal N}\cX_{I,\mathcal N}
 &=-2\big[\nabla_{\mathcal M}j^{\mathcal M}[k]\big]_I
 +k^{\mathcal N}\nabla_{\mathcal N}\Xi_I .
 \label{eq:noether-ads-pair}
\end{align}
\end{subequations}
Both currents are conserved by the lower-order equations of motion. In~\eqref{eq:noether-ads-pair} the remaining term is the variation of the color potential along the same Killing vector that selects the current. Its explicit form is given in~\eqref{eq:ym-potential}, \eqref{eq:cubic-vector-root} and~\eqref{eq:kk-potential}.

Restoring the scalar profile $w$ in~\eqref{eq:noether-wave-comparison} and using the transversality of the external wave, as in~\eqref{eq:kk-free-input}, gives
\begin{equation}
 E^{\mathcal N}\cX_{I,\mathcal N}
 =\nabla_{\mathcal N}(E^{\mathcal N}\Xi_I).
 \label{eq:noether-final-divergence}
\end{equation}
The sphere has no boundary, and the AdS boundary term vanishes for separated insertions as shown in appendix~\ref{app:boundary}.

The BCJ relations thus retain a simple feature of the biadjoint scalar theory. We replace a color factor of the first group and recover a conservation law of the second. Depending on the external particle, the conserved quantity is a second color charge, an AdS isometry charge or an angular momentum on the internal sphere.

%% file: sections/05_examples.tex
\section{BCJ relations in Mellin space}
\label{sec:examples}

The BCJ coefficients act by differentiation on the boundary data. On a Mellin monomial, a derivative brings down an exponent, while multiplication by a boundary invariant shifts that exponent. The channel Casimirs thus become finite-difference operators on the full color-ordered Mellin amplitudes. For spinning correlators the shifts also redistribute the powers of the polarization contractions.

\subsection{Spinning Mellin amplitudes}
\label{sec:examples-minimal}

We use the polarizations of section~\ref{subsec:casimirs}~\cite{CostaEtAl2011}. For a scalar correlator the Mellin integral resolves the dependence on the distances $P_{ij}=-2P_i\cdot P_j$~\cite{Penedones}. For the parity-even spinning correlators considered here there are two further types of contraction, $2Z_i\cdot P_j$ and $2Z_i\cdot Z_j$. Their powers are nonnegative integers. Recording these powers gives the discrete part of the spinning Mellin transform~\cite{HuangTang}. For a complete color ordering $\pi$, write $G_\pi\equiv G_n(\pi)$ and $\mathcal M_\pi\equiv\mathcal M_n(\pi)$ for the ordered correlator and its Mellin amplitude. The transform reads
\begin{equation}
 \begin{split}
  G_\pi(P,Z;v,\bar v)
  ={}&\sum_{\eta\in\Lambda_{s}}\int[d\gamma]\,
       \mathcal M_\pi(\gamma,\eta;v,\bar v)
       \prod_{i<j}\Gamma(\gamma_{ij})P_{ij}^{-\gamma_{ij}}\\
   &\times\prod_{i\ne j}
       \frac{(2Z_i\cdot P_j)^{\eta_{i'j}}}{\eta_{i'j}!}
       \prod_{i<j}
       \frac{(2Z_i\cdot Z_j)^{\eta_{i'j'}}}{\eta_{i'j'}!}.
 \end{split}
 \label{eq:ex-spinning-mellin}
\end{equation}
Here $i'$ labels $Z_i$ and $i$ labels $P_i$. The spinors $v_i,\bar v_i$ still carry the two sphere polarizations. The measure integrates over the independent $\gamma_{ij}$, and $\Lambda_s$ contains the assignments of $\eta$ allowed by the external spins. Homogeneity in $P_i$ and $Z_i$ gives, respectively,
\begin{align}
 \sum_{j\ne i}(\gamma_{ij}-\eta_{j'i})&=\Delta_i,\label{eq:ex-continuous-support}\\
 \sum_{j\ne i}(\eta_{i'j}+\eta_{i'j'})&=s_i.\label{eq:ex-discrete-support}
\end{align}
For example, with two currents on legs 1 and 2 and two scalars, one power of each $Z$ can occur in $2Z_1\cdot Z_2$ or in $(2Z_1\cdot P_j)(2Z_2\cdot P_k)$. These monomials are components of one amplitude. The spin part of the channel generator can mix them, and transversality relates their coefficients. We therefore apply the Casimir to the full amplitude before reading off the coefficient of $2Z_1\cdot Z_2$.

For a physical channel $I$, let $\mathcal L_I$ contain both $i$ and $i'$ for every leg $i\in I$, and let $\mathcal R_I$ contain the labels of its complement. Set $\gamma_{i'j}=-\eta_{i'j}$ and $\gamma_{i'j'}=-\eta_{i'j'}$, with symmetric pair indices and $\gamma_{ii'}=0$. The channel variable collects all contractions across the cut,
\begin{equation}
  \gamma_{I\bar I}
  =\sum_{a\in\mathcal L_I}\sum_{i\in\mathcal R_I}\gamma_{ai}.
  \label{eq:ex-channel-mellin}
\end{equation}
Displaying the four shifted arguments first, we define
\begin{equation}
 [\mathcal M]^{ab,cd}_{ef,gh}(\gamma)
 =\mathcal M\bigl(\gamma_{ab}+1,\,\gamma_{cd}+1,\,
                  \gamma_{ef}-1,\,\gamma_{gh}-1,\,\ldots\bigr).
 \label{eq:ex-mellin-shift-action}
\end{equation}
The ellipsis denotes the other Mellin variables at their original values. For a pair containing a primed label, raising $\gamma=-\eta$ by one lowers the corresponding polarization power by one. With spacetime Casimir eigenvalue $\Delta(\Delta-d)+s(s+d-2)$, the Mellin-space action on the full polarized amplitude is~\cite{HuangTang}
\begin{equation}
 \begin{split}
  \widehat{\mathcal C}_{X,I}\mathcal M
  ={}&\gamma_{I\bar I}(\gamma_{I\bar I}-d)\mathcal M\\
  &-\sum_{\substack{a,b\in\mathcal L_I\;:\;a\ne b\\
                    i,j\in\mathcal R_I\;:\;i\ne j}}
     \left(\gamma_{ai}\gamma_{bj}
       \left(\mathcal M-[\mathcal M]^{ai,bj}_{aj,bi}\right)
       +\gamma_{ab}\gamma_{ij}[\mathcal M]^{ab,ij}_{ai,bj}\right).
 \end{split}
 \label{eq:ex-mellin-casimir}
\end{equation}
Each shift in \eqref{eq:ex-mellin-casimir} preserves the homogeneity conditions \eqref{eq:ex-continuous-support} and \eqref{eq:ex-discrete-support}. For example, in channel $12$ the term $-\gamma_{1'2'}\gamma_{34}[\mathcal M]^{1'2',34}_{1'3,2'4}$ contributes to the coefficient of $2Z_1\cdot Z_2$. At $\eta_{1'2'}=1$ with all other polarization powers zero, it samples the coefficient of $(2Z_1\cdot P_3)(2Z_2\cdot P_4)$ at $\gamma_{34}+1$.

The two sphere polarizations admit separate finite Mellin expansions. With $v_{ij}=\epsilon_{ab}v_i^av_j^b$ and the same convention for $\bar v_{ij}$, write
\begin{equation}
 \mathcal M_\pi(\gamma,\eta;v,\bar v)
 =\sum_{n,\bar n}\mathcal M_\pi(\gamma,\eta;n,\bar n)
   \prod_{i<j}\frac{v_{ij}^{n_{ij}}}{n_{ij}!}
               \frac{\bar v_{ij}^{\bar n_{ij}}}{\bar n_{ij}!},\qquad
 \sum_{j\ne i} n_{ij}=2j_{R,i},\quad
 \sum_{j\ne i}\bar n_{ij}=2j_{L,i}.
 \label{eq:sphere-discrete-mellin}
\end{equation}
Both arrays have nonnegative integer entries. This extends the discrete sphere expansion used for scalar amplitudes~\cite{Drummond2023,Huang2025} to the two spinors of each KK state. For $i,j\in I$ and $a,b\in\bar I$, let $e_{ia}=e_{ai}$ denote one unit in that pair. The elementary shift exchanges the partners of two contractions across the cut,
\begin{equation}
 (T_{ij;ab}f)(n)=f(n-e_{ia}-e_{jb}+e_{ib}+e_{ja}).
 \label{eq:sphere-unit-shift}
\end{equation}
Let $m_I=\sum_{i\in I,a\in\bar I}n_{ia}$ and $s_{ij;ab}=s_{ia}s_{jb}s_{ib}s_{ja}$, where $s_{ia}=+1$ for $i<a$ and $-1$ for $i>a$. These signs put the antisymmetric brackets back in the order $i<j$ used in \eqref{eq:sphere-discrete-mellin}. The $SU(2)_R$ Casimir acts on the coefficients by
\begin{equation}
 \widehat{\mathcal C}_{R,I} f(n)
 =\frac{m_I(m_I+2)}4 f(n)
 +\sum_{\substack{i<j\,\in I\\a,b\in\bar I,\ a\ne b}}
 n_{ia}n_{jb}\,(s_{ij;ab}T_{ij;ab}-1)f(n).
 \label{eq:sphere-shift-casimir}
\end{equation}
Indeed, a bracket with both ends in $I$ is a singlet. Each bracket crossing the cut carries a spin one-half at its $I$ end. For two such ends, $2\boldsymbol J_r\!\cdot\!\boldsymbol J_s=P_{rs}-\tfrac12$, where $P_{rs}$ interchanges them. Counting the pairs gives \eqref{eq:sphere-shift-casimir} with the factorials in \eqref{eq:sphere-discrete-mellin}. The $SU(2)_L$ Casimir has the same action with $n\to\bar n$. Bracket monomials obey the Schouten identity $v_{ij}v_{ab}-v_{ia}v_{jb}+v_{ib}v_{ja}=0$ and its barred counterpart. The relation holds on the resulting polynomial, or coefficient by coefficient after straightening to independent monomials.

The full KK channel operator is therefore a finite-difference operator in the spacetime and both sphere Mellin variables,
\begin{equation}
  \widehat{\mathcal C}^{(d)}_I
  =\widehat{\mathcal C}_{X,I}
   +(d-2)\widehat{\mathcal C}_{R,I}
   -(d-2)(d-1)\widehat{\mathcal C}_{L,I}.
  \label{eq:ex-full-mellin-casimir}
\end{equation}
For pure AdS external states only the spacetime operator enters the YM and YM--BAS relations. For a KK mode of the gauge connection, the combined Casimir vanishes on each physical external leg. Using the set $U_j$ and the ordering $\pi_j$ defined in \eqref{eq:U} and \eqref{eq:ordering}, the relation obtained by moving leg $n$ is
\begin{equation}
 \sum_{j=0}^{n-3}
 \left(\widehat{\mathcal C}_{U_j\cup\{n\}}^{(d)}
             -\widehat{\mathcal C}_{U_j}^{(d)}\right)\mathcal M_n(\pi_j)=0.
 \label{eq:ex-all-n-mellin-bcj}
\end{equation}
At four points the Ward identities equate complementary channels, and this reduces to
\begin{equation}
  \widehat{\mathcal C}_{23}^{(d)}\mathcal M_4(1,4,2,3)
  -\widehat{\mathcal C}_{12}^{(d)}\mathcal M_4(1,2,4,3)=0.
  \label{eq:ex-full-mellin-bcj}
\end{equation}
At five points, moving leg 5 through $(1,2,3,4)$ gives three terms. Using complementary channels $125|34$ and $123|45$ and the vanishing single-leg Casimirs, we find
\begin{equation}
  \widehat{\mathcal C}^{(d)}_{15}\mathcal M_{15234}
  +\bigl(\widehat{\mathcal C}^{(d)}_{34}-\widehat{\mathcal C}^{(d)}_{12}\bigr)\mathcal M_{12534}
  -\widehat{\mathcal C}^{(d)}_{45}\mathcal M_{12354}=0.
  \label{eq:ex-five-mellin-bcj}
\end{equation}
In the shorthand $\mathcal M_{15234}=\mathcal M_5(1,5,2,3,4)$, the subscript gives the color ordering. When present, a superscript lists the external species or KK weights in physical label order. Each polarization stays attached to its leg. The equality is understood on the support of \eqref{eq:ex-continuous-support} and \eqref{eq:ex-discrete-support}, modulo any tensor identities in the chosen dimension.

\subsection{Four- and five-point examples}
\label{sec:mellin-spinning-checks}

The first example shows how the spacetime and sphere Casimirs cancel an exchange pole in $d=4,5,6$. The second shows how spin mixes polarization structures. The five-point example isolates the contribution of $SU(2)_L$.

\paragraph{\texorpdfstring{{\boldmath$\langle\cO_{p_1}\,\cO_{p_2}\,\cO_{p_3}\,\cO_{p_4}\rangle$}}{<O(p1) O(p2) O(p3) O(p4)>}.}
Write the full amplitude of ref.~\cite{Alday2021} as $c_s M_s+c_t M_t+c_u M_u$, where $s,t,u$ refer to $12,14,13$, respectively. In the DDM basis with endpoints $1,3$, we have $\mathcal M_{1423}=M_t-M_u$ and $\mathcal M_{1243}=M_u-M_s$. Write $\widehat{\cC}_s=\widehat{\cC}^{(d)}_{12}$ and similarly for $t,u$. The Ward identities give $\widehat{\cC}^{(d)}_{23}=\widehat{\cC}_t$ and $\widehat{\cC}_s+\widehat{\cC}_t+\widehat{\cC}_u=0$ on these amplitudes. Thus each channel term is acted on by its own Casimir,
\begin{equation}
 \widehat{\cC}^{(d)}_{23}\mathcal M_{1423}-\widehat{\cC}^{(d)}_{12}\mathcal M_{1243}
 =\widehat{\cC}_s M_s+\widehat{\cC}_t M_t+\widehat{\cC}_u M_u=0 .
 \label{eq:ex-abfz-full-four}
\end{equation}

For four $\cO_2$ insertions in $d=4$, set $s=4-2\gamma_{12}$, $t=4-2\gamma_{14}$ and $u=4-2\gamma_{13}$, so $s+t+u=8$. Define $A_s=v_{12}v_{34}$, $A_t=v_{14}v_{23}$ and $A_u=v_{13}v_{42}$. Up to a common normalization the three terms are
\begin{equation}
\begin{aligned}
 M_s&=\frac{A_s[A_t(u-4)-A_u(t-4)]}{s-2},\\
 M_t&=\frac{A_t[A_u(s-4)-A_s(u-4)]}{t-2},\\
 M_u&=\frac{A_u[A_s(t-4)-A_t(s-4)]}{u-2}.
\end{aligned}
\end{equation}
We separate the two contributions using~\eqref{eq:ex-mellin-casimir} and~\eqref{eq:sphere-shift-casimir}. We find
\begin{align}
 \widehat{\cC}_{X,12} M_s
 &=4A_s[A_t(u-3)-A_u(t-3)]+\frac{2s}{s-2}A_s(A_t-A_u),\nonumber\\
 2\widehat{\cC}_{R,12} M_s&=-\frac{2s}{s-2}A_s(A_t-A_u).
\end{align}
The pole cancels within the $s$ channel. Cycling the labels gives
\begin{equation}
\begin{aligned}
 \widehat{\cC}_s M_s&=4A_s[A_t(u-3)-A_u(t-3)],\\
 \widehat{\cC}_t M_t&=4A_t[A_u(s-3)-A_s(u-3)],\\
 \widehat{\cC}_u M_u&=4A_u[A_s(t-3)-A_t(s-3)].
\end{aligned}
\end{equation}
Each product now occurs twice with opposite signs. For instance, $A_s A_t(u-3)$ cancels between the first two lines. For arbitrary allowed weights in $d=4,5,6$, the same cancellation of poles leaves three polynomials of degree at most one. Their linear and constant terms cancel separately. The ancillary file gives the sum over descendants for general weights.

\paragraph{\texorpdfstring{{\boldmath$\langle \mathcal{J}_2\,\mathcal{J}_2\,\cO_2\,\cO_2\rangle$}}{<J2 J2 O2 O2>}.}
We now specialize to $d=4$. The two currents are sphere singlets. Channel $12$ carries $(0,0)$ and channel $13$ carries $(1,0)$. Hence only the second ordering receives the shift $2j_R(j_R+1)=4$. Stripping off $v_{34}v_{43}$, we obtain
\begin{equation}
 \widehat{\cC}_{X,12}\mathcal M_{1234}
 -(\widehat{\cC}_{X,13}+4)\mathcal M_{1324}=0.
 \label{eq:ex-spinning-mixed-bcj}
\end{equation}
Let $[\,\cdot\,]_H$ select the coefficient of $H=2Z_1\cdot Z_2$. For this component set $a=6-2\gamma_{12}$, $b=2\gamma_{12}+2\gamma_{13}-2$ and $c=8-a-b$. In the conventions of ref.~\cite[sec.~5.2.3]{HuangTang}, the two inputs are
\begin{equation}
\begin{aligned}
 6[\mathcal M_{1234}]_H&=-5-\frac{1}{b-2}-\frac{5(b-3)}{a-2},\\
 6[\mathcal M_{1324}]_H&=\phantom{-}5+\frac{1}{b-2}+\frac{1}{c-2}.
\end{aligned}
\end{equation}
The shifts in \eqref{eq:ex-mellin-casimir} mix $H$ with products $(2Z_1\cdot P_j)(2Z_2\cdot P_k)$. We therefore act on the complete amplitudes before projecting onto $H$. Relabeling both ordinary and primed indices in the second ordering gives
\begin{equation}
\begin{aligned}
 \big[\widehat{\cC}_{X,12}\mathcal M_{1234}\big]_H
 &=\frac{14}{3}(c-2)+\frac{a-2}{3(b-2)},\\
 \big[\widehat{\cC}_{X,13}\mathcal M_{1324}\big]_H
 &=\frac{14}{3}(c-2)+\frac{a-2}{3(b-2)}-4[\mathcal M_{1324}]_H.
\end{aligned}
 \label{eq:ex-spinning-mixed-nonzero-check}
\end{equation}
The sphere Casimir supplies exactly the missing $4[\mathcal M_{1324}]_H$. We find the same equality for all nine remaining polarization assignments.

\paragraph{\texorpdfstring{{\boldmath$\langle \cO_3\,\cO_3\,\cO_2\,\cO_2\,\cO_2\rangle$}}{<O3 O3 O2 O2 O2>}.}
Only legs $1,2$ carry $SU(2)_L$ spin. They form the singlet $\bar v_{12}$. Of the four channels in \eqref{eq:ex-five-mellin-bcj}, only $15$ separates these two legs. Its left Casimir contributes $-6\times\tfrac34=-\tfrac92$. With $\widehat K_{ij}=\widehat{\cC}_{X,ij}+2\widehat{\cC}_{R,ij}$, the relation becomes
\begin{equation}
 (\widehat K_{15}-\tfrac92)\mathcal M^{33222}_{15234}
 +(\widehat K_{34}-\widehat K_{12})\mathcal M^{33222}_{12534}
 -\widehat K_{45}\mathcal M^{33222}_{12354}=0.
 \label{eq:ex-five-charged-bcj}
\end{equation}
A double pole makes the effect of this shift visible. Strip off $\bar v_{12}$ and take $v_1=v_5=(1,0)$, $v_2=v_4=(1,1)$ and $v_3=(0,1)$. At these polarizations, the coefficients of $[(\gamma_{14}-1)(\gamma_{23}-1)]^{-1}$ in the three amplitudes $\mathcal M_{15234}$, $\mathcal M_{12534}$ and $\mathcal M_{12354}$ are, up to a common normalization~\cite{Huang2025},
\begin{equation}
 \big(-2\gamma_{15},\ 0,\ 2\gamma_{15}\big).
 \label{eq:ex-five-double-pole-input}
\end{equation}
We apply the Casimirs to the full amplitudes before taking the residues and fixing the polarizations. The coefficients of the same double pole in the three signed terms of~\eqref{eq:ex-five-charged-bcj} are
\begin{equation}
 \big(-8\gamma_{15}(3-2\gamma_{15}),\ 0,\ 8\gamma_{15}(3-2\gamma_{15})\big).
 \label{eq:ex-five-double-pole-output}
\end{equation}
Omitting the left Casimir would leave $-9\gamma_{15}$ in the sum. The full relation holds for all sphere polarizations at general values of the five independent Mellin variables.

At four points in $d=4$ we also checked all 138 polarization assignments for $\mathcal J_2^4$~\cite{HuangTang,DiwakarEtAl2021,HRT2022,BFMZ}, the exchange and contact diagrams for $\mathcal J_3^4$ in \eqref{eq:wd-kk-j3-four}, and $\mathcal F_4\cO_3^2\cO_2$~\cite{Huang2025}. At five points we checked $\cO_2^5$~\cite{AldayFive2022,CaoConstruct2024} and $\cO_2^4\mathcal J_2$~\cite{CaoConstruct2024,CaoSuper2024}. The scalar and one-current checks using ref.~\cite{CaoConstruct2024} extend to eight and six points, respectively, at general Mellin kinematics. For five and six currents we tested one-parameter families in scaffolding variables~\cite{HeScaffolding2026}. The ancillary file \texttt{BCJ\_Mellin\_checks.zip} gives the details.

\subsection{From full to reduced Mellin amplitudes for four supergluons}
\label{subsec:examples-reduced}

For four scalar superprimaries $\mathcal O_2$ in $\AdS_5\times S^3$, the reduced Mellin amplitudes obey an algebraic BCJ relation~\cite{Drummond2023}. We show how it follows from our relation for the full correlator. Write $s$ and $t$ for the $12$ and $14$ channels and $\alpha=v_{13}v_{24}/(v_{12}v_{34})$ for the $SU(2)_R$ cross ratio. The complementary channels $23$ and $14$ have the same Casimir, and four-point reflection identifies the orderings $1243$ and $1342$. Thus \eqref{eq:ex-full-mellin-bcj} reads
\begin{equation}
 \widehat{\cC}^{(4)}_{14}\mathcal M_{1423}=\widehat{\cC}^{(4)}_{12}\mathcal M_{1342}.
 \label{eq:ex-full-Mellin-BCJ}
\end{equation}
Here each channel Casimir shifts $s,t$ and differentiates the polarization dependence in $\alpha$.

In position space, write $G_\pi=\mathcal P g_\pi$ with the common prefactor $\mathcal P=(v_{12}v_{34}/(P_{12}P_{34}))^2$, and set $U=z\bar z$ and $V=(1-z)(1-\bar z)$. The superconformal Ward identity fixes the polarization dependence of the dynamical part~\cite{NirschlOsborn2005,Alday2021,ZhouDoubleCopy},
\begin{equation}
 g_\pi=g_{0,\pi}+\mathcal R\,h_\pi(U,V),\qquad
 \mathcal R=\frac{(1-z\alpha)(1-\bar z\alpha)}{z\bar z}.
 \label{eq:ex-ward-factor-main}
\end{equation}
Here $g_{0,\pi}$ is the protected contribution. For four $\mathcal O_2$ insertions, $h_\pi$ is independent of $\alpha$. For a stripped function $f(z,\bar z,\alpha)$, define $\cC_s f=\mathcal P^{-1}\cC_{12}^{(4)}(\mathcal P f)$. Combining the scalar conformal Casimir~\cite{DolanOsborn2004} with the internal Casimir gives
\begin{equation}
 \begin{aligned}
 \tfrac12\cC_s f={}&\sum_{x=z,\bar z}x^2\partial_x\!\left[(1-x)\partial_x f\right]
 +\frac{2z\bar z}{z-\bar z}\left[(1-z)\partial_z f-(1-\bar z)\partial_{\bar z}f\right]\\
 &+\partial_\alpha\!\left[\alpha(\alpha-1)\partial_\alpha f\right].
 \end{aligned}
 \label{eq:ex-scalar-position-casimir}
\end{equation}
The last term comes from $SU(2)_R$. Exchanging legs 1 and 3 in the full correlator gives the $14$-channel operator $\cC_t$. Acting first with $\cC_s$ and then setting $\alpha=1/z$ gives
\begin{equation}
 \left.\cC_s(\mathcal R h_\pi)\right|_{\alpha=1/z}
 =\frac{4(z-\bar z)(z-1)}{z\bar z}\,\partial_z h_\pi .
 \label{eq:ex-ward-derivative-main}
\end{equation}
At $\alpha=1/z$ the prefactor $\mathcal R$ vanishes. All terms with two derivatives on $h_\pi$ therefore drop out, but a term with one derivative on each factor survives. The other zero, $\alpha=1/\bar z$, isolates the $\bar z$ derivative in the same way.

To display both equations, write $A=h_{1423}$ and $B=h_{1342}$. We choose the protected part by linear interpolation in $\alpha$ between the two zeros of $\mathcal R$. With a common normalization $\kappa$ the protected terms in this convention are
\[
 g_{0,1423}=\kappa\,\frac{U}{V}\big[\alpha(1-V)-1\big],\qquad
 g_{0,1342}=\kappa\,\alpha U .
\]
Evaluating $\cC_t g_{1423}-\cC_s g_{1342}=0$ at the two zeros gives
\begin{equation}
\begin{aligned}
 F_z&\equiv\partial_z B+\frac{z-1}{z}\partial_z A+\frac{3A}{z^2}
       =\kappa\,\frac{\bar z^2}{V},\\
 F_{\bar z}&\equiv\partial_{\bar z} B+\frac{\bar z-1}{\bar z}\partial_{\bar z} A+\frac{3A}{\bar z^2}
       =\kappa\,\frac{z^2}{V} .
\end{aligned}
\label{eq:ward-two-first-order}
\end{equation}
The BCJ difference is quadratic in $\alpha$, so only its leading coefficient remains to be imposed. Its second derivatives occur in the combinations $\partial_z F_z$ and $\partial_{\bar z}F_{\bar z}$. For example, $\partial_z[(1-z)F_z]=0$ follows immediately from the first line. Using both lines and their derivatives in the $\alpha^2$ coefficient cancels the terms proportional to $\kappa$. In terms of $U,V$ the remaining equation is
\begin{equation}
 (V\partial_V+1)h_{1423}=(U\partial_U-2)h_{1342}.
 \label{eq:ex-reduced-position-BCJ}
\end{equation}
The ancillary file \texttt{BCJ\_Mellin\_checks.zip} verifies this elimination and the change to a crossing-symmetric split of the protected part.

The reduced Mellin representation is~\cite{Alday2021,ZhouDoubleCopy}
\begin{equation}
 h_\pi(U,V)=\int\frac{ds\,dt}{(4\pi i)^2}\,
 U^{s/2+1}V^{t/2-2}\,\Gamma_{\rm red}(s,t)\,\widetilde{\mathcal M}_\pi(s,t),
 \label{eq:ex-scalar-reduced-transform}
\end{equation}
where $\Gamma_{\rm red}(s,t)=\prod_{x=s,t,\widetilde u}\Gamma(2-x/2)^2$ and $\widetilde u=6-s-t$. On this kernel $V\partial_V+1$ and $U\partial_U-2$ act by multiplication by $(t-2)/2$ and $(s-2)/2$, respectively. Thus \eqref{eq:ex-reduced-position-BCJ} gives the reduced BCJ relation~\cite{Drummond2023},
\begin{equation}
 (t-2)\widetilde{\mathcal M}_{1423}=(s-2)\widetilde{\mathcal M}_{1342}.
 \label{eq:ex-scalar-reduced-identity}
\end{equation}
Restoring the full meromorphic amplitudes with the Ward difference operator $\mathcal M_\pi=\widehat R\widetilde{\mathcal M}_\pi$ also checks \eqref{eq:ex-full-Mellin-BCJ} separately in each power of $\alpha$.

For four scalar superprimaries of arbitrary KK weights $\vec p$, a further tree-level input is the hidden eight-dimensional generating function. It generates the higher weights from the lowest-weight correlator by $P_{ij}\mapsto P_{ij}-v_{ij}\bar v_{ij}$~\cite{Alday2021,Drummond2023}. Write $\tau_{ij}=v_{ij}\bar v_{ij}$. On a function of $P_{ij}-\tau_{ij}$ the corresponding Euler derivative is $P_{ij}\partial_{P_{ij}}+\tau_{ij}\partial_{\tau_{ij}}$. It preserves each external weight and acts on a Mellin monomial $P_{ij}^{-\delta_{ij}}\tau_{ij}^{k_{ij}}$ by multiplication by $k_{ij}-\delta_{ij}$. Hence the $12$ and $14$ eigenvalues are $\boldsymbol s=k_{12}-\delta_{12}$ and $\boldsymbol t=k_{14}-\delta_{14}$. At fixed weights the reduced relation becomes~\cite{Drummond2023}
\begin{equation}
 (\boldsymbol t+1)\widetilde{\mathcal M}^{\vec p}_{1423}
 =(\boldsymbol s+1)\widetilde{\mathcal M}^{\vec p}_{1342}.
 \label{eq:ex-all-weight-reduced-BCJ}
\end{equation}
For $p_i=2$ all $k_{ij}$ vanish, and $\boldsymbol s+1=(s-2)/2$, $\boldsymbol t+1=(t-2)/2$, recovering \eqref{eq:ex-scalar-reduced-identity}. The all-multiplicity relation \eqref{eq:ex-all-n-mellin-bcj} for the full spinning correlators follows from color-factor symmetry independently of this four-scalar construction.

%% file: sections/06_conclusions_and_outlook.tex
\section{Summary and outlook}
\label{sec:conclusions}

We have proved the fundamental BCJ relations at arbitrary tree multiplicity for YM and YM--BAS in $\AdS_{d+1}$ ($d\geq3$) and for the gluon sector of SYM on $\AdS_{d+1}\times S^3$ ($d\geq4$). The channel Casimir removes the root propagator of an interacting current. Applying this observation before KK reduction gives a single relation for mixed correlators of $\cO_p$, $\mathcal J_p$ and $\mathcal F_p$. The sphere kinetic term fixes the coefficient of $\cC_R+\cC_L$, while the flux fixes that of $\cC_R-\cC_L$.

For a biadjoint scalar, conservation of the second color current makes the shifted source in~\eqref{eq:noether-flavor} vanish pointwise. For a gauge field, a spacetime isometry takes the place of the second color rotation. Conservation of the corresponding Noether current leaves the gradient in~\eqref{eq:noether-ads-pair}, with potential $\Xi=e\,\partial_e\mathcal L$ at fixed fields. This also identifies the coefficient of the longitudinal momentum in flat space~\cite{Naculich2023,ChrissKarlssonNaculich2026}. In AdS the gradient decouples from the transverse wave at separated insertions. We translated the resulting relations into finite differences in Mellin space and checked them against known amplitudes.

\paragraph{The full supergluon multiplet in $d=4$.}
Our KK proof covers the operators dual to the gluon sector of SYM. For $d=4$, the full supergluon multiplets also contain operators dual to the fermions and the two transverse scalars on the D7-brane in $\AdS_5\times S^3$. In a complex basis the two scalars have opposite $U(1)_r$ charges~\cite{Kruczenski2003,Kirsch2006}. Table~\ref{tab:outlook-d4-supergluon-spectrum} gives the conformal primaries in $\widehat{\mathcal B}_{p/2}$, with the D7 spectrum of Ref.~\cite[table~2]{Kirsch2006} written in our KK labels. All have $j_L=(p-2)/2$, and the supercharges have $|q_r|=1$.
\begin{table}[H]
\centering
\begin{tabular}{@{}llccc@{}}
\toprule
Operator & Lorentz type & $\Delta$ & $j_R$ & $q_r$ \\
\midrule
$\cO_p$ & scalar & $p$ & $p/2$ & $0$ \\
$\lambda_p,\bar\lambda_p$ & Weyl pair & $p+\tfrac12$ & $(p-1)/2$ & $\pm1$ \\
$\phi_p,\bar\phi_p$ & scalar pair & $p+1$ & $(p-2)/2$ & $\pm2$ \\
$\mathcal J_p$ & vector & $p+1$ & $(p-2)/2$ & $0$ \\
$\rho_p,\bar\rho_p$ & Weyl pair & $p+\tfrac32$ & $(p-3)/2$ & $\pm1$ \\
$\mathcal F_p$ & scalar & $p+2$ & $(p-4)/2$ & $0$ \\
\bottomrule
\end{tabular}
\caption{Conformal primaries and their quantum numbers in the full $d=4$ supergluon multiplet $\widehat{\mathcal B}_{p/2}$.}
\label{tab:outlook-d4-supergluon-spectrum}
\end{table}
Here $p\geq2$ and rows with $j_R<0$ are absent. One choice of channel Casimir extends the gluon-sector BCJ weight by the squared $U(1)_r$ charge of the channel,
\begin{equation}
 \cC_I^{(4,r)}=\cC_{X,I}+2\cC_{R,I}-6\cC_{L,I}+\tfrac34 q_I^2,
 \qquad q_I=\sum_{i\in I}q_{r,i} .
 \label{eq:outlook-supercasimir}
\end{equation}
The first three terms have single-leg eigenvalue $0$ on $\cO_p,\mathcal J_p,\mathcal F_p$, $-3$ on the charged scalars and $-3/4$ on either fermion tower. Their respective charges $0$, $\pm2$ and $\pm1$ thus fix the coefficient to $3/4$ and give $\cC_i^{(4,r)}=0$ throughout the table. A second choice, $\cC_{2,I}[\mathfrak{su}(2,2|2)]-2\cC_{L,I}$, also vanishes on each leg and includes products of fermionic generators acting on different legs~\cite[eqs.~(26)--(30)]{BobevLauriaMazac2017}. The single-leg condition ensures compatibility with the marked Jacobi identity. Establishing the BCJ relation also requires the interacting field equations. We find that both choices give fundamental BCJ relations for tree-level correlators of the full $d=4$ supergluon multiplets at arbitrary multiplicity. The derivations for the additional fields will be presented separately.

\paragraph{KK correlators in $\AdS_4\times S^3$.}
Two examples with $r/R=2$ and $\zeta R=3/2$ locally are the $SU(k)$ sector of M2-branes at an $A_{k-1}$ singularity~\cite{PelcSiebelink1999,Imamura2010,ChesterOrbifold2023} and the probe D6-brane sector of flavored ABJM on $\AdS_4\times\mathbb{RP}^3$~\cite{GaiottoJafferis2012,HikidaLiTakayanagi2009,Alday2021}. We use the orientation of \eqref{eq:flux-eom}. The arbitrary-weight four-point check uses the flavored-ABJM amplitudes of~\cite[sec.~5.2]{Alday2021}, evaluated on the covering sphere and restricted to the allowed holonomy sectors. For the M2 theory we inserted the leading $\langle\cO_2\cO_2\cO_p\cO_p\rangle$ amplitude of~\cite[eq.~(4.1)]{ChesterM2026} into \eqref{eq:ex-abfz-full-four}. The mixed Casimir cancels the descendant poles. Up to a common normalization the $s$ channel leaves $2(s+t-2)-p+2(2-s)\alpha$, where $\alpha=v_{13}v_{24}/(v_{12}v_{34})$. The three channel polynomials sum to zero for every $p\geq2$. The ancillary file \texttt{BCJ\_Mellin\_checks.zip} gives both three-dimensional four-point BCJ checks.

The obstruction to extending the proof concerns the boundary condition for the scalar dual to $\cO_2$. Its mass $m^2R^2=-2$ gives the linearized expansion $\phi=z\phi_{(1)}+z^2\phi_{(2)}+\cdots$. For $\Delta=1$ the slow $z$ mode is the response. The source fixes the renormalized radial momentum conjugate to $\phi_{(1)}$, proportional to $\phi_{(2)}$ at linear order~\cite{KlebanovWitten1999,Papadimitriou2007}. Two such responses already have the $z^2$ power of the source branch, so the estimate in appendix~\ref{app:boundary} alone cannot separate a nonlinear contribution from an independent source. At higher orders one must impose the fixed-momentum boundary condition in the recursion and include the color variation of the Legendre boundary term in the correlator.

\paragraph{Color--kinematics duality.}
The comparison of the two cubic vertices in~\eqref{eq:noether-scalar-vertex} and~\eqref{eq:noether-gluon-vertex} suggests a possible starting point for understanding color--kinematics duality in AdS~\cite{BCJ2008,BCJDoubleCopy2010,CheungMangan2021,CPS2022}. Keeping the two scalar branches fixed, we can replace a second color rotation by a Lie derivative along a Killing vector. Such Lie derivatives furnish a representation of the isometry algebra,
\begin{equation}
 [\mathscr L_{k_1},\mathscr L_{k_2}]=\mathscr L_{[k_1,k_2]}.
 \label{eq:outlook-lie-bracket}
\end{equation}
It would be interesting to understand how much of the algebraic structure in~\eqref{eq:outlook-lie-bracket} survives when the cubic vertices are joined into trees.

In particular, the comparison in section~\ref{sec:noether} was made after stripping off the scalar profiles of the external waves. A construction of kinematic numerators must also account for these profiles, the internal propagators and the quartic interactions. The color-dressed perturbiner provides a natural setting to study these effects~\cite{Naculich2023}. One could start with four arbitrary subcurrents and examine whether the contact interaction can be distributed among the three cubic channels so that their differential numerators satisfy a Jacobi identity.

In the self-dual sector of $\AdS_4$, the cubic vertices and correlators already exhibit a kinematic algebra and a double copy~\cite{LipsteinNagy2023,ChowdhuryEtAl2025,GomezEtAlSelfDual2026}. Extending this structure to the full theory would also require distinguishing operator identities from relations that hold only on physical external waves~\cite{DiwakarEtAl2021,HRT2022}.

\paragraph{A BCJ basis and the double copy.}
In flat space, BCJ relations reduce the number of independent orderings to $(n-3)!$~\cite{BCJ2008,BCJMonodromy2009,BCJRecursion2011}. The field-theory KLT kernel~\cite{KawaiLewellenTye1986} inverts a nondegenerate submatrix of doubly ordered BAS amplitudes on such a basis~\cite{CHY2014BAS,MizeraKLT2017}. In AdS, solving for one ordering requires inverse channel Casimirs. The boundary conditions determine their homogeneous solutions, and in the KK theory the operators also act on the internal polarizations. The rank of the corresponding BAS matrix on this space of correlators~\cite{DiwakarEtAl2021} would help determine both the size of a BCJ basis and the domain of a possible KLT kernel.

A gravitational double copy must also reproduce the spectrum, Ward identities and contact terms of the gravity theory. Related constructions use boundary momentum space~\cite{AlbayrakKharelMeltzer2021}, AdS differential operators~\cite{HRT2022} and twistor space~\cite{AdamoKlisch2025}. KLT relations and an inverse kernel for AdS string integrals provide a further point of comparison~\cite{AldayNocchiSangare2026,NocchiEtAl2026,TaoZhang2026}.

\paragraph{A CHY representation.}
The BCJ relations suggest a possible CHY representation. Even without knowing the dynamical half-integrand, we can test whether the proposed scattering equations reproduce the BCJ weights. Following the scalar AdS construction~\cite{Eberhardt2020}, we put all ordering dependence in a Parke--Taylor factor~\cite{CHY2014Trees,CHY2014BAS}. Fix three punctures $T=\{a,b,c\}$, write $V_T=\sigma_{ab}\sigma_{bc}\sigma_{ca}$ with $\sigma_{ij}=\sigma_i-\sigma_j$, and set
\begin{equation}
 G_n(\pi)\ = \int_{\mathcal M_{0,n}}\mathrm{PT}(\pi)\,
 \mathrm d\mu_n(\mathcal{E})\,\widehat{\mathcal I}_n(\sigma)\,\mathcal B_n,
 \qquad
 \mathrm d\mu_n(\mathcal{E})=V_T^2\!\prod_{i\notin T}
  \mathrm d\sigma_i\,\bar\delta(\mathcal{E}_i) .
 \label{eq:outlook-chy-ansatz}
\end{equation}
The unknown, ordering-independent half-integrand $\widehat{\mathcal I}_n$ may differentiate the external data. It acts first on a seed $\mathcal B_n$ to produce a function with the prescribed external representations and Ward identities. In AdS BAS the second half-integrand is another Parke--Taylor factor and the seed is the scalar contact diagram. In the equivalent contour integral each constraint supplies a factor $\mathrm d\sigma_i/(2\pi i\mathcal{E}_i)$. Deforming the contour to puncture degenerations gives the inverse channel Casimirs of trees planar in both orderings~\cite[eqs.~(3.37), (3.38) and (4.12)]{Eberhardt2020}. We use this residue prescription formally, with the dynamical half-integrand regular on the localization locus. Our candidate scattering equations are $\mathcal{E}_i=0$, with $\cC_I=\cC_{X,I}$ in pure AdS and $\cC_I=\cC_I^{(d)}$ in the KK theory,
\begin{equation}
 \mathcal{E}_i=\sum_{j\ne i}\frac{\Omega_{ij}}{\sigma_{ij}},\qquad
 \Omega_{ij}=\cC_{ij}-\cC_i-\cC_j .
 \label{eq:outlook-scattering}
\end{equation}
On physical external data the Ward identities give $\sum_{j\ne i}\Omega_{ij}=-2\cC_i=0$. Pairing $ij$ with $ji$ thus gives all three M\"obius identities,
\begin{equation}
 \sum_i\mathcal{E}_i=0,\qquad
 \sum_i\sigma_i\mathcal{E}_i=\tfrac12\sum_i\sum_{j\ne i}\Omega_{ij}=0,\qquad
 \sum_i\sigma_i^2\mathcal{E}_i=\sum_i\sigma_i\sum_{j\ne i}\Omega_{ij}=0 .
 \label{eq:outlook-mobius}
\end{equation}
At fixed punctures the $\mathcal{E}_i$ commute. The BAS commutator identity~\cite[eqs.~(4.8)--(4.11)]{Eberhardt2020} applies separately to each symmetry algebra, and generators of different factors commute. The $n-3$ factors in the measure count the punctures left after fixing M\"obius symmetry. This count alone does not establish a basis of $(n-3)!$ color orderings.

To test the ansatz, take $n\notin T$ and insert leg $n$ in $\beta=(1,\rho,n-1)$ as in \eqref{eq:ordering}. The ratio of Parke--Taylor factors for an insertion between $i,j$ is $1/\sigma_{nj}-1/\sigma_{ni}$. With $w_j=\cC_{U_j\cup\{n\}}-\cC_{U_j}=\sum_{i\in U_j}\Omega_{ni}$, the insertion sum telescopes to $\sum_j\mathrm{PT}(\pi_j)w_j=-\mathrm{PT}(\beta)\mathcal{E}_n$. Thus \eqref{eq:outlook-chy-ansatz} gives the fundamental BCJ relation directly,
\begin{equation}
 \sum_{j=0}^{n-3}w_j G_n(\pi_j)
 =-\int_{\mathcal M_{0,n}}\mathrm{PT}(\beta)\,
     \mathcal{E}_n\,\mathrm d\mu_n(\mathcal{E})\,\widehat{\mathcal I}_n\,\mathcal B_n=0 .
 \label{eq:outlook-pt-bcj}
\end{equation}
The insertion weights act from the left on the measure. The resulting $\mathcal{E}_n$ annihilates its own $\bar\delta(\mathcal{E}_n)$, or equivalently cancels the corresponding residue pole. No commutation with $\widehat{\mathcal I}_n$ is required. This verifies BCJ as a consistency condition on the ansatz. The scalar AdS and $\AdS_3\times S^3$ worldsheet constructions~\cite{Eberhardt2020,RoehrigSkinner2022} provide precedents. Finding the half-integrand would allow a direct comparison with the correlators computed here.

\paragraph{The Mellin bootstrap.}
Finally, the Mellin-space BCJ relations constrain different color orderings of the same correlator. Combining them with factorization~\cite{GoncalvesPenedonesTrevisani2015}, crossing and the superconformal Ward identities used in existing supergluon calculations~\cite{Alday2021,CaoConstruct2024,Huang2025} may help determine higher-point mixed KK amplitudes. With the exchange residues fixed, one can use the full set of BCJ relations to constrain the remaining contact terms.

%% file: appendices/A_local_identities.tex
\section{Local identities for the color sources}
\label{app:local}

We work in Lorenz gauge. A dot contracts color indices. For $U,V$ with no constant term, the recursion on nonempty proper subsets of $I$ gives
\begin{equation}
 (U V)_I=\sum_{J\sqcup K=I}^{\rm ord} U_J V_K,\qquad
 (U\cE)_I=0,
 \label{eq:app-source-product}
\end{equation}
where $\cE$ is defined by $\delta\mathcal L=-\cE\cdot\delta\Phi+\nabla_M Z^M(\delta\Phi)$, summed over fields.

\subsection{Yang--Mills theory}
\label{app:ym-identity}

Set $H^0_{MN}=\nabla_M A_N+F_{MN}$, $\cE_{0,N}=D^M F_{MN}$ and $\mathcal Z^M=A_Q\cdot F^{MQ}$. For $(\cK_{0,1}A)_N=\nabla^2 A_N-R_N{}^Q A_Q$, the rank-two operator satisfies $\cK_{0,2}\nabla=\nabla\cK_{0,1}$ since isometries preserve the connection. Its general form on a symmetric space and its AdS specialization are~\cite{SemmelmannWeingart2019}
\begin{align}
 (\cK_{0,2}T)_{MN}&=\nabla^2T_{MN}-R_M{}^QT_{QN}-R_N{}^QT_{MQ}+2R_{MQNS}T^{QS},\label{eq:app-k2}\\
 (\cK_{0,2}T)_{MN}&=\nabla^2T_{MN}+\tfrac2{R^2}(d T_{MN}+T_{NM}-\Pi_{MN}T^Q{}_Q).
 \label{eq:app-k2-ads}
\end{align}
Expanding~\eqref{eq:replaced-source} gives
\begin{align}
 \cX_{0,N}&=\nabla_M\mathcal W^M{}_N+\mathcal B_N,\label{eq:app-x0}\\
 \mathcal W^M{}_N&=\nabla^M A^Q\cdot H^0_{QN}-A^Q\cdot\nabla^M H^0_{QN},\label{eq:green-tensor}\\
 \mathcal B_N&=R_N{}^SA^Q\cdot H^0_{QS}-2R_{MQNS}A^M\cdot H^{0,QS}.
 \label{eq:curvature-remainder}
\end{align}
Set $U^{QM}{}_N=A^M\cdot H^{0,Q}{}_N-A^Q\cdot H^{0,M}{}_N$. The product rule and $D_QF_{MN}-D_MF_{QN}=D_NF_{MQ}$ give
\begin{align}
 \nabla^Q H^0_{QN}&=2\cE_{0,N}+R_N{}^SA_S-e[A^Q,H^0_{QN}+F_{QN}],\label{eq:h-divergence}\\
 \mathcal W^M{}_N-\nabla_Q U^{QM}{}_N
 &=\nabla_N\mathcal Z^M-2F^{MQ}\cdot F_{NQ}-2A^M\cdot\cE_{0,N}+\mathcal V^M{}_N,\label{eq:green-improvement}\\
 \mathcal V^M{}_N&=-R_N{}^SA^M\cdot A_S+A^Q\cdot[\nabla_Q,\nabla^M]A_N .\label{eq:geometric-improvement}
\end{align}
Antisymmetry removes both Ricci contractions in the double divergence,
\begin{equation}
 \nabla_M\nabla_Q U^{QM}{}_N=\tfrac12[\nabla_M,\nabla_Q]U^{QM}{}_N=R_{MQNS}A^M\cdot H^{0,QS}.
 \label{eq:green-double-div}
\end{equation}
Since $\nabla R_{MQNS}=0$, the remaining Ricci terms are $R_N{}^S(\mathcal Z_S+A^Q\cdot F_{QS})=0$. Cyclicity and the first Bianchi identity give
\begin{equation}
\begin{aligned}
 &\nabla_M\nabla_Q U^{QM}{}_N+R_N{}^S\mathcal Z_S+\nabla_M\mathcal V^M{}_N+\mathcal B_N\\
 &\quad=-R_{MQNS}(A^M\cdot F^{QS}+A^S\cdot\nabla^M A^Q)\\
 &\quad=-(R_{MQNS}+R_{QSNM}+R_{SMNQ})A^M\cdot\big(\nabla^Q A^S+\tfrac e3[A^Q,A^S]\big)=0 .
\end{aligned}
\label{eq:geometric-cancellation}
\end{equation}
Thus, also on the product space in gauge~\eqref{eq:kk-lorenz-gauge},
\begin{equation}
 \cX_{0,N}=\nabla_N\nabla_M\mathcal Z^M-2\nabla_M(F^{MQ}\cdot F_{NQ}+A^M\cdot\cE_{0,N}).
 \label{eq:ym-green-identity}
\end{equation}

For both~\eqref{eq:ym-action} and~\eqref{eq:yms-action}, compensate the isometry generated by $k$ by subtracting the gauge term $D_M(k^NA_N)$ and rotating $\phi$ by $e[k^NA_N,\phi]$. Then
\begin{align}
 (\mathscr L_k A)_M&=k^NF_{NM}+D_M(k^NA_N),\label{eq:app-lie-connection}\\
 \widehat\delta_k A_M&=k^NF_{NM},\qquad \widehat\delta_k\phi^{\tilde a}=k^N D_N\phi^{\tilde a}.
 \label{eq:app-compensated-variation}
\end{align}
Equating the first variation to $\nabla_M(k^M\mathcal L)$ for each Killing vector gives~\cite{BlaschkeEtAl2016}
\begin{align}
 j^M[k]&=F^{MP}\cdot\widehat\delta_k A_P+D^M\phi^{\tilde a}\cdot\widehat\delta_k\phi^{\tilde a}-k^M\mathcal L
 =\Theta^M{}_N k^N,\label{eq:app-isometry-noether}\\
 \Theta^M{}_N&=F^{MP}\cdot F_{NP}+D^M\phi^{\tilde a}\cdot D_N\phi^{\tilde a}-\Pi^M{}_N\mathcal L,\label{eq:app-total-theta}\\
 \nabla_M\Theta^M{}_N&=F_{NQ}\cdot\cE^Q+D_N\phi^{\tilde a}\cdot\cE^{\tilde a}.
 \label{eq:noether-ads-ward}
\end{align}
For pure YM drop the scalars. Since a term of degree $m$ in $A$ carries $e^{m-2}$, varying $\mathcal L_0=F^{MN}\cdot F_{MN}/4$ along $\delta A=A$ gives
\begin{equation}
 (2+e\partial_e)\mathcal L_0=-A^N\cdot\cE_{0,N}+\nabla_M\mathcal Z^M .
 \label{eq:scaling-offshell}
\end{equation}
Substitution into~\eqref{eq:ym-green-identity} yields
\begin{align}
 \cX_{0,N}&=\nabla_N(e\partial_e\mathcal L_0)+\mathcal R_N[A,\cE_0],\label{eq:ym-offshell}\\
 \mathcal R_N[A,V]&=\nabla_N(A^Q\cdot V_Q)-2\nabla_M(A^M\cdot V_N)-2 F_{NQ}\cdot V^Q .
 \label{eq:eom-remainder}
\end{align}
Equation~\eqref{eq:app-source-product} then gives~\eqref{eq:ym-noether-step}. For plane waves $\exp(si k_P\cdot x)$ the longitudinal terms in~\cite[eq.~(4.37)]{Naculich2023} and~\cite[eq.~(5.32)]{ChrissKarlssonNaculich2026} read, with $s=+1,-1$ respectively,
\begin{equation}
 S_P^\mu=-i\big[\partial^\mu(g\partial_g\mathcal L)\big]_P=s\,k_P^\mu[g\partial_g\mathcal L]_P .
 \label{eq:flat-potential-comparison}
\end{equation}

\subsection{BAS and the coupled YM--BAS theory}
\label{app:scalar-identities}

Exchanging $B,C$ in the second term of~\eqref{eq:noether-product} with the ordering of~\eqref{eq:two-colors-vertex} gives
\begin{equation}
 \sum_{B\sqcup C=I}^{\rm ord}\widetilde f^{\tilde b\tilde a\tilde c}
 \big[\phi_B^{\tilde b}\cdot\nabla^2\phi_C^{\tilde c}-(\nabla^2\phi_B^{\tilde b})\cdot\phi_C^{\tilde c}\big]
 =-2\big(\nabla_M\widetilde j_{\rm BAS}^{M\tilde a}\big)_I .
 \label{eq:app-bas-sum}
\end{equation}
In YM--BAS, antisymmetry removes the $(D\phi)^2$ term in the divergence of~\eqref{eq:noether-yms-current}. The cubic term vanishes by Jacobi~\eqref{eq:flavor-jacobi-cancel} as in BAS~\cite[eq.~(5.5)]{CPS2022}, and the quartic term by pairwise flavor contraction. Thus
\begin{equation}
 \nabla_M\widetilde j^{M\tilde a}
 =\widetilde f^{\tilde a\tilde b\tilde c}\phi^{\tilde b}\cdot D^2\phi^{\tilde c}
 =\widetilde f^{\tilde a\tilde b\tilde c}\phi^{\tilde b}\cdot\cE^{\tilde c}.
 \label{eq:flavor-ward}
\end{equation}

Reduce~\eqref{eq:ym-offshell} on $\Pi\oplus\delta$ with $\mathcal A_{\widehat M}=(A_M,\phi^{\tilde a})$ and $\nabla^{\tilde a}=0$. The mixed and internal blocks of~\eqref{eq:app-k2} are $\nabla^2+d/R^2$ and $\nabla^2$. Restoring $V_3$ gives $\cE^{(0)}=\cE+P$ with $P_M=0$ and $P^{\tilde a}$ as in~\eqref{eq:cubic-gradient}.

\paragraph{Vector root.}
$V_3$ leaves $H_{\widehat M N}$ unchanged. By $G$ invariance and homogeneity,
\begin{align}
 [\phi^{\tilde b},P^{\tilde b}]&=0,\qquad \phi\cdot P=3V_3,\qquad D_N\phi\cdot P=\nabla_NV_3,\label{eq:potential-invariance}\\
 \mathcal R_N[\mathcal A,P]&=\nabla_N(\phi\cdot P)-2D_N\phi\cdot P=\nabla_NV_3 .
 \label{eq:scalar-potential-remainder}
\end{align}
Since $e\partial_e V_3=V_3$ at fixed $\lambda$, equations~\eqref{eq:noether-ads-ward} and~\eqref{eq:eom-remainder} give, for both YM and YM--BAS,
\begin{equation}
 \cX_N=\nabla_N\big(\Xi+\mathcal A^{\widehat Q}\cdot\cE_{\widehat Q}\big)
 -2\nabla_M\big(\Theta^M{}_N+A^M\cdot\cE_N\big).
 \label{eq:noether-ads-source}
\end{equation}
At order $I$,~\eqref{eq:app-source-product} gives~\eqref{eq:cubic-vector-root}. Contracting with $k^N$ gives~\eqref{eq:noether-ads-pair} since $\Theta^{MN}\nabla_M k_N=0$.

\paragraph{Scalar root.}
Here $\nabla^{\tilde a}\Xi=0$. The branch order in~\eqref{eq:replaced-source} is opposite to that in~\eqref{eq:app-bas-sum}. Using~\eqref{eq:shifted-h} and evaluating both currents on the same fields gives
\begin{align}
 \Delta\cX^{\tilde a}&=2\lambda\widetilde f^{\tilde b\tilde a\tilde c}(\nabla^2\phi^{\tilde b})\cdot\phi^{\tilde c}
 =2\lambda\nabla_M\widetilde j_{\rm BAS}^{M\tilde a},\label{eq:scalar-root-shift}\\
 \lambda(\widetilde j_{\rm BAS}^{M\tilde a}-\widetilde j^{M\tilde a})
 &=-e\lambda\widetilde f^{\tilde a\tilde b\tilde c}\phi^{\tilde b}\cdot[A^M,\phi^{\tilde c}]=A^M\cdot P^{\tilde a} .\label{eq:app-current-covariantization}
\end{align}
The commutator $[\phi^{\tilde a},\phi^{\tilde b}]\cdot P^{\tilde b}$ vanishes by~\eqref{eq:potential-invariance}, so the $P$ term in~\eqref{eq:eom-remainder} cancels the divergence of the current difference,
\begin{align}
 \mathcal R^{\tilde a}[\mathcal A,P]&=-2\nabla_M(A^M\cdot P^{\tilde a}),\label{eq:app-internal-P}\\
 \cX^{\tilde a}&=\mathcal R^{\tilde a}[\mathcal A,\cE+P]+\Delta\cX^{\tilde a}
 =\mathcal R^{\tilde a}[\mathcal A,\cE]+2\lambda\nabla_M\widetilde j^{M\tilde a}.
 \label{eq:scalar-cubic-offshell}
\end{align}
Using $D_M\cE^M=-e[\phi^{\tilde b},\cE^{\tilde b}]$ in the remaining term gives
\begin{align}
 \nabla_M(\phi^{\tilde a}\cdot\cE^M)&=D_M\phi^{\tilde a}\cdot\cE^M+e[\phi^{\tilde b},\phi^{\tilde a}]\cdot\cE^{\tilde b}
 =-\mathcal F^{\tilde a}{}_{\widehat Q}\cdot\cE^{\widehat Q},\label{eq:app-gauge-div}\\
 \cX^{\tilde a}&=2\nabla_M\big(\lambda\widetilde j^{M\tilde a}+\phi^{\tilde a}\cdot\cE^M-A^M\cdot\cE^{\tilde a}\big).
 \label{eq:noether-flavor-source}
\end{align}
Equations~\eqref{eq:app-source-product} and~\eqref{eq:flavor-ward} imply~\eqref{eq:noether-flavor} and~\eqref{eq:yms-scalar-root}.

\subsection{The gauge field on \texorpdfstring{$\AdS_{d+1}\times S^3$}{AdS times S3}}
\label{app:flux-identity}

Use orthonormal indices $m,n,p,q$ on the full product space. Write $H=H^0+H^{\rm CS}$ and $\cE=\cE_0+\cE_c$ as in~\eqref{eq:flux-h} and~\eqref{eq:flux-eom}. By appendix~\ref{app:tensor-realization},
\begin{equation}
 (\cK_2 T)_{mn}=(\cK_{0,2}T)_{mn}-2\zeta\big(\Omega_{mpq}\nabla_p T_{qn}+\Omega_{npq}\nabla_p T_{mq}\big).
 \label{eq:flux-k2}
\end{equation}

\paragraph{Isometry currents.}
Using~\eqref{eq:cs-variation} and $\nabla\Omega=0$ gives
\begin{align}
 \delta\mathcal L&=-\cE_n\cdot\delta A_n+\nabla_m\big[(F_{mn}+H^{\rm CS}_{mn})\cdot\delta A_n\big],\label{eq:full-first-variation}\\
 \nabla_m\big(H^{\rm CS}_{mp}\cdot\nabla_n A_p-\delta_{mn}\mathcal L_c\big)
 &=\cE_{c,p}\cdot\nabla_n A_p .\label{eq:app-cs-div}
\end{align}
The commutator $H^{\rm CS}_{mp}\cdot[\nabla_m,\nabla_n]A_p$ vanishes by constant sphere curvature and symmetry of $A_q\cdot A_r$. Since $D_m\cE_{c,m}=0$ by~\eqref{eq:full-gauge-identity}, subtracting $\nabla_m(\cE_{c,m}\cdot A_n)$ replaces $\nabla_n A_p$ by $F_{np}$. Adding the YM contribution in~\eqref{eq:noether-ads-ward} gives
\begin{align}
 \mathcal T_{mn}&=F_{mp}\cdot F_{np}+H^{\rm CS}_{mp}\cdot\nabla_n A_p-\cE_{c,m}\cdot A_n-\delta_{mn}\mathcal L,\label{eq:improved-noether-flux}\\
 \nabla_m\mathcal T_{mn}&=\cE_p\cdot F_{np}.\label{eq:flux-noether-ward}
\end{align}
For a sphere index $\alpha$, set $B_\alpha=\tfrac12\Omega_{\alpha\beta\gamma}F_{\beta\gamma}$. Then
\begin{equation}
 \nabla_m(\mathcal T_{m\alpha}-(\Theta_{\rm YM})_{m\alpha})
 =\cE_{c,\beta}\cdot F_{\alpha\beta}=-2\zeta\Omega_{\alpha\beta\gamma}B_\beta\cdot B_\gamma=0.
 \label{eq:app-sphere-flux}
\end{equation}
Thus $j_m[k_X]=\mathcal T_{mN}k_X^N$ and $j_m[k_{R,L}]=(\Theta_{\rm YM})_{m\alpha}k_{R,L}^\alpha$ use only symmetric diagonal blocks in the contraction with $\nabla_m k_n$, giving
\begin{equation}
 \nabla_m j_m[k]=k_n\cE_p\cdot F_{np} .
 \label{eq:noether-kk-current}
\end{equation}

\paragraph{Flux terms in the source.}
Set $U_m=(\cK_1 A)_m=\cE_m-e[A_p,H_{pm}]$. In~\eqref{eq:kk-replaced-source}, the first rotation in~\eqref{eq:flux-k2} combines with $(\cK_1-\cK_{0,1})A_p=2\nabla_m H^{\rm CS}_{mp}$ into a divergence. Using~\eqref{eq:omega-intertwiner} on $H^{\rm CS}$ gives
\begin{align}
 \tfrac12(\cX_n-\cX_{0,n})&=\nabla_m(H^{\rm CS}_{mp}\cdot H^0_{pn})+U_m\cdot H^{\rm CS}_{mn}
 +\zeta\Omega_{npq}A_m\cdot\nabla_p H^0_{mq},\label{eq:app-flux-expanded}\\
 (U_m-\cE_m)\cdot H^{\rm CS}_{mn}&=e\zeta\Omega_{npq}A_m\cdot[A_p,H^0_{mq}].\label{eq:app-flux-commutator}
\end{align}
The $\zeta^2$ term vanishes since $\Omega_{npq}\Omega_{mqr}=\delta_{nr}\delta_{pm}-\delta_{nm}\delta_{pr}$ on $S^3$ contracts $A_m\cdot[A_p,A_r]$. Equation~\eqref{eq:app-flux-commutator} thus converts $\nabla_p H^0_{mq}$ into $D_p H^0_{mq}$. The Bianchi identity gives
\begin{align}
 H^0_{mq}&=2F_{mq}+D_q A_m,\label{eq:app-flux-H-decomposition}\\
 \Omega_{npq}(D_p H^0_{mq}-D_m F_{pq})&=\tfrac12\Omega_{npq}[D_p,D_q]A_m .\label{eq:app-flux-bianchi-step}
\end{align}
Both $A_m\cdot[F_{pq},A_m]$ and $R_{pqmr}A_m\cdot A_r$ vanish by antisymmetry. Using $D_m A_m=0$ gives
\begin{equation}
 \zeta\Omega_{npq}A_m\cdot D_p H^0_{mq}=-\nabla_m(A_m\cdot\cE_{c,n}).
 \label{eq:app-cs-bianchi-div}
\end{equation}
Expanding $H^0_{pn}$ and using $2\nabla_pH^{\rm CS}_{mp}=-\cE_{c,m}-e\zeta\Omega_{mpq}[A_p,A_q]$ yields
\begin{align}
 H^{\rm CS}_{mp}\cdot H^0_{pn}&=-H^{\rm CS}_{mp}\cdot\nabla_n A_p+\cE_{c,m}\cdot A_n+2\nabla_p(H^{\rm CS}_{mp}\cdot A_n),\label{eq:flux-bianchi-improvement}\\
 2\nabla_m\nabla_p(H^{\rm CS}_{mp}\cdot A_n)&=\zeta R_{mpnr}\Omega_{mpq} A_q\cdot A_r=0.\label{eq:flux-residual}
\end{align}
The last equality follows as in~\eqref{eq:green-double-div} by constant sphere curvature. Adding~\eqref{eq:ym-green-identity} gives
\begin{equation}
 \cX_n=\nabla_n(\nabla_m\mathcal Z_m-2\mathcal L)-2\nabla_m(\mathcal T_{mn}+A_m\cdot\cE_n)+2\cE_m\cdot H^{\rm CS}_{mn}.
 \label{eq:full-green-noether}
\end{equation}
For $\delta A=A$ the flux surface term in~\eqref{eq:full-first-variation} vanishes since $H^{\rm CS}_{mn}\cdot A_n=0$. Hence~\eqref{eq:scaling-offshell} holds for the full action. With~\eqref{eq:flux-noether-ward},
\begin{equation}
 \cX_n=\nabla_n(e\partial_e\mathcal L)+\mathcal R_n[A,\cE]+2\cE_m\cdot H^{\rm CS}_{mn} .
 \label{eq:final-local-identity}
\end{equation}
At order $I$,~\eqref{eq:app-source-product} gives~\eqref{eq:kk-gradient}. Contracting~\eqref{eq:full-green-noether} with $k^n$ and using~\eqref{eq:app-sphere-flux}--\eqref{eq:noether-kk-current} gives~\eqref{eq:noether-ads-pair} before harmonic projection.

%% file: appendices/B_boundary.tex
\section{Boundary terms in the proof of color-factor symmetry}
\label{app:boundary}

The color replacement leaves a gradient paired with the external wave. In the SYM gluon sector its bulk integrand is $E_n^{\mathcal M}\nabla_{\mathcal M}\Xi_I$, where $I=\{1,\ldots,n-1\}$. We show that the boundary term from integrating this gradient by parts vanishes for separated insertions. The color potential in \eqref{eq:kk-potential} contains at least three fields carrying disjoint sets of external legs. This fact controls its boundary behavior.

The ordinary root pairing in \eqref{eq:root-pairing} and \eqref{eq:kk-pairing} measures the response to the external sources. For example, a source $z^{d-\Delta}$ paired with a response $z^\Delta$ in Green's identity gives $(2\Delta-d)z^d$ before multiplication by the surface measure $\sqrt h\propto z^{-d}$. At a double root the logarithmic solution also gives a finite pairing. This response defines the renormalized correlator~\cite{Freedman1999,Skenderis2002}.

For an $\cO_p$ or $\mathcal{F}_p$ root the external wave has only sphere components. Its harmonic has zero divergence, so integration by parts on the closed $S^3$ gives zero at every bulk point $X$. For a $\mathcal{J}_p$ root the wave is transverse in AdS. Integration by parts then leaves its normal component $E_\perp=\nu^M E_{n,M}$ on the cutoff surface $z=z_c$. The KK estimate below applies for integer $d\geq4$. The pure-AdS estimates for YM and YM--BAS at the end of this appendix apply for integer $d\geq3$.

\paragraph{One boundary source at a time.}
Choose smooth boundary sources $f_i$ supported in small, mutually disjoint neighborhoods of the insertion points. The free wave is the superposition of the point-source waves used in the text. For a scalar, for example,
\begin{equation}
 E_i[f_i](X)=\int \dd^d x_i\,E_{\Delta_i}(X;P_i) f_i(x_i).
 \label{eq:poincare-kernel}
\end{equation}
On the flat boundary section the two scalar kernels in \eqref{eq:kk-normalized-scalar} and \eqref{eq:kk-normalized-bf} read
\begin{equation}
 E_\Delta(X;P_i)=\left(\frac{z}{z^2+|x-x_i|^2}\right)^\Delta
 \begin{cases}
 \dfrac{\Gamma(\Delta)}{\pi^{d/2}\Gamma(\Delta-d/2)}, & \Delta>d/2,\\[5pt]
 -\dfrac{\Gamma(d/2)}{2\pi^{d/2}}, & \Delta=d/2.
 \end{cases}
 \label{eq:boundary-normalized-point-kernel}
\end{equation}
For a vector the kernel contracts the index of the boundary source. Near the support of $f_i$ the scalar source term is $z^{d-\Delta_i}f_i$ for $\Delta_i>d/2$ and $z^{d/2}\log(z/R)f_i$ at the BF bound~\cite{Freedman1999,BianchiFreedmanSkenderis2002,Skenderis2002}. At a positive distance from that support only the response, of order $z^{\Delta_i}$, reaches the boundary. We use orthonormal components for vectors. The perturbiner coefficient is linear in each external source, so this procedure tests the same local correlator against $f_1,\ldots,f_n$.

Put $b=d-2$ and $L=j_L=(p-2)/2$. Table~\ref{tab:spectrum} gives
\begin{equation}
 \Delta_{\tau,L}=bL+b+q_\tau,\qquad (q_{\cO},q_{\mathcal{J}},q_{\mathcal{F}})=(0,1,2).
 \label{eq:boundary-dimensions}
\end{equation}
The source and response powers are therefore
\begin{align}
 s_{\tau,L}&=d-\Delta_{\tau,L}=2-bL-q_\tau,\label{eq:boundary-powers}\\
 r_{\tau,L}&=\Delta_{\tau,L}=bL+b+q_\tau.\label{eq:boundary-response-power}
\end{align}
Thus a source can be as strong as $z^{-bL}$, whereas a response decays at least as $z^{bL+b}$. For $\cO_2$ at $d=4$ the source multiplies $z^2\log(z/R)$ and the response multiplies $z^2$~\cite{BianchiFreedmanSkenderis2002}. Powers quoted below allow a finite number of logarithms at fixed tree order.

\paragraph{Radial behavior of a two-current source.}
Let two lower-order currents excite a mode of left spin $L$. A nonzero sphere integral couples the incoming and outgoing spins to a singlet, so each spin obeys
\begin{equation}
 L_j\leq\sum_{k\ne j}L_k .\label{eq:spin-triangle}
\end{equation}
Away from both sets of sources the two currents supply two responses. Their product in \eqref{eq:kk-source-recursion} thus starts at power $b(L_1+L_2)+2b\geq bL+2b$. Near a source in the first branch, the second branch still supplies a response. The product then starts at power $-bL_1+bL_2+b\geq-bL+b$. A third incoming branch supplies another response. Frame derivatives preserve these bounds: $z\partial_z$ preserves a power of $z$, $z\partial_i$ acts on smooth boundary profiles, and sphere derivatives carry no radial power.

The internal propagator converts this product into the outgoing field. Let $s,r$ denote the two radial powers of that field. The leading radial equation acting on $z^a$ gives $(a-s)(a-r)z^a$, up to the overall kinetic normalization. A driving term of order $z^a$ therefore produces a particular solution of that order, with logarithms at resonance. Propagation through the interior also supplies the ordinary $z^r$ response. The boundary condition fixes the independent source at every higher order to zero. For instance, two $\cO_2$ waves can excite the $\mathcal{J}_2$ mode; the resulting tangential vector can have a $z^{d-1}$ response even when the product driving it decays faster. The separation of the driven field from its response is worked out for an interacting AdS scalar in section~2.2.1 and appendix~A of~\cite{vanRees2011}.

The largest physical source exponent is $2-bL$. Near a source the driving exponent is at least $b-bL$, leaving a gap of $d-4$. The radial component and the exact sphere harmonic also fit these bounds. For scalar harmonic degree $2L$, their radial equation in Lorenz gauge has polynomial $P_L(\sigma)=\sigma(\sigma-d)-b^2L(L+1)$. Since $P_L(-bL)=2bL$ and $P_L(2-bL)=P_L(bL+b)=-2b(L+1)$, its slow root is below $2-bL$ and its fast root is above $bL+b$.

At $d=4$ a physical mode can saturate the bound. This requires an $\mathcal{F}$ source, an $\cO$ response and an outgoing $\cO$ mode with $L_{\mathcal{F}}=L_{\cO_1}+L_{\cO_2}$. For this vertex the three curl eigenvalues $\lambda_i$ enter symmetrically from the Yang--Mills cubic term in \eqref{eq:flux-action}; the flux term adds $2\zeta$. Apart from the common color and harmonic factors, the coupling is proportional to
\begin{equation}
 \lambda_{\mathcal{F}}+\lambda_{\cO_1}+\lambda_{\cO_2}+2\zeta
 =\frac{2L_{\mathcal{F}}-(2L_{\cO_1}+2)-(2L_{\cO_2}+2)}{r}+2\zeta
 =-\frac4r+2\zeta=0 .\label{eq:boundary-extremal-curl}
\end{equation}
Here $r=R$ and $\zeta R=2$. This cancellation holds even when the incoming $\cO$ response is a whole subtree, since only its sphere harmonic enters the vertex. It removes the possible source resonance from the classical bulk recursion. The physical extremal correlator uses the prescription accompanying \eqref{eq:kk-pairing}: the coupling and the Witten integral must be continued together, and a common finite limit of the regulated BCJ identity gives the same relation at extremality~\cite{DHokerExtremal1999,DHokerNearExtremal2000,DHokerPioline2000}.

We can now repeat the argument at each vertex. For a current with labels $J$ and spin $L$, both the field and its first frame derivative obey, up to the logarithms described above,
\begin{equation}
 A_J^{(L)},\ \nabla A_J^{(L)}=
 \begin{cases}
 O(z^{bL+b}),&\text{away from all sources in }J,\\
 O(z^{-bL}),&\text{near the support of one source in }J .
 \end{cases}\label{eq:current-response-bound}
\end{equation}
These are bounds for fixed smooth sources and finite KK charges. Only one branch at a vertex can contain the source whose support we are approaching.

\paragraph{The surface term.}
For a $\mathcal{J}_p$ root, the cubic part of $\Xi_I$ puts four fields on the cutoff surface when the root is included. Let $L_n$ be its spin and $L_1,L_2,L_3$ the branch spins. The surface measure contributes $z_c^{-d}$. Both the source and response branches of the vector root supply one extra power. Near the root source and near a source in branch 1 the minimum exponents are, respectively,
\begin{align}
 (1-bL_n)+\sum_{a=1}^3(bL_a+b)-d &\geq 2d-5,\label{eq:root-source-power}\\
 (bL_n+b+1)-bL_1+(bL_2+b)+(bL_3+b)-d &\geq 2d-5 .\label{eq:branch-source-power}
\end{align}
Both inequalities follow from \eqref{eq:spin-triangle}. Away from every source all four fields are responses. Quartic terms in $\Xi_I$ add another response and decay faster. One may cover the compact conformal boundary by such neighborhoods. For fixed smooth sources and sufficiently small $z_c$, this gives
\begin{equation}
 |B_{\mathcal{J}_p}(z_c)[f_1,\ldots,f_n]|\leq C_f\,z_c^{2d-5}\bigl(1+|\log(z_c/R)|\bigr)^m\longrightarrow0\qquad(z_c\to0) .\label{eq:boundary-uniform}
\end{equation}
Here $C_f$ may depend on the sources and $m$ is finite at fixed order. Since the sources are arbitrary in disjoint neighborhoods, the BCJ combination vanishes for separated insertions. Boundary derivatives in the BCJ operators can act on the test sources by integration by parts without enlarging their supports.

\paragraph{Boundary terms for each root.}
Write $\dd\Sigma$ for the induced AdS area element at $z=z_c$ and $\dd\Omega_r$ for the volume element of $S^3$. For the two theories in pure AdS the vector source and response have frame powers $1$ and $d-1$, respectively. The massless biadjoint scalar has powers $0$ and $d$ in standard quantization~\cite{KlebanovWitten1999,MarolfRoss2006}. These estimates extend through the recursion for $d\geq3$. Away from all sources a product of two branches starts at $z^{2(d-1)}$ or higher, which decays faster than either free response. Near one source, every other branch supplies at least $z^{d-1}$. The resulting driving term decays faster than either independent source, and frame derivatives preserve these bounds. At $d=3$ the two vector branches remain distinct. In $\AdS_3$ ($d=2$) they coalesce, giving a logarithmic vector mode and a different source prescription~\cite{MarolfRoss2006,Jensen2011}.

For pure YM the least suppressed product in the surface integral gives $1+3(d-1)-d=2d-2$. For a vector root the mixed terms in $\Xi_0$ obey the same bound as YM. In $V_3$ the least suppressed case puts one scalar source beside two scalar responses and a vector response, giving $0+2d+(d-1)-d=2d-1$. The two vector-root entries for YM--BAS add as in \eqref{eq:cubic-vector-root}. Table~\ref{tab:boundary-root-terms} summarizes the extra terms up to the overall color-replacement factor. They vanish for $d\geq3$ in YM and YM--BAS and for $d\geq4$ in the KK theory.

\begin{table}[H]
\centering\small
\renewcommand{\arraystretch}{1.32}
\begin{tabularx}{\linewidth}{@{}l X l@{}}
\toprule
Theory and root & Contribution after color replacement & As $z_c\to0$ \\
\midrule
YM, vector & $\int \dd\Sigma\, E_\perp\,\Xi_{0,I}$ & $O\!\left(z_c^{2d-2}\bigl(1+|\log(z_c/R)|\bigr)^m\right)\to0$ \\
YM--BAS, vector & $\int \dd\Sigma\, E_\perp\,\Xi_{0,I}$ & $O\!\left(z_c^{2d-2}\bigl(1+|\log(z_c/R)|\bigr)^m\right)\to0$ \\
 & $\int \dd\Sigma\, E_\perp\,(V_3)_I$ & $O\!\left(z_c^{2d-1}\bigl(1+|\log(z_c/R)|\bigr)^m\right)\to0$ \\
YM--BAS, scalar & $0$ & $0$ \\
KK, $\mathcal{J}_p$ & $\int \dd\Sigma\,\dd\Omega_r\,E_\perp\,\Xi_I$ & $O\!\left(z_c^{2d-5}\bigl(1+|\log(z_c/R)|\bigr)^m\right)\to0$ \\
KK, $\cO_p$ or $\mathcal{F}_p$ & $\int_{S^3}\dd\Omega_r\, E_n^\alpha\nabla_\alpha\Xi_I=0$ & $0$ \\
\bottomrule
\end{tabularx}
\caption{Extra terms from the color replacement for separated insertions. The finite source--response pairing defining the correlator is retained.}
\label{tab:boundary-root-terms}
\end{table}

%% file: appendices/C_model.tex
\section{Kaluza--Klein reduction of the SYM gauge field in \texorpdfstring{$\AdS_{d+1}\times S^3$}{AdS times S3}}
\label{app:model}

Starting from the gauge equation \eqref{eq:flux-eom}, we derive the KK spectrum in table~\ref{tab:spectrum} and the tensor Casimir identities used in section~\ref{subsec:combined}.

\subsection{Variation of the action and gauge covariance}
\label{app:model-action}

We vary $\mathcal L_c$ in \eqref{eq:flux-action} before expanding $A_{\mathcal M}$ in harmonics. Integrating one derivative by parts and using $\nabla_{\mathcal M}\Omega^{\mathcal N\mathcal P\mathcal Q}=0$ gives

\begin{equation}
\delta\mathcal L_c=\zeta\Omega^{\mathcal N\mathcal P\mathcal Q}\Tr(F_{\mathcal P\mathcal Q}\delta A_{\mathcal N})
+\nabla_{\mathcal M}\Tr(H^{\mathrm{CS},\mathcal M\mathcal N}\delta A_{\mathcal N}),
\label{eq:cs-variation}
\end{equation}
where $H^{\mathrm{CS}}_{\mathcal M\mathcal N}=\zeta\Omega_{\mathcal M\mathcal N\mathcal P}A^{\mathcal P}$. Combining with the YM variation gives \eqref{eq:full-first-variation} and the field equation \eqref{eq:flux-eom}. The non-Abelian Bianchi identity implies
\begin{equation}
D^{\mathcal N}\cE_{\mathcal N}\equiv0.
\label{eq:full-gauge-identity}
\end{equation}
This is an off-shell gauge identity. It ensures the consistency of the constraint in the recursive solution, but by itself is not the color-factor symmetry. The latter needs the local identity derived in appendix~\ref{app:local}.

\subsection{Harmonics, masses, and boundary operators}
\label{app:harmonics}

For the scalar and vector harmonics on $S^3(r)$ we use the standard Laplacian spectrum and orthogonality relations~\cite{LindblomTaylorZhang2017}. Let $Y_{\ell,m}$ be a real orthonormal basis of scalar harmonics. The label $m$ enumerates the degeneracy and will always be summed in the harmonic reconstruction. The eigenvalue equation is
\begin{equation}
-\nabla_{S^3}^2Y_{\ell,m}=\frac{\ell(\ell+2)}{r^2}Y_{\ell,m}.
\label{eq:scalar-harmonics}
\end{equation}
Their representation is $(j_R,j_L)=(\ell/2,\ell/2)$. One-forms split into exact harmonics $\nabla_\alpha Y_{\ell,m}$ and two transverse families. We label the latter as in \eqref{eq:o-harmonic} and \eqref{eq:f-harmonic}. They transform in $(p/2,(p-2)/2)$ and $((p-4)/2,(p-2)/2)$, respectively. These are the familiar vector harmonics appearing in the D7 spectrum~\cite{Kruczenski2003}; the geometry of the sphere does not depend on the AdS dimension.

The complete harmonic expansion of the sphere component is
\begin{equation}
\begin{split}
A_\alpha(X,y)={}&\sum_{p\ge2,m}s_p^m(X)Y^{\cO}_{p,m,\alpha}(y)
+\sum_{p\ge4,m}r_p^m(X)Y^{\mathcal{F}}_{p,m,\alpha}(y)\\
&+\sum_{\ell\ge1,m}\chi_\ell^m(X)\nabla_\alpha Y_{\ell,m}(y).
\end{split}
\label{eq:sphere-expansion}
\end{equation}
The use of $r_p$ for the second scalar field follows the usual D7 notation; it should not be confused with the unindexed sphere radius $r$. The AdS component, written as a tangent embedding vector with $X^M A_M=0$, expands as
\begin{equation}
A_M(X,y)=\sum_{\ell\ge0,m}A_{\ell,M}^m(X)Y_{\ell,m}(y).
\label{eq:ads-harmonic-expansion}
\end{equation}
All coefficients are color matrices. At the linear level the same harmonic of the gauge parameter shifts $A_{\ell,M}$ by $\nabla_M\Lambda_\ell$ and $\chi_\ell$ by $\Lambda_\ell$. Thus $A_{\ell,M}-\nabla_M\chi_\ell$ is the massive vector combination. The constant scalar harmonic gives the massless AdS vector dual to the conserved flavor current $\mathcal{J}_2$ and has no exact one-form partner. Nonlinear transformations mix harmonic levels, which is why the full connection is retained in the proof.

For a transverse one-form $Y_\alpha$ whose first-order eigenvalue is $\omega$, the ordinary covariant Laplacian obeys
\begin{equation}
\left(-\nabla_{S^3}^2+\frac2{r^2}\right)Y_\alpha=\omega^2Y_\alpha.
\label{eq:oneform-mass-operator}
\end{equation}
This identity follows by applying $\Omega_\alpha{}^{\beta\gamma}\nabla_\beta$ twice, using zero divergence and the sphere curvature. The corresponding AdS scalar mass is therefore
\begin{equation}
m^2=\omega^2+2\zeta\omega.
\label{eq:omega-mass}
\end{equation}
Substituting $\omega=-p/r$ gives
\begin{equation}
m_{\cO,p}^2R^2=\epsilon p(\epsilon p-d).
\label{eq:o-mass}
\end{equation}
The second family gives
\begin{equation}
m_{\mathcal{F},p}^2R^2=\epsilon(p-2)(\epsilon p+2).
\label{eq:f-mass}
\end{equation}
For the vector, put $\ell=p-2$ in \eqref{eq:scalar-harmonics} to find
\begin{equation}
m_{\mathcal{J},p}^2R^2=\epsilon^2p(p-2).
\label{eq:j-mass}
\end{equation}
Using the scalar mass--dimension relation $m^2R^2=\Delta(\Delta-d)$~\cite{Witten1998} and its vector counterpart $m^2R^2=(\Delta-1)(\Delta-d+1)$~\cite{MuckViswanathan1998} gives table~\ref{tab:spectrum}. The physical branches are those listed there. In particular a choice of the root of the mass--dimension equation is part of specifying the boundary operator, not a modification of the local mass calculation.

To display the polarizations explicitly, regard a point of $S^3$ as a unit quaternion $n^{a\dot a}(y)$. The indices $a,\dot a$ in this paragraph are sphere spinor indices, not gauge colors. Set $h=v_a n^{a\dot a}\bar v_{\dot a}$. A coherent scalar harmonic is proportional to $h^{p-2}$.

The six Killing vectors of $S^3$ give the lowest transverse harmonics. We label them by the translations they generate. The dual one-forms $e^R$ for right translations are left-invariant, and $e^L$ for left translations are right-invariant. Both follow from $n\nabla n$. The polarizations in table~\ref{tab:second-color} select
\[
 k_{R,\alpha}=v^a v^b e^R_{\alpha,ab},\qquad
 k_{L,\alpha}=\bar v^{\dot a}\bar v^{\dot b}e^L_{\alpha,\dot a\dot b}.
\]
Raising the index gives $k_R$ and $k_L$. Both obey $\nabla_{(\alpha}k_{\beta)}=0$. With our orientation,
\[
 \Omega_\alpha{}^{\beta\gamma}\nabla_\beta k_{R,\gamma}=-\frac{2}{r}k_{R,\alpha},\qquad
 \Omega_\alpha{}^{\beta\gamma}\nabla_\beta k_{L,\gamma}=+\frac{2}{r}k_{L,\alpha}.
\]
The two families in \eqref{eq:o-harmonic} and \eqref{eq:f-harmonic} are then
\begin{align}
 Y^{\cO}_{p,\alpha}&=N_p^{\cO}\,h^{p-2}k_{R,\alpha},\label{eq:coherent-o}\\
 Y^{\mathcal{F}}_{p,\alpha}&=N_p^{\mathcal{F}}\,h^{p-4}k_{L,\alpha}.\label{eq:coherent-f}
\end{align}
These formulas make the degrees stated in section~\ref{subsec:kk-spectrum} manifest. The constants $N_p^\tau$ are fixed by contracting a normalized harmonic basis with normalized polarization tensors. Any consistent change of external normalization multiplies every term of a BCJ relation by the same product of leg factors.

\subsection{The Casimir on tensor fields}
\label{app:tensor-realization}

In a real basis, the left-invariant orthonormal frame dual to $e^R$ obeys $[E_\alpha,E_\beta]=(2/r)\Omega_{\alpha\beta}{}^\gamma E_\gamma$. This fixes the curl of $e^R$ to $-2/r$. The opposite bracket for the right-invariant frame gives $+2/r$ for $e^L$. Set $h_0=2/r$ and use anti-Hermitian spin generators $\Sigma_\alpha$.

Left translations preserve the frame and act only on the component functions. On scalars the two Casimirs agree, so
\begin{equation}
\cC_L=-\frac{E^2}{h_0^2}.
\label{eq:frame-casimirs}
\end{equation}
Right translations also rotate the frame, giving
\begin{equation}
\cC_R=-\left(\frac E{h_0}+\Sigma\right)^2.
\label{eq:frame-right-casimir}
\end{equation}
The frame covariant derivative is $\nabla_\alpha=E_\alpha+(h_0/2)\Sigma_\alpha$. These expressions explain why an orbital derivative alone cannot represent $\cC_R$ on a tensor.

Using the coefficients of \eqref{eq:intro-casimir}, its sphere part in units of $R^{-2}$ is
\begin{equation}
R^{-2}\bigl[(d-2)\cC_R-(d-2)(d-1)\cC_L\bigr]
=\nabla_{S^3}^2-2\zeta\Sigma\cdot\nabla+\frac1{r^2}\Sigma^2.
\label{eq:sphere-tensor-operator}
\end{equation}
For a one-form $\Sigma^2=-2$, and $\Sigma\cdot\nabla$ is the explicit volume-tensor derivative in \eqref{eq:sphere-operator}. This proves both sphere identities used in the main text on the full one-form representation. For a rank-two tensor, $\Sigma=\Sigma^{(1)}+\Sigma^{(2)}$. The mixed spin term is
\begin{equation}
\sum_\alpha\bigl(\Sigma^{(1)}_\alpha\Sigma^{(2)}_\alpha T\bigr)_{\beta\gamma}
=g_{\beta\gamma}T^\delta{}_{\delta}-T_{\gamma\beta}.
\label{eq:ranktwo-spin-product}
\end{equation}
Together with the AdS tensor Casimir, this reproduces \eqref{eq:flux-k2}. The trace and transposed components are present even when the tensor is built from a gauge field rather than introduced as an independent field.

Isometries preserve the covariant derivative and $\Omega$. Consequently the full operators obey
\begin{equation}
\cK_2(\Omega_{\mathcal M\mathcal N\mathcal P}A^{\mathcal P})=\Omega_{\mathcal M\mathcal N\mathcal P}(\cK_1A)^{\mathcal P}.
\label{eq:omega-intertwiner}
\end{equation}
The analogous relation for $\nabla_{\mathcal M}A_{\mathcal N}$ was used in appendix~\ref{app:local}. These relations, not only the free eigenvalues, are what allow a boundary channel operator to act on every tensor appearing in the interacting source.

%% file: appendices/D_origins.tex
\section{String theory and M-theory realizations}
\label{app:origins}

In these string- and M-theory realizations, the SYM gauge multiplet is supported on a locus with geometry $\mathcal M_{d+4}=\AdS_{d+1}(R)\times S^3(r)$ inside a ten- or eleven-dimensional background. Its gauge group acts as a flavor symmetry of the boundary CFT.

The instanton density $\Tr(F\wedge F)$ carries D3 charge on a seven-brane, D4 charge on a D8-brane, and M5 charge on the Ho\v{r}ava--Witten boundary~\cite{Douglas1995,GreenHarveyMoore1997,ChesterF2025,ChesterM2026}. Let $P$ denote pullback to the gauge locus and $\star$ the Hodge dual for its Euclidean product metric, oriented by $\mathrm{vol}_{\AdS_{d+1}}\wedge\mathrm{vol}_{S^3}$. After removing the common kinetic normalization, the coupling to the electric $d$-form potential $C_d$ gives the leading gluon action
\begin{equation}
 S[A]=\frac12\int_{\mathcal M_{d+4}}\Tr(F\wedge\star F)
 -\frac12\int_{\mathcal M_{d+4}}P[C_d]\wedge\Tr(F\wedge F).
 \label{eq:localized-action}
\end{equation}
Here $C_d$ includes the Euclidean continuation phase and is normalized relative to the kinetic term. The instanton density is the exterior derivative of the Chern--Simons three-form \eqref{eq:cs-form},
\begin{equation}
 \Tr(F\wedge F)=\dd\omega_3(A).
 \label{eq:origin-csform}
\end{equation}

Writing $G_{d+1}=\dd C_d$ on the background and integrating by parts gives
\begin{equation}
 -\frac12 P[C_d]\wedge\Tr(F\wedge F)
 =\frac{(-1)^d}{2}P[G_{d+1}]\wedge\omega_3(A)
 -\frac{(-1)^d}{2}\,\dd\bigl(P[C_d]\wedge\omega_3(A)\bigr).
 \label{eq:origin-integration-parts}
\end{equation}
The exact term contributes to the boundary functional. The electric flux along AdS has magnitude $q_d>0$, with orientation fixed by
\begin{equation}
 P[G_{d+1}]=(-1)^d q_d\,\mathrm{vol}_{\AdS_{d+1}}.
 \label{eq:origin-electric}
\end{equation}
Substitution into \eqref{eq:localized-action} gives the bulk action
\begin{equation}
 S_{\mathrm{bulk}}[A]=\int_{\mathcal M_{d+4}}\left[
 \frac12\Tr(F\wedge\star F)+\frac{q_d}{2}\,\mathrm{vol}_{\AdS_{d+1}}\wedge\omega_3(A)\right].
 \label{eq:origin-bulk-action}
\end{equation}
Comparison with \eqref{eq:flux-form-action} identifies the Chern--Simons coupling as
\begin{equation}
 \zeta=\frac{q_d}{2}.
 \label{eq:origin-flux-match}
\end{equation}
Reversing the sphere orientation exchanges the two vector-harmonic families.

\subsection{\texorpdfstring{$d=4$}{d=4}: Probe D3/D7 and D3-branes near F-theory 7-brane singularities}
\label{app:origin4}

\paragraph{Probe D3/D7.}

For $N_f$ massless probe D7-branes in the near-horizon geometry of $N_c$ D3-branes, the induced metric $h$ is the product metric of $\AdS_5(R)\times S^3(R)$. The boundary theory is $4d$ $\mathcal N=4$ $SU(N_c)$ Yang--Mills coupled to $N_f$ fundamental $\mathcal N=2$ hypermultiplets. The $U(N_f)$ flavor sector is conformal in the probe limit $N_f/N_c\to0$~\cite{KarchKatz2002,Kruczenski2003}.

For D-branes write $b=2\pi\alpha'$ and $F_{\mathrm{wv}}=eF$. At fixed embedding and $P[B_2]=0$, the D7 Dirac--Born--Infeld and Wess--Zumino terms in the D3 background are~\cite{Myers1999,Kruczenski2003}
\begin{equation}
 \frac{S_{\mathrm{D7}}}{T_7}=
 \int_{\mathcal M_8}\mathrm{STr}\!\left(\lVert e^{bF_{\mathrm{wv}}}\rVert_h\right)\mathrm{vol}_h
 -\int_{\mathcal M_8}\bigl[P[C_4]\wedge\Tr e^{bF_{\mathrm{wv}}}\bigr]_8 .
 \label{eq:origin-d7-dbi-wz}
\end{equation}
Here $T_7=\mu_7 e^{-\Phi_0}$, $C_4=e^{\Phi_0}C_4^{\mathrm{RR}}$, and brackets select the indicated form degree. The exponential uses wedge products. For a commuting two-form $B$, the DBI square root is the Hodge norm of the polyform $e^B$, defined by $\lVert e^B\rVert_h^2\,\mathrm{vol}_h=\sum_{k\ge0}(B^{\wedge k}/k!)\wedge\star_h(B^{\wedge k}/k!)$. For a non-Abelian field we use this expression inside the symmetrized trace at the order retained here. Thus the quadratic DBI term is $\tfrac{b^2}{2}\Tr(F_{\mathrm{wv}}\wedge\star_h F_{\mathrm{wv}})$, and the eight-form in the WZ term is $\tfrac{b^2}{2}P[C_4]\wedge\Tr(F_{\mathrm{wv}}\wedge F_{\mathrm{wv}})$. Subtracting the tension and dividing by $T_7 b^2e^2$ gives
\begin{equation}
 S_{\mathrm{D7}}[A]=\frac12\int_{\mathcal M_8}\Tr(F\wedge\star F)
 -\frac12\int_{\mathcal M_8}P[C_4]\wedge\Tr(F\wedge F).
 \label{eq:origin-d7-leading}
\end{equation}
A D7 instanton carries D3 charge~\cite{Douglas1995,GreenHarveyMoore1997}. In oriented Poincar\'e coordinates, $P[C_4]=(\rho/R)^4\dd x^1\wedge\dd x^2\wedge\dd x^3\wedge\dd x^4$, so $P[G_5]=(4/R)\,\mathrm{vol}_{\AdS_5}$~\cite{Kruczenski2003}. Equations~\eqref{eq:origin-electric} and~\eqref{eq:origin-flux-match} give $q_4=4/R$ and $\zeta=2/R$, with $r=R$.

The transverse D7 scalars carry normal-plane $U(1)_r$ charge~\cite{Kruczenski2003,Kirsch2006}, so neutral gluons cannot source a single such scalar. Fermions can be set to zero classically. At leading order in the probe and derivative expansions, the gluon action thus supplies the exchange and contact diagrams for the correlators considered here~\cite{Alday2021}.

\paragraph{D3-branes near F-theory 7-branes.}
\label{app:origin4ft}

D3-branes probing a seven-brane singularity give a $4d$ $\mathcal N=2$ SCFT. For $D_4$ the interacting theory is $USp(2N)$ gauge theory with one antisymmetric and four fundamental hypermultiplets, with $SO(8)$ flavor symmetry. The $H_1,H_2,E_6,E_7,E_8$ singularities give flavor groups $SU(2),SU(3),E_6,E_7,E_8$, respectively~\cite{AharonyF1998,AharonyTachikawa2008}. The angular identification acts transverse to the seven-brane and leaves its $\AdS_5(R)\times S^3(R)$ gauge locus intact~\cite{ChesterF2025}.

Using the invariant trace of the seven-brane flavor algebra and removing the common kinetic normalization, the leading action is~\cite{ChesterF2025}
\begin{equation}
 S_7[A]=\frac12\int_{\mathcal M_8}\Tr(F\wedge\star F)
 -\frac12\int_{\mathcal M_8}P[C_4]\wedge\Tr(F\wedge F).
 \label{eq:origin-ft-leading}
\end{equation}
For exceptional flavor groups this specifies the action through second order in the gauge field strength. The five-form pulls back to $P[G_5]=(4/R)\,\mathrm{vol}_{\AdS_5}$~\cite{ChesterF2025}. Equation~\eqref{eq:origin-integration-parts} gives
\begin{equation}
 S_{\mathrm{bulk}}[A]=\int_{\mathcal M_8}\left[\frac12\Tr(F\wedge\star F)
 +\frac{2}{R}\,\mathrm{vol}_{\AdS_5}\wedge\omega_3(A)\right].
 \label{eq:origin-ft-match}
\end{equation}

Thus the different boundary SCFTs share $r=R$ and $\zeta=2/R$. The connection modes are neutral under $U(1)_r$, and at fixed singularity the ambient gravity sector enters at subleading order in large rank~\cite{AharonyTachikawa2008,ChesterF2025}.

\subsection{\texorpdfstring{$d=5$}{d=5}: The D4--D8/O8 system}
\label{app:origin5}

The $5d$ $\mathcal N=1$ Seiberg fixed points have a $USp(2N)$ gauge-theory deformation with one antisymmetric and $N_f\leq7$ fundamental hypermultiplets. At infinite coupling the flavor symmetry enhances from $SO(2N_f)\times U(1)_I$ to $E_{N_f+1}$~\cite{Seiberg1996,Chang2018}. The near-horizon geometry of D4-branes at the D8/O8 system is warped $\AdS_6\times HS^4$ in massive IIA. The D8 gauge field lives at the equator~\cite{BrandhuberOz1999}.

A D8 instanton carries D4 charge and couples to the Ramond--Ramond five-form potential. In the normalization of \eqref{eq:localized-action}, the potential entering the D8 WZ term is $mR\,C_5$, where $m$ is the Romans mass. With $h$ the induced string-frame metric, the relevant DBI and WZ terms are~\cite{Myers1999,Chang2018}
\begin{equation}
 \frac{S_{\mathrm{D8}}}{\mu_8}\supset
 \int_{\mathcal M_9}e^{-\Phi}\,\mathrm{STr}\!\left(\lVert e^{bF_{\mathrm{wv}}}\rVert_h\right)\mathrm{vol}_h
 -mR\int_{\mathcal M_9}\bigl[P[C_5]\wedge\Tr e^{bF_{\mathrm{wv}}}\bigr]_9 .
 \label{eq:origin-d8-dbi-wz}
\end{equation}
The induced metric is $h=W^2G$, where $G$ is the unwarped product metric, $W=(\sin\alpha)^{-1/6}$ and $e^{-\Phi}=mR(\sin\alpha)^{5/6}$~\cite{Chang2018}. On worldvolume two-forms $\star_h=W^{9-4}\star$, so the quadratic DBI term carries the finite factor $e^{-\Phi}W^5=mR$ at the equator. The degree-nine WZ term is $-\tfrac{mR b^2}{2}P[C_5]\wedge\Tr(F_{\mathrm{wv}}\wedge F_{\mathrm{wv}})$ in units of $\mu_8$. Subtracting the tension and dividing by $\mu_8 b^2e^2mR$ gives
\begin{equation}
 S_{\mathrm{D8}}[A]=\frac12\int_{\mathcal M_9}\Tr(F\wedge\star F)
 -\frac12\int_{\mathcal M_9}P[C_5]\wedge\Tr(F\wedge F).
 \label{eq:origin-d8-leading}
\end{equation}
In the unwarped hemisphere metric the magnetic flux is $F_4^{\mathrm{RR}}=5mW^{-2}\,\mathrm{vol}_{HS^4}$. The ten-dimensional Hodge dual supplies a factor $W^2$. Dividing the resulting electric flux by $mR$ gives $P[\dd C_5]=-(5/R)\,\mathrm{vol}_{\AdS_6}$ in our orientation~\cite{Chang2018}. For $d=5$ the bulk WZ term from \eqref{eq:origin-integration-parts} is therefore
\begin{equation}
 -\frac12\int_{\mathcal M_9}P[\dd C_5]\wedge\omega_3(A)
 =\frac5{2R}\int_{\mathcal M_9}\mathrm{vol}_{\AdS_6}\wedge\omega_3(A).
 \label{eq:origin-d8-match}
\end{equation}
Thus $\zeta=5/(2R)$ and the equatorial sphere has $r=2R/3$.

The D8 calculation applies directly to the perturbative $SO(2N_f)$ fields. At the singular orientifold locus the additional states that complete $E_{N_f+1}$ are nonperturbative. For the enhanced symmetry we use the leading effective gauge theory~\cite{Chang2018,Alday2021}.

\subsection{\texorpdfstring{$d=6$}{d=6}: M5-branes at an M-theory boundary}
\label{app:origin6}

Placing $N$ M5-branes at a Ho\v{r}ava--Witten boundary gives the rank-$N$ E-string theory, a $6d$ $\mathcal N=(1,0)$ SCFT with $E_8$ flavor symmetry~\cite{HoravaWitten1996,GanorHanany1996}. We consider its interacting sector. In the large-rank geometry $\AdS_7(R)\times S^4(R/2)/\mathbb Z_2$, the fixed plane wraps the equatorial $S^3(R/2)$~\cite{Berkooz1998}.

The microscopic gauge field belongs to the ten-dimensional $E_8$ multiplet on the boundary. In the dual six-form description its leading Euclidean gauge action, up to the common kinetic normalization, is~\cite{HoravaWittenBoundary1996,ChesterM2026}
\begin{equation}
 S_{\mathrm{M9}}[A]=\frac12\int_{\mathcal M_{10}}\Tr(F\wedge\star F)
 -\frac12\int_{\mathcal M_{10}}P[C_6]\wedge\Tr(F\wedge F).
 \label{eq:origin-hw-gauge}
\end{equation}
The second term measures the M5 charge of a boundary gauge instanton. The dual Freund--Rubin flux pulls back to $P[G_7]=(6/R)\,\mathrm{vol}_{\AdS_7}$~\cite{ChesterM2026}. With $G_7=\dd C_6$ on this background, \eqref{eq:origin-integration-parts} gives
\begin{equation}
 S_{\mathrm{bulk}}[A]=\int_{\mathcal M_{10}}\left[\frac12\Tr(F\wedge\star F)
 +\frac{3}{R}\,\mathrm{vol}_{\AdS_7}\wedge\omega_3(A)\right].
 \label{eq:origin6-match}
\end{equation}

This gives $r=R/2$ and $\zeta=3/R$. The connection is the only boson of the boundary vector multiplet. Its tree diagrams give the leading flavor-sector contribution considered here~\cite{Alday2021,ChesterM2026}.

\clearpage